\documentclass[aip,reprint,amsmath,amssymb,floatfix,longbibliography]{revtex4-2}
\usepackage{graphicx}
\usepackage{booktabs}
\usepackage{siunitx}
\usepackage{xcolor}
\usepackage[colorlinks=true,linkcolor=blue,citecolor=blue,urlcolor=blue]{hyperref}
\newcommand{\nTrainMat}{77}
\newcommand{\nValMat}{17}
\newcommand{\nTestMat}{20}
\newcommand{\nTrainSpectra}{47328}
\newcommand{\nTestSpectra}{17664}
\newcommand{\nEnsemble}{5}
\newcommand{\paramsM}{1.06}
\newcommand{\epochs}{40}
\newcommand{\NarrowLinear}{12.3}
\newcommand{\NarrowShirley}{15.7}
\newcommand{\NarrowTougaard}{4.2}
\newcommand{\NarrowNN}{2.0}
\newcommand{\AreaLin}{5.6}
\newcommand{\AreaSh}{6.2}
\newcommand{\AreaTg}{1.2}
\newcommand{\AreaNN}{1.4}
\newcommand{\AreaNNA}{1.4}
\newcommand{\nNarrowLines}{10}

\newcommand{\ShirleySurveyMedianAll}{31}
\newcommand{\TougaardSurveyMedianAll}{1.4}
\newcommand{\nSurveyMats}{93}
\newcommand{\GapLinearX}{4.7}
\newcommand{\GapTougaardX}{3.7}
\newcommand{\GapNNRMS}{3.29}
\newcommand{\NoiseLowLevel}{50}
\newcommand{\NoiseHighLevel}{30000}
\newcommand{\CovTwoSigma}{81}

\newcommand{\SigmaInflation}{2.10}
\newcommand{\WinSpreadSh}{60}
\newcommand{\WinSpreadTg}{118}
\newcommand{\TgCSpreadPct}{29}
\newcommand{\MaskRmsTrain}{1.7}

\newcommand{\MaskRmsDilateTen}{3.6}

\newcommand{\MaskRmsErodeFive}{53.9}

\newcommand{\HrTgRms}{2.9}

\newcommand{\HrNNRms}{9.3}

\newcommand{\nHrRegions}{63}
\newcommand{\HrOracleRms}{5.6}

\newcommand{\KernelOverNN}{4.2}

\newcommand{\KnnOverNN}{4.2}
\newcommand{\BestMLOverNN}{3.5}
\newcommand{\BestMLOverNNFifty}{1.3}

\newcommand{\WeakNLines}{98}
\newcommand{\WeakUnancLow}{112}
\newcommand{\WeakAncDepLow}{14.7}
\newcommand{\WeakAncLocLow}{14.9}

\newcommand{\WeakUnancMid}{63}
\newcommand{\WeakAncDepMid}{20.4}
\newcommand{\WeakAncLocMid}{3.8}

\newcommand{\WeakAncDepTwo}{4.7}
\newcommand{\WeakTailErr}{4}

\newcommand{\nWingTailStd}{6}

\newcommand{\WingGaussAbs}{6.7}
\newcommand{\WingVoigtAbs}{10.0}
\newcommand{\WingHandoffAbs}{0.9}

\newcommand{\GeStepFine}{1.96}

\newcommand{\LWOneFourSurvey}{6.0}

\newcommand{\LWOneSixBSurvey}{3.4}

\newcommand{\MSSixBAutoPtFourD}{1.74}
\newcommand{\MSSixBAutoTaFourD}{1.50}

\newcommand{\MSNPairs}{26}

\newcommand{\NarrowNNMedian}{1.6}
\newcommand{\WinNNvsTg}{8}
\newcommand{\PNNvsTg}{0.04}

\newcommand{\nSurveyCompounds}{9}
\newcommand{\SurveyLossNNvsTgCompounds}{8}

\newcommand{\MSShPairs}{25}
\newcommand{\MSShMedlnr}{0.107}
\newcommand{\MSDepMedlnrSame}{0.159}
\newcommand{\nStepStd}{13}
\newcommand{\StepRatioMin}{2.2}
\newcommand{\StepRatioMax}{6.4}
\newcommand{\StepRatioMedian}{2.9}

\newcommand{\TimeCpuEnsemble}{16}
\newcommand{\NoiseWTgHigh}{3.5}
\newcommand{\NoiseWTgLow}{5.6}
\newcommand{\NoiseWTgDegrade}{1.6}
\newcommand{\NoiseWNNHigh}{1.5}
\newcommand{\NoiseWNNLow}{3.8}
\newcommand{\NoiseWNNDegrade}{2.6}

\newcommand{\nNoiseWLines}{10}

\newcommand{\MSRGlobPtFourD}{1.03}
\newcommand{\MSRGlobTaFourD}{1.00}

\newcommand{\PhRelSd}{0.028}

\newcommand{\FixNarrowNN}{1.9}
\newcommand{\FixNarrowNNA}{2.4}

\newcommand{\FixGapNN}{4.87}
\newcommand{\FixNoiseWNNLow}{4.9}

\newcommand{\SelValKValComp}{2.98}
\newcommand{\SelValCovWholeComp}{96}
\newcommand{\SelValCovUpComp}{90}

\newcommand{\SeedNarrowMean}{2.5}
\newcommand{\SeedNarrowStd}{0.5}

\newcommand{\AWNTgHigh}{1.5}

\newcommand{\AWNTgDegrade}{3.5}
\newcommand{\AWNNNHigh}{1.5}

\newcommand{\AWNNNDegrade}{2.6}

\newcommand{\AWNNNADegrade}{4.2}
\newcommand{\AWNNNBeatsTgFrom}{1000}
\newcommand{\AWNMaskNNLow}{4.9}
\newcommand{\AWNMaskNNBeatsTgFrom}{1000}
\newcommand{\BlindN}{16}
\newcommand{\BlindLin}{27.5}
\newcommand{\BlindSh}{31.1}
\newcommand{\BlindTg}{21.5}
\newcommand{\BlindNN}{2.1}

\newcommand{\BlindAreaTg}{8.1}
\newcommand{\BlindAreaNN}{0.7}

\newcommand{\BlindSurvTg}{0.9}
\newcommand{\BlindSurvNN}{2.8}
\newcommand{\BlindMaskNN}{2.2}

\newcommand{\BlindNNMedian}{1.6}
\newcommand{\BlindTgMedian}{1.8}

\newcommand{\BlindTgExKCl}{3.2}

\newcommand{\AWBLinRule}{2.2}
\newcommand{\AWBShRule}{3.9}
\newcommand{\AWBTgRule}{3.4}
\newcommand{\AWBNNARule}{1.1}

\newcommand{\nAWBLines}{16}
\newcommand{\WingAreaMed}{+7.5}
\newcommand{\WingAreaMin}{+0.7}
\newcommand{\WingAreaMax}{+13.2}

\newcommand{\AWLinSpread}{11}
\newcommand{\AWShSpread}{14}
\newcommand{\AWTgOracle}{1.4}
\newcommand{\AWTgSpread}{4}
\newcommand{\AWNNARule}{1.1}
\newcommand{\AWNNAOracle}{0.8}
\newcommand{\AWNNASpread}{2}
\newcommand{\AWRuleK}{3}
\newcommand{\AWWidthMin}{8}
\newcommand{\AWWidthMax}{41}

\newcommand{\AWNNAWinsLin}{9}
\newcommand{\AWNNAWinsTgRule}{10}
\newcommand{\BridgeLinRes}{1.0}
\newcommand{\BridgeLinMergedLo}{7}
\newcommand{\BridgeLinMergedHi}{8}
\newcommand{\BridgeShRes}{2.0}
\newcommand{\BridgeShMergedLo}{14}
\newcommand{\BridgeShMergedHi}{15}
\newcommand{\BridgeAreaResMax}{0.7}
\newcommand{\BridgeAreaMergedMax}{3.0}
\newcommand{\BridgeNNRes}{1.5}
\newcommand{\nBridgeRes}{8}
\newcommand{\BridgeMergedLines}{Ti\,2p and V\,2p}
\newcommand{\BridgeTgRes}{2.9}
\newcommand{\BridgeNNvsLinRes}{1.5}
\newcommand{\StdTestList}{Cu, Ni, Fe, Si, Au}
\newcommand{\StdTrainList}{Zn, Co, Pd, Al, Pt, W}
\newcommand{\StdValList}{Be, Ta}
\newcommand{\nStdVal}{2}
\newcommand{\nStd}{13}
\newcommand{\nStdTest}{5}
\newcommand{\nStdTrain}{6}

\newcommand{\nDatasetPairs}{1554}
\newcommand{\nDatasetSpectra}{74592}
\newcommand{\nMat}{114}

\newcommand{\nMSElements}{12}

\newcommand{\SessaFwhm}{1.41}

\newcommand{\nShapeMaterials}{93}
\newcommand{\nShapeOptical}{31}
\newcommand{\nShapeUniversal}{62}

\newcommand{\ZlDevMinPct}{1.1}
\newcommand{\ZlDevMaxPct}{6.9}

\newcommand{\DTgKBeatsNNTOne}{5}

\newcommand{\DTgKNLines}{10}

\newcommand{\AWNNAWinsAboveFloorTg}{2}
\newcommand{\AWNNAWinsAboveFloorLin}{3}
\newcommand{\AWNNAWinsAboveFloorSh}{5}
\newcommand{\nPairsPerMatMax}{22}
\newcommand{\nPairsPerMatMedian}{14}

\newcommand{\NoiseLowKWNNMed}{3.8}

\newcommand{\NoiseLowKWNNAMed}{6.5}

\newcommand{\NoiseLowKTgWinMed}{7.0}

\newcommand{\NoiseK}{10}

\newcommand{\CINarrowMeanNNLo}{1.3}
\newcommand{\CINarrowMeanNNHi}{2.8}

\newcommand{\RatPairs}{25}
\newcommand{\RatMedln}{0.154}
\newcommand{\RatShMedln}{0.153}
\newcommand{\RatShOneMedln}{0.123}
\newcommand{\RatLinMedln}{0.176}
\newcommand{\RatTieMedln}{0.213}
\newcommand{\RatTgMedln}{0.207}
\newcommand{\RatNs}{15}
\newcommand{\RatNpd}{10}

\newcommand{\RatS}{0.27}
\newcommand{\RatPd}{0.03}
\newcommand{\RatAuFourS}{0.43}
\newcommand{\RatPtFourS}{0.12}
\newcommand{\RatSTie}{0.24}
\newcommand{\RatPdTie}{0.15}
\newcommand{\RatTieAuFourS}{0.49}
\newcommand{\RatTiePtFourS}{0.56}
\newcommand{\RatSSh}{0.19}
\newcommand{\RatPdSh}{0.14}
\newcommand{\RatShAuFourS}{0.65}
\newcommand{\RatShPtFourS}{0.79}
\newcommand{\RatSLin}{0.18}
\newcommand{\RatPdLin}{0.17}
\newcommand{\RatSTg}{0.14}
\newcommand{\RatPdTg}{0.25}
\newcommand{\RatScMedln}{0.120}
\newcommand{\RatScTieMedln}{0.151}
\newcommand{\RatScTieAuFourS}{0.65}
\newcommand{\RatScTiePtFourS}{0.73}
\newcommand{\RatScShMedln}{0.114}
\newcommand{\RatScShAuFourS}{0.86}
\newcommand{\RatScShPtFourS}{1.02}
\newcommand{\RatScLinMedln}{0.119}
\newcommand{\RatScTgMedln}{0.137}
\newcommand{\RatPcsLow}{17}
\newcommand{\RatPcsHigh}{33}

\newcommand{\RatPairTieDelta}{+0.060}
\newcommand{\RatPairTieLo}{$-$0.071}
\newcommand{\RatPairTieHi}{+0.092}
\newcommand{\RatPairTieSignP}{0.015}
\newcommand{\RatPairTieShCloser}{19}

\newcommand{\RatPairSvNNCloser}{13}
\newcommand{\RatPairSvSignP}{1.00}
\newcommand{\RatPairTieScSignP}{0.043}
\newcommand{\RatPairTieScShCloser}{18}

\newcommand{\RatDevSv}{15}
\newcommand{\RatDevTie}{21}
\newcommand{\RatDevSh}{15}
\newcommand{\RatPdThreeP}{0.73}
\newcommand{\RatTiePdThreeP}{0.87}

\newcommand{\RatEndsLowBE}{13}
\newcommand{\RatEndsHighBE}{10}

\newcommand{\RatPtTgOverTie}{1.7}
\newcommand{\RatPtFitC}{411}
\newcommand{\RatPtFitB}{730}
\newcommand{\RatPtFitMax}{12}
\newcommand{\RatPtStdMax}{23}
\newcommand{\RatPtFitOverTie}{1.31}
\newcommand{\RatPtFitOverTieLo}{1.25}
\newcommand{\RatPtFitOverTieHi}{1.31}

\newcommand{\RatPtPubMax}{33}

\newcommand{\RatPtFrontTieTwelve}{10}
\newcommand{\RatPtFrontDataTwelve}{36}

\newcommand{\RatSpanSv}{10}

\newcommand{\RatSpanTie}{18}

\newcommand{\RatSpanSh}{29}

\newcommand{\RatSpanLin}{26}

\newcommand{\RatSpanTg}{21}

\newcommand{\RatEarlyDlinesLo}{8}
\newcommand{\RatEarlyDlinesHi}{9}
\newcommand{\RatEarlyDlinesDataLo}{15}
\newcommand{\RatEarlyDlinesDataHi}{19}

\newcommand{\FitMisLow}{0.4}
\newcommand{\FitMisHigh}{6.6}
\newcommand{\FitMisSpread}{0.5}

\newcommand{\FitFactorFour}{1.22}
\newcommand{\FitFactorArea}{1.31}
\newcommand{\FitBestAlone}{13}
\newcommand{\FitBestClosest}{4}

\newcommand{\FitPcsOther}{7}

\DeclareSIUnit\counts{counts}
\makeatletter%
\@ifpackagelater{siunitx}{2021/05/01}{\sisetup{group-digits=none}}{\sisetup{group-digits=false}}
\makeatother

\newcommand{\IPScaleMedian}{1.008}
\newcommand{\IPScaleMin}{1.001}
\newcommand{\IPScaleMax}{1.014}

\newcommand{\MaskFormsDevN}{19}

\newcommand{\MaskFormsLowerN}{nine}
\newcommand{\MaskFormsOthersN}{18}

\newcommand{\GapClNetRefTabMean}{1.97}

\newcommand{\GapClNetRefTabTieMean}{1.83}

\newcommand{\GapClOneRefTabMean}{1.06}

\newcommand{\GapClOneRefTabCloser}{10}
\newcommand{\GapClOneRefTabCloserTg}{10}

\newcommand{\GapClThreeRefTabMean}{0.97}

\newcommand{\GapClThreeRefTabCloser}{10}

\newcommand{\GapClFiveRefTabMean}{1.25}

\newcommand{\GapClFiveRefTabCloser}{7}

\newcommand{\GapClNetAutTabMean}{1.91}

\newcommand{\GapClNetAutTabTieMean}{2.37}

\newcommand{\GapClNetAutWinTieMean}{0.80}

\newcommand{\GapClOneAutTabMean}{1.03}

\newcommand{\GapClOneAutTabCloser}{9}

\newcommand{\GapClOneAutWinTieMean}{0.93}

\newcommand{\GapClThreeAutTabMean}{1.60}

\newcommand{\GapClThreeAutTabCloser}{8}

\newcommand{\GapClFiveAutTabMean}{2.35}

\newcommand{\GapClFiveAutTabCloser}{6}
\newcommand{\GapClFiveAutTabTieMean}{2.42}

\newcommand{\GapClFiveAutWinTieMean}{1.86}

\newcommand{\GapNWhole}{23}
\newcommand{\GapMeOneMedln}{0.117}

\newcommand{\GapMeThreeMedln}{0.120}

\newcommand{\GapMeFiveMedln}{0.109}

\newcommand{\GapPairOneNetCloser}{7}
\newcommand{\GapPairOneNetSignP}{0.043}

\newcommand{\GapPairThreeNetCloser}{8}
\newcommand{\GapPairThreeNetSignP}{0.11}

\newcommand{\GapPairFiveNetCloser}{10}
\newcommand{\GapPairFiveNetSignP}{0.42}

\newcommand{\GapSpanOne}{1}

\newcommand{\GapSpanFive}{2}

\newcommand{\GapWhPairOneNetCloser}{7}

\newcommand{\GapWhPairThreeNetCloser}{8}

\newcommand{\GapWhPairFiveNetCloser}{10}

\newcommand{\GapElSvLow}{0.117}
\newcommand{\GapElSvHigh}{0.173}
\newcommand{\GapElShLow}{0.135}
\newcommand{\GapElShHigh}{0.169}
\newcommand{\GapElSvVsShLo}{$-$0.09}
\newcommand{\GapElSvVsShHi}{+0.12}

\newcommand{\SpecSoundN}{53}

\newcommand{\SpecSoundWins}{47}
\newcommand{\SpecGainLo}{11}
\newcommand{\SpecGainHi}{12}

\newcommand{\GapNsOneRefFactor}{4.7}

\newcommand{\GapNsThreeRefFactor}{2.8}

\newcommand{\GapNsFiveRefFactor}{2.2}

\newcommand{\GapBlNetAutWinTieMean}{0.99}
\newcommand{\GapBlOneAutTabMean}{1.19}

\newcommand{\GapBlOneAutWinTieMean}{1.14}

\newcommand{\GapBlThreeAutTabMean}{1.58}

\newcommand{\GapBlFiveAutTabMean}{2.13}

\newcommand{\GapBlFiveAutWinTieMean}{1.58}

\newcommand{\TailLineOneAutUnitPeakCloser}{8}

\newcommand{\LoShortWindowN}{8}

\newcommand{\LoPoolLowClosePctLo}{54}
\newcommand{\LoPoolLowClosePctHi}{68}
\newcommand{\LoPoolLowBigPctLo}{10}
\newcommand{\LoPoolLowBigPctHi}{26}
\newcommand{\LoPoolLowBigNetPctHi}{2}
\newcommand{\LoPoolLowFactorLo}{1.5}
\newcommand{\LoPoolLowFactorHi}{2.8}

\newcommand{\GapNsTenRefFactor}{1.9}

\newcommand{\GapVmVoigtMedln}{0.123}
\newcommand{\GapVmPairVoigtThreeCloser}{18}

\newcommand{\GapVmPairVoigtFiveCloser}{16}

\newcommand{\gapone}[1]{\num[round-mode=places,round-precision=1]{#1}}%
\newcommand{\gapdiff}[2]{\the\numexpr#1-#2\relax}%

\hypersetup{pdftitle={Learning the inelastic background of XPS survey spectra: a neural background model trained on paired-simulation zero-loss labels},pdfauthor={Markus Valtiner}}
\begin{document}
\setlength{\dbltextfloatsep}{14pt plus 2pt minus 2pt}\setlength{\textfloatsep}{14pt plus 2pt minus 2pt}
\raggedbottom
\title{Learning the inelastic background of XPS survey spectra: a neural background model trained on paired-simulation zero-loss labels}
\author{Markus Valtiner}
\email{valtiner@iap.tuwien.ac.at}
\affiliation{Institute of Applied Physics, TU Wien, Wiedner Hauptstra\ss e 8--10, 1040 Vienna, Austria}
\date{29 December 2026}

\begin{abstract}
Background subtraction makes quantitative x-ray photoelectron spectroscopy (XPS) operator
dependent: the Shirley and Tougaard constructions need a fit window and anchor points for every
spectrum. This work aims to remove this choice by learning the background. Running the
electron-transport code SESSA on the same sample with and without inelastic scattering gives the
extrinsic background, bridged under the photoemission lines by interpolation. bg-NN, a one-dimensional U-Net trained on such labels, infers the background of a whole survey with blanked peaks and takes no operator input. On \BlindN{} blind materials simulated after the model was frozen, its mean under-peak error is $\BlindMaskNN\times10^{-3}$ of the spectrum maximum (automatic mask); a straight line across the mask reaches \gapone{\GapBlOneAutTabMean} to \gapone{\GapBlFiveAutTabMean}. On clean simulations of ten held-out element lines, bridging the blanked peaks gives a lower mean error than wide-window classical backgrounds, whichever bridge is used. Under counting noise bg-NN's errors stay below wide-window Tougaard; at low count rates they exceed $10\times10^{-3}$ in \LoPoolLowBigNetPctHi\% of cases, a straight line's in \LoPoolLowBigPctLo{} to \LoPoolLowBigPctHi\%. On noisy held-out surveys its error over all masked channels is \GapNsTenRefFactor{} to \GapNsOneRefFactor{} times lower than the line's (reference mask). On measured element standards, line-area ratios within one spectrum deviate from SESSA by typically \RatDevSv\% with this background, \RatDevTie\% when it is tied to the integration window and \RatDevSh\% with per-line Shirley: no gain in accuracy. Masking, normalization and interpolation limit this first version; simulations with more complete physics could improve the labels. Weights, labels and evaluation record are public.
\end{abstract}

\maketitle

\section{Introduction}

Quantitative x-ray photoelectron spectroscopy (XPS) extracts atomic concentrations from peak areas, and every peak area
depends on the background subtracted beneath the line. Unlike peak models, the
background under a peak is not measurable even in principle: the analyst
extrapolates it from the spectral wings using a construction (linear, Shirley
\citep{shirley1972, proctor1982}, Tougaard \citep{tougaard1988universal}) whose assumptions
are known to be approximations.

This work treats background subtraction as a supervised learning problem: the inelastic background under a photoemission line cannot be measured, but a transport simulation of the same sample, with and without the electrons that lost energy, gives it next to the line, and interpolation bridges it under the line.

The usual constructions have two practical problems. First, every construction
demands per-spectrum operator choices (window endpoints, background anchor points, the
inelastic-scattering cross-section parameter) that propagate directly into
concentration errors and are a documented source of inter-laboratory spread
\citep{powell2009bgI, powell2009bgII, baer2019, major2020, shard2020}. Second, the constructions embed fixed physics:
Shirley sets the background at each energy proportional to the integrated peak intensity at higher
kinetic energy, which is equivalent to a loss kernel that is constant over the window, and
the two-parameter ``universal'' Tougaard cross-section assumes one smooth loss function for
all materials. Both assumptions fail by material class, as quantified below.

Electron-transport simulation offers a way out. SESSA (Simulation of Electron Spectra for Surface Analysis) \citep{smekal2005, werner2024sessa}
solves the kinetic transport problem for a user-defined sample and geometry
\citep{werner2001}, and, crucially for this work, can be run twice on the identical
system: once with full inelastic scattering and once transporting only electrons that
undergo no inelastic collision (zero-loss), the $n=0$ partial intensity of the partial-intensity approach \citep{werner1995pia, werner2005pia}. The difference of the two simulated spectra is
the inelastic background \emph{as SESSA models it}, with no Shirley- or Tougaard-type
construction in the label chain. This gives what measured data never can: a supervised
label for the background away from the lines and, bridged by interpolation between the transport-computed flanks, under the peaks, exact with respect to the simulation outside the bridged channels, and only
as faithful to real spectra as SESSA's transport physics and loss functions
(Sec.~\ref{sec:labelfid}).

This is used here to train bg-NN, a 1-D U-Net \citep{ronneberger2015} that maps a survey spectrum to its inelastic
background. Three design decisions matter:
(i) \emph{paired-simulation labels}, never Shirley/Tougaard pseudo-labels;
(ii) an \emph{inpainting formulation}: peak windows are blanked from the input, so
the network cannot follow peak shapes and infers the background from the surrounding spectrum; a straight line across the same mask is the simplest way to fill it and the baseline here; and
(iii) \emph{physics-grounded augmentation}: instrument resolution, energy-calibration
jitter, Poisson noise spanning three decades of count rate, an additive noise term, and
inelastic-mean-free-path scaling realized through additional SESSA anchor simulations
rather than ad-hoc distortions.

The train/validation/test split is grouped by \emph{material}, against data leakage \citep{kapoor2023leakage, meredig2018}: every geometry, anode and noise variant of a material stays on one side. The \nTestMat{} test materials were fixed a priori and never used for gradient updates or checkpoint selection; where they were later used to take design decisions, this is stated (Sec.~\ref{sec:split}), and \BlindN{} blind materials were added after the model was frozen.

The result is a background that is supervised rather than constructed. The following sections compare it with the classical constructions on clean held-out spectra (Sec.~\ref{sec:benchmark}) and under counting noise (Sec.~\ref{sec:noise}), and replace the fit window as an operator choice by a single, one-sided masking rule (Sec.~\ref{sec:zeroparam}). With that rule fixed, the survey inference takes no operator input and gives every user of the same model the same background, which is what automated analysis requires, whether it is run by scripted pipelines or by software agents that call analysis tools autonomously; such use is not tested here. On measured spectra, the comparison of line-area ratios with SESSA shows no gain over Shirley (Sec.~\ref{sec:measured}). bg-NN is a first version of the method: Sec.~\ref{sec:limitations} separates what limits the method itself from what limits the simulation.

\section{Related work}
\label{sec:related}

\paragraph{Classical backgrounds.} Shirley's iterative construction \citep{shirley1972,
proctor1982} and Tougaard's physically motivated loss-function integral
\citep{tougaard1987universal, tougaard1988universal} remain the field standards; practical guides \citep{tougaard2021review, engelhard2020, shard2020, tougaard2018survey}, systematic comparisons \citep{tougaard1993, seah1999}, advice on curve fitting \citep{major2020fit} and studies of the spread caused by the choice of background \citep{powell2009bgI, powell2009bgII} exist. The two-parameter
universal cross-section ($C=1643$\,eV$^2$)~\citep{tougaard1987universal} was always
understood as a compromise; material-resolved \citep{tougaard1991xsec} and three-parameter cross-sections \citep{tougaard1997universality} exist precisely because
free-electron materials with sharp plasmons (Al, Si) are not represented by the universal shape; measured cross-sections of elemental metals scatter around it \citep{seah2000bgII}, and a background built from them improves the agreement with calculated intensities \citep{seah2001qxps}. Other work fits the background: QUASES \citep{tougaard1996quases, zborowski2022quasessessa} and optimized cross-sections \citep{zborowski2021xsec} for in-depth composition, active backgrounds fitted together with the peaks, with their uncertainty \citep{herreragomez2014, herreragomez2025narrow, guzmanbucio2026, herreragomez2020unc}, constructions that include intrinsic excitations \citep{gnacadja2020, gnacadja2022, castle2000}, and a revised Shirley construction \citep{vegh2006}. For the active Shirley method \citep{murakami2019activeshirley} and for a ramp-sum background \citep{matsumura2023} the window has been automated, and information criteria choose the peak-and-background model \citep{shinotsuka2020bic}. All of these construct the background per spectrum, from a model or a window; where the window is automated, a criterion takes the place of the operator.

\paragraph{Machine learning.}
Existing XPS networks address identification and quantification, not the background: composition regression on synthetic surveys \citep{drera2020, simperl2025}, core-level analysis \citep{pielsticker2023, vakhrushev2024}, interpretation with language models \citep{decurto2024} and prediction of binding energies \citep{fouda2026}. In these networks the background is an input nuisance
the network learns to tolerate, or is removed classically before the network sees the
data \citep{saddiq2026}. In Bayesian estimation SESSA, or a surrogate trained on it, serves as the forward model of layer structures \citep{shinotsuka2023, machida2024, yoneda2026}, and spectral decomposition returns background parameters with their uncertainty \citep{machida2021}; there the background belongs to a model fitted to one spectrum. In neighboring spectroscopies networks approximate or extrapolate backgrounds in Auger \citep{belic2012} and electron energy-loss spectra \citep{vanderwielen2026}, parameterize the zero-loss peak \citep{roest2021}, correct Raman baselines \citep{wahl2020, chen2025raman} and replace refinement in powder diffraction \citep{dong2021pqnet}. Where these methods learn from labels, the labels are synthetic baselines or extrapolations, not a transport simulation of the background under the signal. To the author's knowledge, no published network predicts the XPS inelastic background
itself, over full surveys or otherwise.

\section{Methods}

\subsection{Background labels from paired SESSA simulations}
\label{sec:labels}
\label{sec:labelfid}
For each of \nMat{} material systems (elemental solids, oxides, nitrides, carbides,
silicides, III--V and II--VI semiconductors, binary/ternary/high-entropy alloys, and
layered overlayer systems), SESSA \citep{werner2024sessa}, version 2.2.2, was run twice on an identical
configuration: once converged with full inelastic scattering (spectrum $n_0$) and once
with the number of allowed inelastic collisions set to zero (zero-loss spectrum
$n_{\mathrm{zl}}$, which still contains elastically deflected electrons). The inelastic
background of the transport model is $b = n_0 - n_{\mathrm{zl}}$ on a common 2048-point
kinetic-energy grid (50--1486\,eV, 0.70\,eV per channel). Photoionization cross sections are SESSA's defaults, from Yeh and Lindau~\citep{yehlindau1985}, in all simulations except the control runs with Scofield's cross sections~\citep{scofield1976} in Sec.~\ref{sec:measured}. Each material was simulated
in up to \nPairsPerMatMax{} configurations (median \nPairsPerMatMedian): emission angles $0$--$60^\circ$, Al\,K$\alpha$ and Mg\,K$\alpha$
excitation, and contamination-overlayer and substrate variants, giving \nDatasetPairs{} labeled
pairs (1338 distinct settings; 216 pairs repeat the settings of another pair of the same material, so that no repeat crosses the split).

The two runs are simulated independently, so the zero-loss peak of the full run differs from that of the zero-loss run by \ZlDevMinPct--\ZlDevMaxPct\% on the ten benchmark lines. Every label is therefore built by \emph{peak-matched} subtraction, which fits the zero-loss template to the full spectrum, and the channels within $\pm4.5$\,eV of each zero-loss maximum are replaced by a shape-preserving monotone (PCHIP) interpolation \citep{fritsch1980} anchored on the background either side. Peak matching and the interpolation are part of how the label is defined, and all benchmarks score against the labels as defined here. Supplementary Sec.~S12 gives the procedure, its validation and a correction at Auger lines.

\paragraph{What the label contains.}
The label is the \emph{extrinsic} inelastic background of SESSA's transport model:
intensity from photoelectrons that lost energy in inelastic collisions on the way out. It
contains no intrinsic losses (shake-up and shake-off satellites, intrinsic plasmons~\citep{simonsen1997}),
no true-secondary cascade and no instrumental contribution beyond the simulated line width. SESSA offers surface excitations as an option \citep{wernerpowell2021}; no label run of this work used it.
SESSA's single zero-loss line per subshell carries the total subshell intensity, so intrinsic
satellites are part of the line, not of the background, in the convention used here
(Sec.~\ref{sec:inpainting}). Measured spectra contain all the missing terms: on the oxygen-free VersaProbe
standards used in Sec.~\ref{sec:measured}, the inelastic step 8--30\,eV below the principal
line per unit peak area is a median \StepRatioMedian$\times$ SESSA's
(\StepRatioMin--\StepRatioMax$\times$ over \nStepStd{} standards). The accuracy of the methods can be ranked only where the background is known, that is against SESSA. Measured spectra have no known background. They test two other things (Sec.~\ref{sec:measured}): how well the area ratios of lines within one measured spectrum agree with SESSA's, and how much these ratios depend on the integration window; the second needs no simulation.

\paragraph{Which loss function the labels carry.} SESSA takes the differential inverse
inelastic mean free path from its optical-data database where a material is listed and falls
back to Tougaard's universal cross-section otherwise \citep{werner2024sessa}: \nShapeOptical{} of the \nShapeMaterials{} bulk materials carry optical loss functions, \nShapeUniversal{} and both oxide overlayers the universal kernel (Supplementary Sec.~S12). Every line of Table~\ref{tab:narrow} comes from a material with optical data, as does SiO$_2$; TiO$_2$, Al$_2$O$_3$, Cu$_2$O, the alloys and most other compounds carry the universal kernel, the same one the Tougaard construction uses, so their agreement with a Tougaard background is a same-kernel result.
In a layered sample SESSA, with its default setting, applies the loss function of the uppermost layer at all depths. The 864 of the \nDatasetPairs{} pairs that are covered by CH$_2$ therefore carry the universal kernel whatever the material below is, and the dataset holds no example of a sharp substrate loss structure below a thin contamination layer, which measured spectra can show. The learned background is, for the samples with the universal kernel, a learned
\emph{transport} solution with the universal kernel (multiple scattering, depth
distribution and the step it produces), not a learned loss function.

\paragraph{What the label is under a line.} Under each zero-loss peak the label is an
interpolation, not a simulated quantity: within $\pm$4.5\,eV of every zero-loss maximum the
peak-matched difference is replaced by a shape-preserving (PCHIP) spline anchored on the surrounding
background, and the under-peak bins of the narrow benchmark are exactly these bridged channels.
Replacing the spline by a linear chord between the same anchors changes the label by
$\BridgeLinRes\times10^{-3}$ of the spectrum maximum on the \nBridgeRes{} lines with resolved
components (at most \BridgeAreaResMax\% of the line area) and by
\BridgeLinMergedLo--$\BridgeLinMergedHi\times10^{-3}$ on \BridgeMergedLines, where the two cuts
of the doublet merge into one 15-eV bridge (\BridgeAreaMergedMax\% of the area); a Shirley-shaped
bridge, proportional to the integrated zero-loss intensity at higher kinetic energy and matched at
both ends, differs by \BridgeShRes{} and \BridgeShMergedLo--$\BridgeShMergedHi\times10^{-3}$.
The label convention therefore sets a floor of $\BridgeLinRes\times10^{-3}$ (resolved lines) to
$\BridgeLinMergedHi\times10^{-3}$ (merged doublets) below which under-peak differences carry no information; all
quoted area errors carry the same convention uncertainty. The network's error on the resolved lines
(\BridgeNNRes) sits at that floor and is the same against the spline and the chord label
(\BridgeNNvsLinRes), so its residual is model error rather than a learned spline shape, while
windowed Tougaard (\BridgeTgRes) is about twice as high and linear (window) and Shirley about seven and nine times; on Ti and V the network reproduces the spline convention, so part of its advantage over
Tougaard on merged doublets is convention rather than physics.

A fault in how input was passed to SESSA was found after the benchmark was frozen; repeating the simulations without it changes no score beyond the scatter between single trained networks, so the model was kept as trained (Supplementary Sec.~S13). 

\begin{figure*}[t]
\centering
\includegraphics[width=\textwidth]{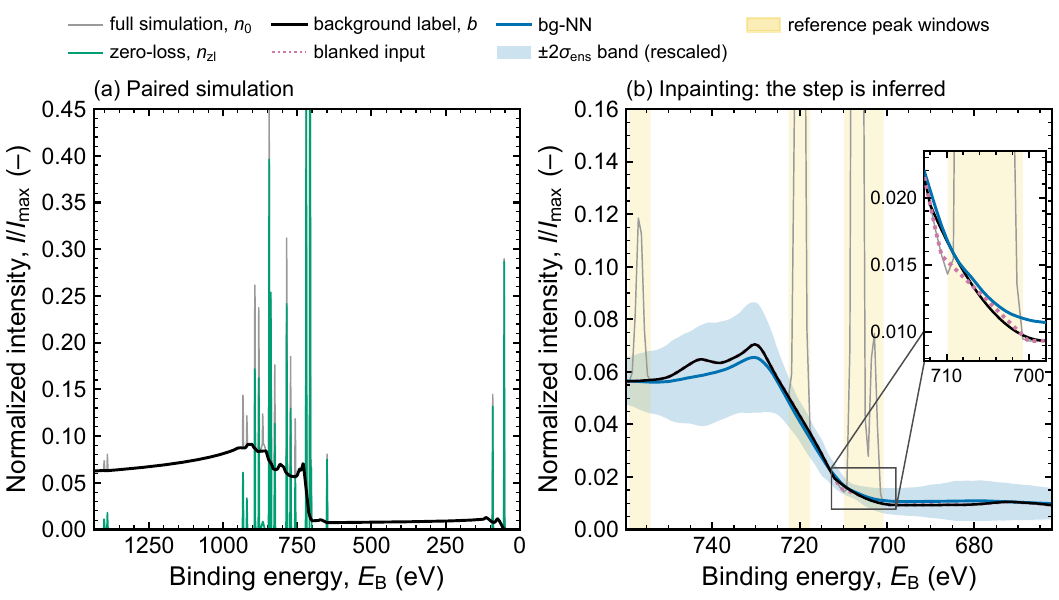}
\caption{The bg-NN construction, shown for held-out Fe. (a)~Paired SESSA runs give the
background label as the peak-matched difference between the full simulation and the
zero-loss transport ($b=n_0-n_{\mathrm{zl}}$); no Shirley or Tougaard construction enters the label, which is bridged by interpolation within $\pm4.5$\,eV of each line maximum
(peaks clipped). (b)~At inference the reference peak windows (from $n_{\mathrm{zl}}$;
shaded) are blanked from the input (dotted; enlarged in the inset), so the inelastic step across the Fe~2p lines
is \emph{inferred} from the surrounding loss structure; the band is the ensemble
$\pm2\sigma_{\mathrm{ens}}$ rescaled by $k_\sigma=\SigmaInflation$ (Sec.~\ref{sec:unc}), the
black curve the label. $E_{\mathrm{B}}$: binding energy; intensities $I$ are normalized to the spectrum maximum $I_{\max}$. In (b), bg-NN lies above the label by about $1\times10^{-3}$ between 705 and 678\,eV, on the low-binding-energy side of the Fe~2p lines, and below it by up to $6\times10^{-3}$ between 750 and 728\,eV. Under Fe~2p$_{3/2}$ the straight line across the mask (dotted) follows the label more closely than bg-NN.}
\label{fig:method}
\end{figure*}

\subsection{Physics-grounded augmentation}
\label{sec:augment}
Each labeled pair is expanded into 48 variants that sample instrument broadening, energy calibration, Poisson noise with peak count rates from 50 to $3\times10^4$\,counts/s per channel, an additive noise term (Gaussian, 0.2 to 1.5\% of the spectrum maximum) and the inelastic mean free path (IMFP); the noise is applied to the input only. This yields \nDatasetSpectra{} spectra, of which \nTrainSpectra{} (training materials only) are used for optimization. The simulated lines (full width at half maximum, FWHM, \SessaFwhm\,eV) are broader than the core lines of a modern monochromated spectrometer, so they are re-rendered at narrower widths; the background label is left unchanged, so its loss onset remains that of SESSA's broader line. Supplementary Sec.~S14 gives the distributions, and Sec.~\ref{sec:revision} compares this choice with three alternatives.

\subsection{Inpainting formulation and the peak mask}
\label{sec:inpainting}
Peak windows (Fig.~\ref{fig:method}) are detected on the zero-loss spectrum (every local
maximum above $10^{-3}$ of the global maximum, window cut at 1\% of local peak height) and
blanked from the \emph{input}: a straight line across the mask replaces the channels of each window. The network
therefore sees a peak-free spectrum and predicts the background everywhere, including under
the blanked lines: it cannot track peak shapes, and the characteristic inelastic
\emph{step} across each line is inferred from the surrounding spectrum. Supervision is applied on all bins (the label is defined everywhere), with a
second-difference smoothness penalty ($\mu=10^{-3}$) that suppresses noise-following
without washing out the step.

\paragraph{Peak mask at inference.} Training masks come from the zero-loss spectrum, which a
measurement does not provide, so at inference the mask is computed from the measured
spectrum itself. The rule finds peaks by their prominence: at least 2\% of the global maximum and, within a 41-channel window, at least five times the local noise. Each window is taken at 75\% of the prominence, capped at two single-component widths on either side of the apex (the width follows from the curvature at the apex, so that a doublet is the union of two component windows) and dilated by 3 bins ($\sim$2\,eV). A broad, weak bump 5--40\,eV on the high-binding-energy side of a peak at least three times as prominent is taken as a loss replica and is not masked. Satellites within two component widths of their line are masked with it, which is the convention consistent with the training label \citep{aberg1967, valtiner_rsf}; a satellite further away generally stays in the input and counts as background, because in the spectrum alone it cannot be told from the onset of extrinsic loss. These masks are called the reference mask (zero-loss windows, used for training and for all simulated benchmarks unless stated otherwise) and the automatic mask (the rule above). An optional \emph{local mask} for weak lines and the \emph{uncapped rule}, the same search without the cap, the noise condition and the replica test, are described in Supplementary Sec.~S15.

\subsection{Architecture, training and conventions}
\label{sec:arch}
bg-NN is a 1-D U-Net: three down/up-sampling stages of double
convolutions (kernel 5, channels 32--256, batch norm, ReLU), skip connections and a
linear output head, with \paramsM{}\,M parameters. Inputs and labels are normalized to the spectrum maximum $I_{\max}$. The prediction is the ensemble mean of \nEnsemble{} members and the per-bin
uncertainty the ensemble standard deviation $\sigma_{\mathrm{ens}}$
\citep{lakshminarayanan2017}. Inference on one 2048-point survey takes \TimeCpuEnsemble\,ms on a single CPU core. A fixed three-point filter on each member's output removes a weak ripple of the decoder; training, filter and decoder are described in Supplementary Secs.~S14 and S1.

\paragraph{Line-shape conventions and model lineage.} The training peaks are Gaussian, so
the network learns that the level just outside a line equals the background. A second model is also trained with Lorentzian lifetime wings on the peaks (Lorentzian FWHM
$\gamma\sim\log\mathcal{U}[0.05,1.5]$\,eV), which is meant to leave the tails to the peak model. The two are called the Gaussian and the Voigt convention. The second is meant for spectra whose lines are fitted with Voigt or Doniach--\v{S}unji\'{c} profiles \citep{doniach1970}. The program that runs bg-NN (The Analyst~\textbar{}~XPS, Data Availability Statement) starts with the Voigt convention because its lines are fitted with Voigt or Doniach--\v{S}unji\'{c} profiles, whose tails belong to the peak. This is a choice of convention, not of accuracy: scored against the labels of this paper, which follow the Gaussian convention, the Voigt-convention model is less accurate (Supplementary Table~S3). In a peak fit the program then replaces this first background by one from the Gaussian-convention model (wing handoff, Sec.~\ref{sec:measured}); without a fit, the Voigt-convention background stays.

All benchmarks in this paper are for the Gaussian-convention ensemble. The model trained on all \nTrainMat{} training materials is called the generalist where the distinction matters; further training at a low learning rate on simulations of one material system gives a specialist (Sec.~\ref{sec:specialist}).

\subsection{Leakage-controlled data split and its use}
\label{sec:split}
All splits are grouped by \emph{material}: the up to \nPairsPerMatMax{} simulated configurations and all 48
augmentations of a material always land on the same side. The \nTestMat{} test materials
(Cu, Fe, Ni, Mo, Au, Ti, V, Si, Ge, Mg; SiO$_2$, TiO$_2$, Fe$_2$O$_3$, ZnO, Ta$_2$O$_5$;
GaN, Si$_3$N$_4$, SiC; 304 steel; SiO$_2$/Si) were fixed before training and never used for
gradient updates or checkpoint selection; a random \nValMat{}-material validation set
selects the best of \epochs{} epochs; the remaining \nTrainMat{} materials are used for training. Two caveats are stated
explicitly. First, the split is grouped by material \emph{system}, not by phase: several
test phases also occur in training as a substrate or overlayer of a layered system (Ti,
Mo and Ni under thin oxides, Fe under Cr$_2$O$_3$, Cu under Cu$_2$O and as a film on Al, Si
and SiC as substrates), and elements shared between a test material and a chemically different training
material (Fe metal in test, FeO in training) are allowed. Table~\ref{tab:narrow} marks the
affected lines; only Au, V, Ge and Mg among the ten benchmark lines have no such partner, and
on those four bg-NN and windowed Tougaard split two and two. Second, the held-out materials
served as the development set for a small number of design decisions taken after inspecting their scores: the decoder (Supplementary Sec.~S1), the inference-side mask
rule and its dilation (Sec.~\ref{sec:zeroparam}), the rejection of runtime augmentation
(Supplementary Sec.~S2), the global $\sigma$ rescaling (Sec.~\ref{sec:unc})
and the line-width revision (Sec.~\ref{sec:revision}). The reported numbers are therefore
development-test numbers. The split is listed in the replication record of this article (Data Availability Statement).

\subsection{Baselines, metrics and names}
\label{sec:baselines}
bg-NN is compared with the three constructions analysts actually use: linear (one chord between the ends of the analysis window, called \emph{linear (window)} below, in contrast to a \emph{straight line across the mask}, which bridges only the blanked channels), iterative
Shirley \citep{proctor1982}, and universal Tougaard with
$b_{\mathrm{T}}(E)=B\int_E^{\infty}K(E'-E)\,j(E')\,\mathrm{d}E'$, $K(T)=T/(C+T^2)^2$,
$C=\SI{1643}{\electronvolt\squared}$, $T$ the energy loss and $j$ the spectrum \citep{tougaard1987universal}. In Tables~\ref{tab:narrow} and \ref{tab:analyst} the integral is taken over the whole signal in the window, and a factor and a constant are chosen so that the background meets the data at both ends. Two Tougaard variants appear. \emph{Windowed
Tougaard} (and windowed Shirley and linear (window)) is anchored at the 3-channel-averaged endpoints of
a fit window. Two window protocols are used, and the paper is explicit about which: the
\emph{analyst window}, one fixed rule for every construction (the window ends $k=\AWRuleK$
half-maximum widths of the principal line beyond the outermost zero-loss component of the
line group, that is spin-orbit partner, multiplet and satellite components an analyst sees in the
spectrum; \AWWidthMin--\AWWidthMax\,eV wide on the ten benchmark lines), and the
\emph{wide window}, extending 25\,eV beyond the principal line (doublet), which includes the
loss region Tougaard's scaling draws on. Neither is tuned per line; the window ladder
$k=2$--8 and the wide window together span the range an analyst might choose. The best of them, called the \emph{best window}, is reported as well; it is chosen per line and method against the simulated truth, which an analyst cannot do. 
In both windows level and height of the Tougaard background are set by the window ends, not by its tabulated $B$. In the analyst window the maximum of the loss curve, 23\,eV from the line, lies outside the window for \LoShortWindowN{} of the ten lines. The method was designed for wide energy ranges, so its result there is that of a common fitting practice and not a test of the method. \emph{Survey Tougaard} is a
single survey-wide construction scaled at the low-kinetic-energy end of the survey (a factor only, no constant); it is
used where no fit window exists (in-gap, noise-ladder and specialist comparisons).

\paragraph{Metrics.} Intensities $I$ are normalized to the spectrum maximum $I_{\max}$. The
headline metric is the RMS deviation from the label $b$ \emph{in the
masked under-peak region only\nocorr}, the region that determines peak areas, evaluated per
line and averaged over lines: the \emph{under-peak RMS error} $\varepsilon_{\mathrm{up}}$,
quoted in units of $10^{-3}\,I_{\max}$. On the augmented test set the same deviation is
pooled over all masked bins of all spectra (\emph{in-gap RMS error}
$\varepsilon_{\mathrm{gap}}$). Survey-wide comparisons use the RMS over the whole survey
relative to the mean label, $\varepsilon_{\mathrm{s}}$ (\%). The background-induced area
error is $\Delta A/A$, where $A$ is the zero-loss area of the line and $\Delta A$ the
difference between the area extracted above the background and $A$; its absolute value is reported. Unless stated otherwise, simulated benchmarks blank the \emph{reference} peak windows,
computed on the zero-loss spectrum; this is information unavailable at inference, and the
cost of the automatic mask is reported separately (Sec.~\ref{sec:zeroparam}). The dilation study of Sec.~\ref{sec:zeroparam} and the noise study of Sec.~\ref{sec:weak} use the uncapped rule; the automatic mask is scored on every simulated benchmark in Sec.~\ref{sec:zeroparam}.

\paragraph{Region mode.} Because in practice analysts fit \emph{regions}, not surveys, bg-NN is evaluated both as the raw survey inference and in region mode: the shape
comes from a single full-survey inference, and the level is re-pinned by an additive linear
ramp through the averaged (three-channel) window endpoints. This is called \emph{anchored
bg-NN}. The classical windowed constructions are anchored on the same three-channel-averaged endpoints.

\paragraph{Fairness.} All methods are evaluated at the \emph{same, a-priori-fixed} window,
whereas practicing analysts tune the window per spectrum and method. With the window chosen per line against the truth, windowed Tougaard reaches $\AWTgOracle\times10^{-3}$, close to the anchored network on the fixed rule ($\AWNNARule\times10^{-3}$), which with the same freedom reaches $\AWNNAOracle\times10^{-3}$; with SESSA's own loss kernel, which is not available for an unknown sample, Tougaard is below the survey inference on \DTgKBeatsNNTOne{} of the \DTgKNLines{} lines on the wide window (Supplementary Sec.~S5). The comparison is therefore a fixed-protocol comparison: it shows
what each construction delivers \emph{without} the operator choices whose spread is the
problem, not which is best when tuned.

\paragraph{Code.} The analysis, training and figure code of this work was written, and its results were re-run and checked, with large language models (Claude, Anthropic) under the author's direction; the section ``Use of AI Tools'' at the end gives the versions, the period and what they were used for.

\subsection{Measured standards}
\label{sec:standards}
The test on measured spectra (Sec.~\ref{sec:measured}) uses the element standards of the companion
study \citep{valtiner_rsf, farkas_thesis}: \nStd{} sputter-cleaned (Ar$^+$) polycrystalline standards
(\StdTrainList, \StdTestList, \StdValList) measured on a PHI VersaProbe~III with
monochromated Al\,K$\alpha$ radiation at an emission angle of 45$^\circ$ (source--analyser angle
45$^\circ$) as detailed surveys at a pass energy of 27\,eV and 0.1\,eV steps, recorded in two halves and merged (Supplementary Sec.~S20). Standards with an oxide in their own spectrum (O\,1s
above 10\% of the graphite C\,1s) are not used. For the network the survey is rebinned onto
the 0.70\,eV simulation grid, each grid channel carrying the mean of the measured spectrum over
its own width. Of the
\nStd{} standards, \nStdTest{} (\StdTestList) are held-out test materials of the simulation
split, \nStdTrain{} (\StdTrainList) are training materials and \nStdVal{} (\StdValList) are
validation materials; the measured test is therefore not blind with respect to the elements,
only with respect to the instrument, the line shapes and the surface state.

\section{Results}

\subsection{Where classical constructions fail against simulated truth}
\label{sec:whyfail}
Survey-wide, Shirley deviates from the simulated background by a median \ShirleySurveyMedianAll\% across \nSurveyMats{} materials and Tougaard by \TougaardSurveyMedianAll\%. Tougaard's errors concentrate in the free-electron materials with sharp plasmons (Supplementary Fig.~S1), the universality-class picture of \citet{tougaard1997universality}; for most gapped materials SESSA used the universal kernel itself, so the agreement there is by construction. The learned background does not resolve sharp plasmon losses either, and Mg is its worst elemental material (Supplementary Sec.~S6).

\subsection{Held-out benchmark on clean surveys}
\label{sec:benchmark}
\begin{figure*}[t]
\centering
\includegraphics[width=\textwidth]{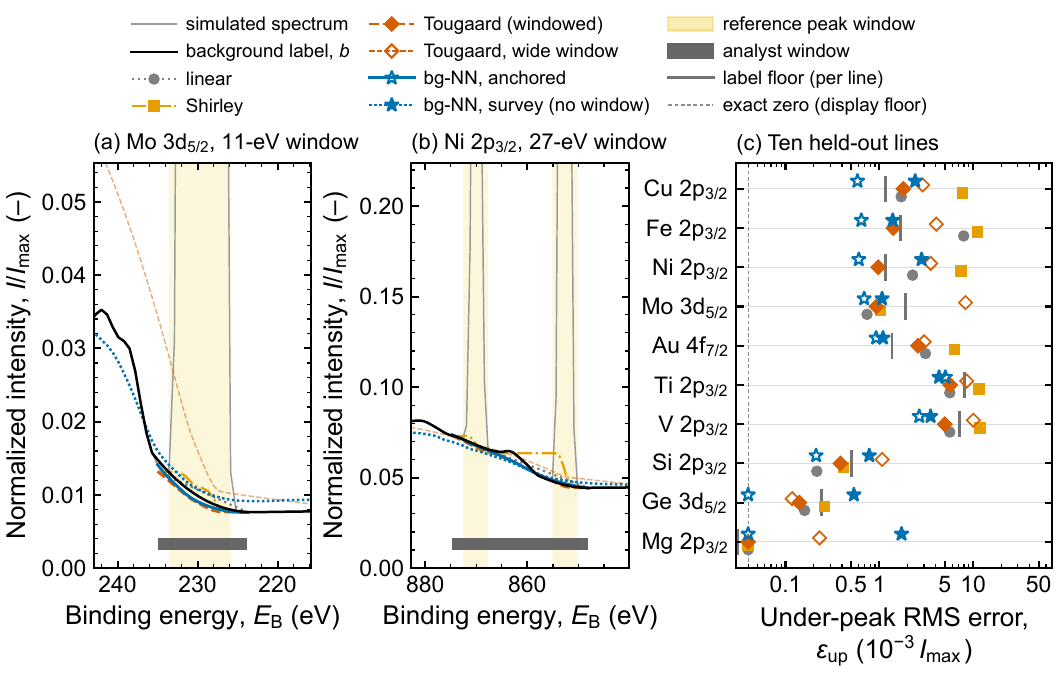}
\caption{Held-out narrow-window benchmark on the analyst window. (a,\,b)~Mo\,3d$_{5/2}$ and Ni\,2p$_{3/2}$
(peaks clipped; reference peak windows shaded; the analyst window of Table~\ref{tab:analyst}
marked by the grey bar, panels shown $\pm$8\,eV around it): linear (window) (dotted), Shirley
(dash-dot), windowed Tougaard (dashed) and the network anchored to the same window (blue,
solid), all with 3-channel-averaged endpoints, against the label (black); the window-free
survey inference (blue, dotted) and the wide-window Tougaard (thin dashed) are drawn over the
wide window for comparison; the legend pairs each construction's line style in (a,\,b) with its
marker in (c). (c)~Under-peak RMS error $\varepsilon_{\mathrm{up}}$ for all
\nNarrowLines{} held-out principal lines on the analyst window (log scale; the dashed grey line is the display floor of the log axis, where exact zeros are drawn, not the label-convention floor; the short grey bars mark each line's label-convention floor, which for Mg\,2p$_{3/2}$ lies below the display floor and is not drawn; markers
offset vertically within a row for visibility): the anchored network (open stars) is lowest or tied at printed precision on every line (Table~\ref{tab:analyst}; ties: Supplementary Sec.~S16), and lower by more than the line's own label-convention floor than windowed Tougaard, linear (window) and Shirley on \AWNNAWinsAboveFloorTg, \AWNNAWinsAboveFloorLin{} and \AWNNAWinsAboveFloorSh{} of the \nNarrowLines{} lines;
the survey inference (filled stars) needs no window, and the
wide-window Tougaard (open diamonds) shows what the 25-eV protocol cost it. The straight line across the mask is not drawn (Supplementary Table~S11). $E_{\mathrm{B}}$: binding energy; $I_{\max}$: spectrum maximum, to which intensities and errors are normalized.}
\label{fig:benchmark}
\end{figure*}

Tables~\ref{tab:narrow} and \ref{tab:analyst} and Fig.~\ref{fig:benchmark} summarize the
narrow-window comparison on the \nNarrowLines{} principal lines of the elemental test
materials, on noise-free surveys, where the endpoint anchors of the classical constructions
are exact. Blanking the peak and bridging the gap gives a lower mean under-peak error than linear (window), Shirley and universal Tougaard in the wide window, whichever bridge is used: with a straight line, PCHIP or the network it is at most $\GapClFiveAutTabTieMean\times10^{-3}$, against \NarrowLinear, \NarrowShirley{} and $\NarrowTougaard\times10^{-3}$. Against Tougaard this does not hold on every line, nor on the compounds, most of which carry Tougaard's own loss curve in the simulation.

The simplest bridge is a straight line between the ends of the mask. On these clean spectra it is more accurate than the survey-wide bg-NN with one and three channels at each end, with either mask (\GapClOneAutTabMean{} and \GapClThreeAutTabMean{} against $\GapClNetAutTabMean\times10^{-3}$ with the automatic mask); with five channels and the automatic mask it is worse. Tied to the narrow analyst window and with the automatic mask, bg-NN has a lower mean error than the classical backgrounds and than a straight line across the mask, on the ten lines ($\GapClNetAutWinTieMean\times10^{-3}$, line \GapClOneAutWinTieMean{} to \GapClFiveAutWinTieMean) and on the \BlindN{} blind materials (\GapBlNetAutWinTieMean, line \GapBlOneAutWinTieMean{} to \GapBlFiveAutWinTieMean), and it needs no choice of channels at the mask ends. Against the line with one channel the lower mean rests on one line in each set, and on most of the ten lines the straight line is closer. With the reference mask there is no such advantage, and on measured standards none is seen (Sec.~\ref{sec:measured}). Supplementary Sec.~S16 gives the numbers for both masks, one to five channels and every line.

Clean simulated spectra favor every method that interpolates, bg-NN included: the simulated lines have no tails, so the level next to the mask differs little from the label for most lines, and under a line the label is itself an interpolation. The comparison tests how well the masked channels are bridged, not how well line intensity is separated from background.

The survey inference needs no window and
reaches a mean under-peak RMS of $\NarrowNN\times10^{-3}$ (median
$\NarrowNNMedian\times10^{-3}$; 95\% bootstrap interval of the mean over the lines \CINarrowMeanNNLo--$\CINarrowMeanNNHi\times10^{-3}$). On the analyst window, one fixed rule applied to every
construction (Table~\ref{tab:analyst}), the network anchored to it reaches $\AWNNARule\times10^{-3}$: lower than Tougaard on \AWNNAWinsTgRule{} of \nNarrowLines{} lines and lower than linear (window) and Shirley on \AWNNAWinsLin, but by more than the line's own label-convention floor (Sec.~\ref{sec:labelfid}) it is better than Tougaard only on \AWNNAWinsAboveFloorTg{}, than linear (window) on \AWNNAWinsAboveFloorLin{} and than Shirley on \AWNNAWinsAboveFloorSh{} of the lines. On the wide window (Table~\ref{tab:narrow}) the classical constructions
degrade because their endpoints then sit on loss
structure; the window-free inference is unaffected and has a lower error than Tougaard on \WinNNvsTg{} lines there
(paired exact Wilcoxon $p=\PNNvsTg$).

\begin{figure*}[t]
\centering
\includegraphics[width=0.96\textwidth]{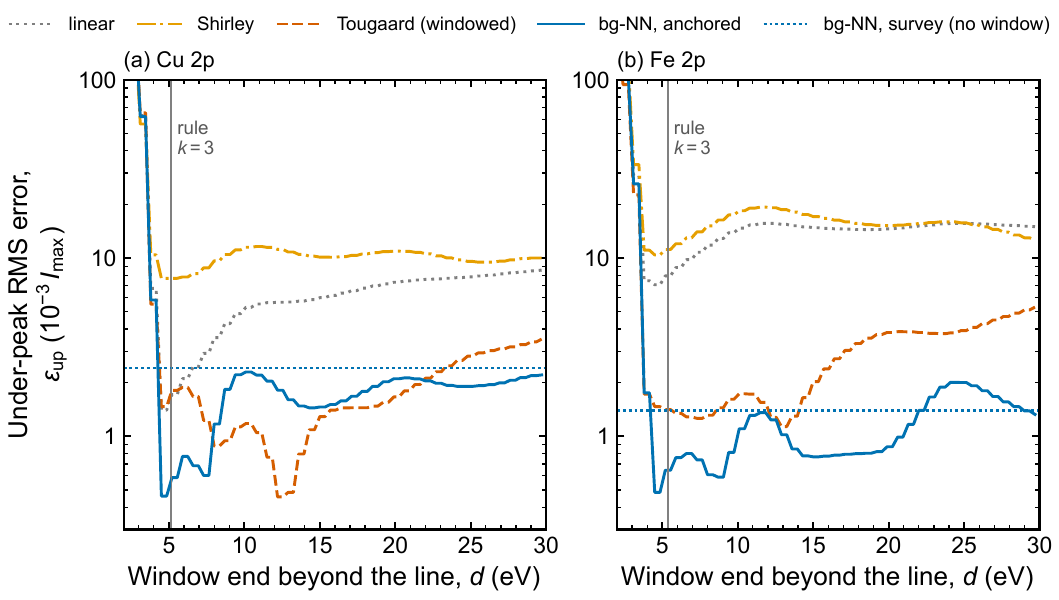}
\caption{What the window choice does to each construction. Under-peak RMS error $\varepsilon_{\mathrm{up}}$ (in $10^{-3}\,I_{\max}$, $I_{\max}$ the spectrum maximum; log scale) on
(a)~Cu\,2p and (b)~Fe\,2p of the held-out simulations (truth known) as the analyst moves both
window endpoints $d$\,eV beyond the outermost component of the line: linear (window) (dotted), Shirley
(dash-dot), windowed Tougaard (dashed) and the network anchored to the same window (solid),
all with 3-channel-averaged endpoints; the window-free survey inference (dotted blue, flat)
does not depend on $d$. The grey line marks the uniform rule of Table~\ref{tab:analyst}
($k=3$ line widths). Endpoints inside the line wings ($d\lesssim5$\,eV) break every endpoint construction alike. Beyond that, the error of the anchored network changes least with $d$ in absolute terms (by at most $1.7\times10^{-3}$). On Cu\,2p Tougaard has the lower error for $d$ from 8 to 22\,eV, on Fe\,2p the network has it throughout; at the largest $d$ Tougaard reaches $3.5\times10^{-3}$ (Cu) and $5.3\times10^{-3}$ (Fe). Shirley is 4.5 to 28 times higher than the network, and linear (window) approaches Shirley at large $d$.}
\label{fig:windowsweep}
\end{figure*}

What the window costs is the spread (Fig.~\ref{fig:windowsweep}): across the window ladder the same construction
moves by $\AWTgSpread\times10^{-3}$ (Tougaard), $\AWLinSpread\times10^{-3}$ (linear (window)) and
$\AWShSpread\times10^{-3}$ (Shirley) per line on average, $\AWNNASpread\times10^{-3}$ for the
anchored network, and zero for the survey inference, as for any background that needs no fit window; this is no merit of the network. The window freedom analysts use to make a
background ``look right'' is worth about as much as the differences between methods, and it
is this freedom, an active source of irreproducibility, that the survey inference removes. With ten
lines, six of them phase-partnered (Sec.~\ref{sec:split}), the $p$-values bound rather than
establish the margins; the label convention under the lines (Sec.~\ref{sec:labelfid}) sets a
floor of about $1\times10^{-3}$ below which the differences carry no information.

\paragraph{Blind set.} Because the held-out materials were used during development
(Sec.~\ref{sec:split}), a blind set was added after the model, the mask and the text were
frozen: \BlindN{} materials whose phases occur in none of the training, validation or test
systems, simulated once and evaluated once (last row of Table~\ref{tab:analyst}; Supplementary Sec.~S16). With the automatic mask the survey inference reaches $\BlindMaskNN\times10^{-3}$ mean under-peak error, with the reference mask $\BlindNN\times10^{-3}$ (median \BlindNNMedian) and \BlindAreaNN\% area
error, against $\BlindTg\times10^{-3}$ (median \BlindTgMedian; $\BlindTgExKCl\times10^{-3}$ without KCl, where the window edge lands on another line) and \BlindAreaTg\% for
wide-window Tougaard, $\BlindSh\times10^{-3}$ Shirley and $\BlindLin\times10^{-3}$ linear (window). On the analyst rule the anchored network reaches $\AWBNNARule\times10^{-3}$, Tougaard $\AWBTgRule\times10^{-3}$, linear (window) $\AWBLinRule\times10^{-3}$ and Shirley $\AWBShRule\times10^{-3}$. Here too a straight line across the mask is more accurate than the survey-wide bg-NN with one and three channels at each end (\gapone{\GapBlOneAutTabMean} and \gapone{\GapBlThreeAutTabMean} against $\BlindMaskNN\times10^{-3}$, automatic mask); with five the two are level (\gapone{\GapBlFiveAutTabMean}; Supplementary Sec.~S16). Survey-wide, survey Tougaard is
better than the network on most of these smooth-background compounds (median \BlindSurvTg\%
vs.\ \BlindSurvNN\%), so the survey-wide ranking depends on the material mix.

\paragraph{Peak areas and compounds.} The background-induced area error over the ten lines, mean $|\Delta A/A|$, is \AreaTg\% for windowed Tougaard, \AreaNN\% for the survey inference, \AreaNNA\% for anchored bg-NN, \AreaLin\% for linear (window) and \AreaSh\% for Shirley: Tougaard is ahead on this metric. Survey-wide bg-NN is better than Tougaard on every elemental test material and worse on \SurveyLossNNvsTgCompounds{} of the \nSurveyCompounds{} compounds and alloys, most of which carry Tougaard's own kernel.

\begin{table*}[t]
\centering
\caption{Under-peak RMS error $\varepsilon_{\mathrm{up}}$ vs.\ the simulated background on the
\emph{wide window} (25\,eV beyond the line), held-out materials ($\times10^{-3}$ of
spectrum maximum); bold = row minimum over all five columns of the upper part. Lower part: means over the same lines for a straight line across the mask with one, three and five channels at each end, and the number of lines on which it is closer to the label than the survey-wide bg-NN. It is not part of the comparison in bold; with one channel and the reference mask it is closer than bg-NN on \GapClOneRefTabCloser{} and closer than Tougaard on \GapClOneRefTabCloserTg{} of the \nNarrowLines{} lines. Lines marked $\dagger$ belong to
elements whose phase also occurs in training as a substrate or overlayer
(Sec.~\ref{sec:split}).}
\label{tab:narrow}
{\footnotesize\begin{tabular}{llrrrrr}
\toprule
Element & Line & \shortstack[r]{Linear\\(window)} & Shirley & Tougaard & bg-NN & bg-NN, anchored \\
\midrule
Cu$^\dagger$ & 2p$_{3/2}$ & 8.0 & 9.6 & 2.9 & 2.4 & \textbf{1.9} \\
Fe$^\dagger$ & 2p$_{3/2}$ & 14 & 16 & 4.1 & \textbf{1.4} & 1.7 \\
Ni$^\dagger$ & 2p$_{3/2}$ & 8.6 & 11 & 3.5 & 2.8 & \textbf{2.7} \\
Mo$^\dagger$ & 3d$_{5/2}$ & 31 & 43 & 8.3 & 1.1 & \textbf{0.90} \\
Au & 4f$_{7/2}$ & 6.2 & 7.0 & 3.0 & \textbf{1.1} & 1.3 \\
Ti$^\dagger$ & 2p$_{3/2}$ & 21 & 32 & 8.6 & 4.3 & \textbf{2.6} \\
V & 2p$_{3/2}$ & 16 & 22 & 10 & 3.5 & \textbf{3.1} \\
Si$^\dagger$ & 2p$_{3/2}$ & 14 & 12 & 1.1 & \textbf{0.78} & 2.1 \\
Ge & 3d$_{5/2}$ & 2.2 & 2.8 & \textbf{0.12} & 0.54 & 0.53 \\
Mg & 2p$_{3/2}$ & 2.1 & 2.3 & \textbf{0.23} & 1.7 & 1.6 \\
\midrule
Mean & & 12.3 & 15.7 & 4.2 & 2.0 & 1.8 \\
\midrule
 & & \multicolumn{3}{c}{Straight line across the mask} & & \\
\multicolumn{2}{l}{Mean over the ten lines} & 1 channel & 3 channels & 5 channels & bg-NN & bg-NN, anchored \\
\midrule
\multicolumn{2}{l}{Reference mask} & \GapClOneRefTabMean{} & \GapClThreeRefTabMean{} & \GapClFiveRefTabMean{} & \GapClNetRefTabMean{} & \GapClNetRefTabTieMean{} \\
\multicolumn{2}{l}{\quad closer than bg-NN, lines of 10} & \GapClOneRefTabCloser{} & \GapClThreeRefTabCloser{} & \GapClFiveRefTabCloser{} & & \\
\multicolumn{2}{l}{Automatic mask} & \GapClOneAutTabMean{} & \GapClThreeAutTabMean{} & \GapClFiveAutTabMean{} & \GapClNetAutTabMean{} & \GapClNetAutTabTieMean{} \\
\multicolumn{2}{l}{\quad closer than bg-NN, lines of 10} & \GapClOneAutTabCloser{} & \GapClThreeAutTabCloser{} & \GapClFiveAutTabCloser{} & & \\
\bottomrule
\end{tabular}
}
\end{table*}

\begin{table*}[t]
\centering
\caption{The same ten lines on the \emph{analyst window}: one fixed rule for every
construction ($k=\AWRuleK$ half-maximum widths beyond the outermost component of the line
group, 3-channel-averaged endpoints; window width in the second column), under-peak RMS error
$\varepsilon_{\mathrm{up}}$ ($\times10^{-3}$ of the spectrum maximum); bold = best construction on the window among those shown (straight line across the mask: Supplementary Table~S11). $\dagger$~Lowest error of the four constructions on any window of the ladder ($k=2$--8 and the wide window), that is, the \emph{best window} of Sec.~\ref{sec:baselines} for the construction that is most accurate on that line; no choice among these windows gives a lower error. The last two columns repeat the
wide-window Tougaard of Table~\ref{tab:narrow} and the window-free survey inference.
Last row: mean over the \nAWBLines{} lines of the \BlindN{} blind materials, simulated after the model was frozen (Sec.~\ref{sec:benchmark}); the wide-window mean of Tougaard is set by KCl, whose window edge lands on another line (\BlindTgExKCl{} without it).
}
\label{tab:analyst}
{\footnotesize\begin{tabular}{llrrrrrrr}
\toprule
Line & window & \multicolumn{4}{c}{uniform analyst window, $k=3$} & & \multicolumn{1}{c}{wide} & \multicolumn{1}{c}{none} \\
 & (eV) & \shortstack[r]{linear\\(window)} & Shirley & Tougaard & bg-NN anch. & best$^{\dagger}$ & Tougaard & bg-NN raw \\
\midrule
Cu\,2p & 30 & 1.7 & 7.7 & 1.8 & \textbf{0.6} & 0.6 & 2.9 & 2.4 \\
Fe\,2p & 27 & 7.9 & 11.2 & 1.4 & \textbf{0.6} & 0.6 & 4.1 & 1.4 \\
Ni\,2p & 27 & 2.3 & 7.5 & 1.0 & \textbf{0.6} & 0.5 & 3.5 & 2.8 \\
Mo\,3d & 11 & \textbf{0.7} & 1.0 & 0.9 & \textbf{0.7} & 0.4 & 8.3 & 1.1 \\
Au\,4f & 41 & 3.1 & 6.4 & 2.6 & \textbf{0.9} & 0.9 & 3.0 & 1.1 \\
Ti\,2p & 16 & 5.7 & 11.6 & 5.7 & \textbf{5.1} & 2.6 & 8.6 & 4.3 \\
V\,2p & 18 & 5.6 & 11.9 & 5.0 & \textbf{2.7} & 2.2 & 10.1 & 3.5 \\
Si\,2p & 10 & \textbf{0.2} & 0.4 & 0.4 & \textbf{0.2} & 0.2 & 1.1 & 0.8 \\
Ge\,3d & 10 & 0.2 & 0.3 & 0.1 & \textbf{0.0} & 0.0 & 0.1 & 0.5 \\
Mg\,2p & 8 & \textbf{0.0} & \textbf{0.0} & \textbf{0.0} & \textbf{0.0} & 0.0 & 0.2 & 1.7 \\
\midrule
mean & & 2.7 & 5.8 & 1.9 & 1.1 & & 4.2 & 2.0 \\
\midrule
 blind set, mean & & \AWBLinRule & \AWBShRule & \AWBTgRule & \AWBNNARule & & \BlindTg & \BlindNN \\
\bottomrule
\end{tabular}
}
\end{table*}

\subsection{Under counting noise}
\label{sec:noise}
\label{sec:gap}
\begin{figure}[t]
\centering
\includegraphics[width=\columnwidth]{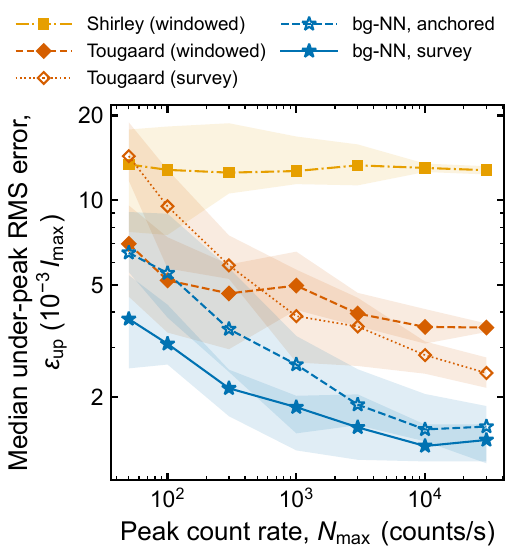}
\caption{Noise robustness on the held-out Poisson ladder (peak count rate $N_{\max}$ per channel; fixed 0.8\,eV resolution; median
under-peak RMS error $\varepsilon_{\mathrm{up}}$ (in $10^{-3}\,I_{\max}$) over the \nNoiseWLines{} principal lines, identical spectra for every
method; log scale, lines guide the eye; points: median over ten noise draws; shaded: from the smallest to the largest draw; the first draw is quoted in Sec.~\ref{sec:noise} where stated). Windowed Shirley and Tougaard use three-channel-averaged
endpoints; survey Tougaard is scaled on the three-channel average at the low-energy end; bg-NN is shown
as the survey inference (filled stars) and in the anchored region mode (open stars), which
inherits the endpoint noise.}
\label{fig:noise}
\end{figure}

Under each peak the input is blank by construction, so the network's output there is
pure inference. On the full augmented held-out set (\nTestSpectra{} spectra spanning
realistic resolution, calibration, and count-rate variation), the ensemble's in-gap RMS
of $\GapNNRMS\times10^{-3}$ beats a straight line across the mask by a factor
\GapLinearX{} on these mostly noisy spectra (one channel at each end; \GapNsThreeRefFactor{} with three, \GapNsFiveRefFactor{} with five and still \GapNsTenRefFactor{} with 10 or 20; pooled over all masked channels, reference mask, counting and additive noise as in training; on clean spectra the line with one or three channels is more accurate, Sec.~\ref{sec:benchmark}) and survey Tougaard, scaled on the three-channel-averaged low-energy end, by
\GapTougaardX{}. An analyst would use a window, so on a controlled Poisson ladder (Fig.~\ref{fig:noise}; peak count rates from \SI{\NoiseHighLevel}{\counts\per\second} down to
\SI{\NoiseLowLevel}{\counts\per\second}) the windowed constructions are scored with
three-channel-averaged endpoints on the identical spectra.

Windowed Tougaard is robust: in the first of ten noise draws its median under-peak RMS rises only \NoiseWTgDegrade-fold (\NoiseWTgHigh{} $\to$
$\NoiseWTgLow\times10^{-3}$). The raw survey inference of bg-NN rises
\NoiseWNNDegrade-fold (\NoiseWNNHigh{} $\to$ $\NoiseWNNLow\times10^{-3}$) and stays below
Tougaard at every count rate. The anchored region mode is less robust, because its endpoints
inherit the channel noise: at \SI{\NoiseLowLevel}{\counts\per\second} its median over \NoiseK{} noise draws is \NoiseLowKWNNAMed, against \NoiseLowKWNNMed{} for the survey inference and \NoiseLowKTgWinMed{} for windowed Tougaard ($\times10^{-3}$). On the analyst window (Sec.~\ref{sec:baselines}) windowed Tougaard starts level with the survey inference on
clean spectra ($\AWNTgHigh$ vs.\ $\AWNNNHigh\times10^{-3}$) and degrades \AWNTgDegrade-fold; the survey inference degrades \AWNNNDegrade-fold, is better from \SI{\AWNNNBeatsTgFrom}{\counts\per\second} downward, and the anchored network degrades \AWNNNADegrade-fold but stays below Tougaard at every count rate in the first draw; over ten draws bg-NN is ahead in all of them only at 30000 and 10000\,counts/s. On the ladder there is no count rate at which bg-NN has the lower median in all ten draws against each of the three straight lines (one, three and five channels; automatic mask, survey-wide); against the line with one channel it has at 100 and 50\,counts/s. From 3000\,counts/s down, survey-wide, bg-NN is closer in only \LoPoolLowClosePctLo{} to \LoPoolLowClosePctHi\% of the single cases, but it makes fewer large errors (above $10\times10^{-3}$ in \LoPoolLowBigNetPctHi\% of the cases, the line in \LoPoolLowBigPctLo{} to \LoPoolLowBigPctHi\%), and its pooled error is \LoPoolLowFactorLo{} to \LoPoolLowFactorHi{} times lower; tied to the window ends this does not hold against every line. This comparison was made after the results were known. Why the factor on the full set is larger was not separated (Supplementary Sec.~S17).

These results use the reference peak windows. With the automatic mask, whose noise condition keeps it from following the noise, the windowed ladder error at \SI{\NoiseLowLevel}{\counts\per\second}
is $\FixNoiseWNNLow\times10^{-3}$ on the wide window and $\AWNMaskNNLow\times10^{-3}$ on the analyst
window, below windowed Tougaard at every count rate on the former and from
\SI{\AWNMaskNNBeatsTgFrom}{\counts\per\second} downward on the latter.

\subsection{Why a deep model? An ablation across method classes}
\label{sec:mlbaselines}
Given simulated labels, background prediction is ordinary functional regression, so the
natural question is whether a simpler learner suffices. Supplementary Table~S17 compares five learners trained on the same blanked inputs and split. Under the peaks of clean surveys the best learned loss kernel has \KernelOverNN$\times$ the network's error, retrieval of the nearest training spectrum \KnnOverNN$\times$, so the network does not simply recall its library, and the best non-deep learner \BestMLOverNN$\times$. At \NoiseLowLevel\,counts/s noise dominates, and the linear and boosted-tree learners come within \BestMLOverNNFifty--1.6$\times$ of the network (Supplementary Sec.~S18).

\subsection{Operator dependence: from fit windows to one masking rule}
\label{sec:zeroparam}
\label{sec:mask}
The operator choice that matters most is where to place the fit window. Moving the window endpoints between $\pm$15 and $\pm$35\,eV changes the Shirley
under-peak error by a median \WinSpreadSh\% of the error itself and the Tougaard error by \WinSpreadTg\%; varying Tougaard's $C$ over 800--3000\,eV$^2$ moves the mean error by \TgCSpreadPct\%. bg-NN takes no window for its survey
inference, so identical input gives an identical survey background for every operator; in
region mode the operator's window endpoints still set the anchor level, so the region
background inherits the endpoint choice, but not a shape choice, from the analyst.

bg-NN does have one input choice: which bins are blanked as ``peak'' before inference. Its
influence, characterized on the held-out materials, is strongly asymmetric. Starting from
the reference mask (median under-peak RMS
$\MaskRmsTrain\times10^{-3}$), \emph{widening} the windows by 10 bins ($\sim$7\,eV) changes
the error to
$\MaskRmsDilateTen\times10^{-3}$; \emph{narrowing} them by 5 bins raises it to
$\MaskRmsErodeFive\times10^{-3}$, because unmasked peak wings enter the ``background'' bins. The practical rule is therefore one-sided:
\emph{when in doubt, mask generously}.

The automatic mask follows from this (Sec.~\ref{sec:inpainting}; reasons and tests in Supplementary Sec.~S15). Blanking the input with the automatic mask instead of the reference windows gives $\FixNarrowNN\times10^{-3}$ raw and $\FixNarrowNNA\times10^{-3}$ anchored on the clean benchmark, the former at the reference level ($\NarrowNN\times10^{-3}$); the in-gap error rises from $\GapNNRMS$ to $\FixGapNN\times10^{-3}$, and the mask misses all lines below its 2\% threshold. The rule was developed with the simulated benchmarks and the measured standards of this article in view; they show how it performs, but they are not an independent test of it.

\subsection{Ensemble uncertainty}
\label{sec:unc}
The ensemble spread is informative but, as is typical for deep ensembles of five members,
too narrow in absolute scale: \CovTwoSigma\% of the bins fall within $2\sigma_{\mathrm{ens}}$ (nominal 95\%). A single factor $k_\sigma$ \citep{laves2020} corrects this. With the automatic mask it is \SelValKValComp, fitted on the validation materials; on the test set the band then covers \SelValCovWholeComp\% of all bins but only \SelValCovUpComp\% of those under the peaks (Supplementary Sec.~S19). Analysts thus obtain a per-bin band that can be propagated to peak areas, with calibration on independent data still to be demonstrated.

\subsection{Measured spectra}
\label{sec:measured}

No truth exists for measured spectra. Between the peaks the raw prediction follows the data (median scale \IPScaleMedian, range \IPScaleMin--\IPScaleMax; Supplementary Sec.~S20), but these bins are part of the network's input, so this is a consistency check only.

\paragraph{A quantitative test without composition knowledge.} Measured spectra contain an
internal reference. The area ratio of a secondary to a principal line of the same element in
the same spectrum (for example Cu\,3p/Cu\,2p) does not depend on the composition or the
sample or the x-ray flux; after correction with the decoded analyser transmission (Supplementary Sec.~S9) it depends
only on cross sections, transport and the background, and SESSA predicts it from first
principles. These ratios are extracted from the oxygen-free standards of Sec.~\ref{sec:standards} with five backgrounds and compared with SESSA for \MSNPairs{} line pairs on \nMSElements{} elements
(Fig.~\ref{fig:intraspectrum}, with the line tail of Supplementary Fig.~S2 in (a); all values except Fe\,2s in Supplementary Table~S10).
Each line is integrated over $\pm$3 times its measured FWHM per component, at least $\pm$4\,eV. Shirley, linear (window) and Tougaard backgrounds are fixed to the data at both ends of this window (means over 1\,eV; for Zn\,3p the high-binding-energy end of Shirley is set by hand); for Tougaard the level of the data at the low-binding-energy end is subtracted first; the loss integral with the universal cross section is then scaled to meet the data at the other end. For an equal comparison bg-NN is tied there as well, by adding a straight line (the anchored region mode of Sec.~\ref{sec:baselines} uses three channels at each end), and the survey-wide background is shown beside it.
Excluding only the Fe\,2s window, which contains a second line, the median $|\ln(R_{\mathrm{meas}}/R_{\mathrm{SESSA}})|$ over the \RatPairs{} pairs, where $R$ is the measured or the simulated area ratio, is \RatTieMedln{} for the tied bg-NN, \RatMedln{} for the survey-wide one, \RatShMedln{} for Shirley (\RatShOneMedln{} with one channel at each window end), \RatLinMedln{} for the linear (window) background and \RatTgMedln{} for Tougaard. These values use SESSA's default cross sections. With Scofield's~\citep{scofield1976} they are \RatScTieMedln, \RatScMedln, \RatScShMedln, \RatScLinMedln{} and \RatScTgMedln{} in the same order (Supplementary Fig.~S3). The tied bg-NN has the largest median of the five with both cross-section tables. Pair by pair, Shirley is closer to SESSA than the tied bg-NN on \RatPairTieShCloser{} of the \RatPairs{} pairs (sign test $p=\RatPairTieSignP$; Scofield: \RatPairTieScShCloser{} pairs, $p=\RatPairTieScSignP$); the difference of the medians, \RatPairTieDelta, has a paired 95\% interval that contains zero (\RatPairTieLo{} to \RatPairTieHi).

The survey-wide background and Shirley are not separated (bg-NN closer on \RatPairSvNNCloser{} of \RatPairs, $p=\RatPairSvSignP$). Leaving out one of the \nMSElements{} elements moves the medians between \GapElSvLow{} and \GapElSvHigh{} (survey-wide bg-NN) and between \GapElShLow{} and \GapElShHigh{} (Shirley), and the 95\% interval of their difference, with whole elements drawn, \GapElSvVsShLo{} to \GapElSvVsShHi, includes zero; the test shows neither a difference nor equivalence. The measured test shows no gain in accuracy.
The settings of this test (width of the windows, level at their ends) were not fixed before the data were seen, and the comparison with Shirley depends on them: with windows of at most 12\,eV to each side and single channels at Shirley's window ends, the medians are \MSDepMedlnrSame{} for the survey-wide bg-NN and \MSShMedlnr{} for Shirley.
The backgrounds differ by group: on the \RatNpd{} p and d lines the medians are \RatPdTie{} (tied), \RatPd{} (survey-wide), \RatPdSh{} (Shirley), \RatPdLin{} (linear (window)) and \RatPdTg{} (Tougaard); on the \RatNs{} s lines they are \RatSTie, \RatS, \RatSSh, \RatSLin{} and \RatSTg. These windows end close behind the line, so the result does not show what Tougaard's method can do (Sec.~\ref{sec:baselines}). For Ni and Co the windows of the 2p main line end on the shake-up satellite or on the tail of the line. A background tied there cuts off part of the main line, so most ratios of these elements to 2p come out higher with the tied backgrounds, Shirley included, than with the survey-wide one. These windows were not adjusted.

All bg-NN values carry an alignment scatter, because the 0.1\,eV measured channels can fall differently within the 0.70\,eV grid bins; differences in median $|\ln|$ below this scatter (\PhRelSd) are not resolved by this test (Supplementary Sec.~S10). The test is joint (cross sections, mean free
paths, analyser transmission, background and integration window all enter), and pairs close in kinetic energy
isolate the background best (Al\,2s/2p, Si\,2s/2p, Au\,4d/4f, Pt\,4d/4f).

A straight line across the automatic mask is not separated from bg-NN on these standards either. Its median $|\ln|$ is \GapMeOneMedln, \GapMeThreeMedln{} and \GapMeFiveMedln{} with one, three and five channels at each end, against \RatMedln{} for the survey-wide bg-NN. Pair by pair bg-NN is closer to SESSA than the line on \gapdiff{\RatPairs}{\GapPairOneNetCloser}, \gapdiff{\RatPairs}{\GapPairThreeNetCloser}{} and \gapdiff{\RatPairs}{\GapPairFiveNetCloser}{} of \RatPairs{} (sign test $p=\GapPairOneNetSignP$, \GapPairThreeNetSignP{} and \GapPairFiveNetSignP, not corrected for several comparisons), and on \gapdiff{\GapNWhole}{\GapWhPairOneNetCloser}, \gapdiff{\GapNWhole}{\GapWhPairThreeNetCloser}{} and \gapdiff{\GapNWhole}{\GapWhPairFiveNetCloser}{} of the \GapNWhole{} pairs whose secondary line is masked; on the other two, Au\,4s and Pt\,4s, which the mask leaves open, a weakness that also affects bg-NN, the line counts as farthest from SESSA. The medians point the other way with the default cross sections and the same way with Scofield's, and every interval of their difference includes zero (Supplementary Table~S9).

Between windows of two and five line widths the ratios change by \RatSpanSv\% (median) with the survey-wide bg-NN, \RatSpanTie\% with bg-NN tied to the window ends, \RatSpanTg\% with Tougaard, \RatSpanLin\% with linear (window) and \RatSpanSh\% with Shirley (Supplementary Sec.~S10). The small change with the window comes from masking, not from learning: a straight line across the same mask changes by only \GapSpanOne{} to \GapSpanFive\%. The largest change of the survey-wide form, 89\% for Pt\,4s, is the largest of all. A smaller dependence on the window does not mean that a ratio is closer to the true one. The background in Fig.~\ref{fig:intraspectrum}(b) is tied to the window and therefore depends on it, as every region background does; only the survey-wide form is independent of the operator. The area depends on the integration window for every background.

The width cap of the mask matters here: without it the window on Pt\,4d and Ta\,4d runs along the inelastic plateau, and the ratios come out at \MSSixBAutoPtFourD{} and \MSSixBAutoTaFourD{} instead of \MSRGlobPtFourD{} and \MSRGlobTaFourD{} (integration windows of at most 12\,eV to each side). During development, \MaskFormsDevN{} forms of the mask were scored on these same pairs; \MaskFormsLowerN{} of the \MaskFormsOthersN{} others have a lower median than the automatic mask, none of them distinguishable from it with \MSShPairs{} pairs (Supplementary Sec.~S3). The automatic mask was not chosen for its score here.

Figure~\ref{fig:intraspectrum}(a) shows how much the backgrounds differ in a wide window. The net area of Pt\,4d up to 345\,eV is \RatPtTgOverTie{} times larger with Tougaard than with the tied bg-NN, and the spectrum alone does not decide between them. bg-NN rises already in front of the main line: at 312\,eV it is \RatPtFrontTieTwelve\% of the maximum above its level at the start of the window, where the data are \RatPtFrontDataTwelve\% above it. Electrons that have lost energy appear only behind the signal they come from, so this rise cannot be loss of the Pt\,4d lines, and the area with bg-NN is therefore probably too small here. A ratio near one in Fig.~\ref{fig:intraspectrum}(b) does not contradict this, because the principal line can lose area in the same way. Part of what Tougaard leaves behind the lines can be their real loss tail: with the line shape assumed in Supplementary Fig.~S2, the tail of the lines (purple) lies between the two backgrounds under the lines and above both of them behind the lines (see also Supplementary Sec.~S21).

Two failures remain. The broad, weak lines Au\,4s and Pt\,4s come out at \RatAuFourS{} and \RatPtFourS{} with the survey-wide background, at \RatTieAuFourS{} and \RatTiePtFourS{} tied, and at \RatShAuFourS{} and \RatShPtFourS{} with Shirley. The mask misses these lines, so the network's background follows part of them. Part of the deviation lies in the reference: relative to 4f, SESSA's default cross sections are \RatPcsLow{} to \RatPcsHigh\% higher for the 4s lines of Ta, W, Pt and Au than Scofield's, with which Shirley gives \RatScShAuFourS{} and \RatScShPtFourS{} and the tied bg-NN \RatScTieAuFourS{} and \RatScTiePtFourS{} for Au\,4s and Pt\,4s. On broad, weak s lines that the mask misses, bg-NN is worse than the classical backgrounds; how much of the deviation has further causes is open. Pd\,3p comes out at \RatPdThreeP{} survey-wide (\RatTiePdThreeP{} tied), because the shake-up shoulder beyond two component widths counts as background [Fig.~\ref{fig:intraspectrum}(b)].

Good fits do not make the ratios right. All \RatPairs{} secondary lines can be fitted on each of the four tied backgrounds with a misfit of \FitMisLow{} to \FitMisHigh\% of the line height (Supplementary Figs.~S4--S6). Between the four backgrounds the misfit changes by only \FitMisSpread{} percentage points (median), but the area changes much more: for the same line, the largest and the smallest of the four areas differ by a factor of \FitFactorArea{} (median), and the four ratios by \FitFactorFour, because part of the change cancels against the principal line. The background with the smallest misfit is not the one closest to SESSA more often than by chance (\FitBestClosest{} of \FitBestAlone{} lines). A good fit therefore validates neither the background nor the reference intensities. This holds for bg-NN as well: Au\,4s and Pt\,4s can still be fitted, although the tied background probably takes up part of the line. For all lines other than the 4s lines of Ta, W, Pt and Au, Scofield's cross sections change the ratio by at most \FitPcsOther\%. This test cannot divide the remaining deviation between background, cross sections, satellites and transmission. This is a call for action. Quantitative XPS needs better reference data: line-area ratios of well-defined element standards, measured in several laboratories with known analyzer transmission and openly shared; cross sections tested against them; and simulations with intrinsic satellites, surface losses, measured loss functions and realistic line shapes.

\begin{figure*}[t]
\centering
\includegraphics[width=\textwidth]{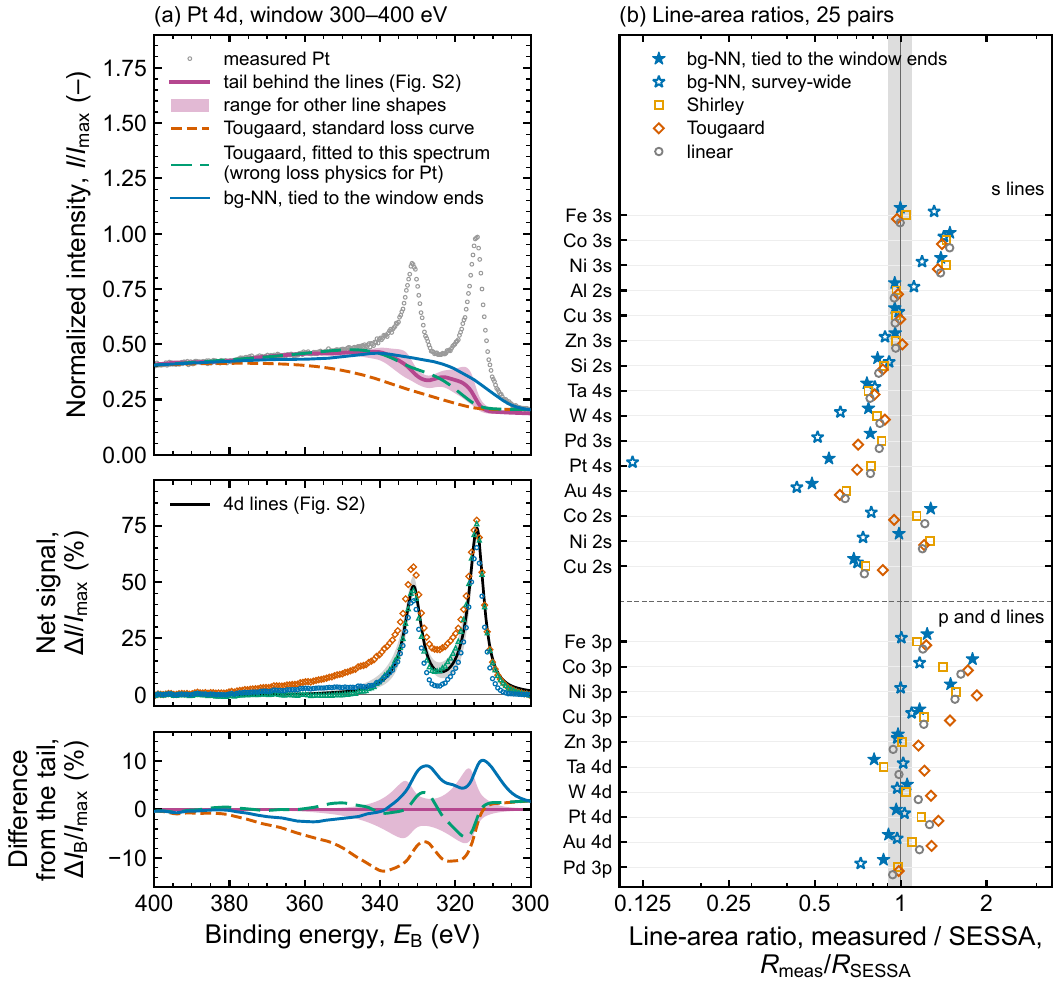}
\caption{Within-spectrum test on measured VersaProbe element standards. (a)~Pt\,4d in a wide window, 300 to 400\,eV. Points: measured survey (every third channel). Lines: Tougaard background with the standard loss curve (orange, dashed) and bg-NN (blue), both tied to the data at the two window ends (means over 1\,eV), and Tougaard with a loss curve fitted to this spectrum (green, long dashes). The fitted loss curve ($B=\RatPtFitB$\,eV$^2$, $C=\RatPtFitC$\,eV$^2$, fitted so that no signal is left from 350 to 400\,eV) has its maximum near \RatPtFitMax\,eV; published volume losses of Pt have it near \RatPtPubMax\,eV \citep{werner2009}. The fit therefore follows the data behind the lines with the wrong physics and is shown only to illustrate how strongly the choice of loss curve moves the area: it is \RatPtFitOverTie{} times that of the tied bg-NN (\RatPtFitOverTieLo{} to \RatPtFitOverTieHi{} for fits from 345 to 360\,eV). The standard curve (maximum at \RatPtStdMax\,eV) gives nearly the area of the published losses. bg-NN rises already in front of the main line, which loss cannot explain either (see text). Purple: the tail behind the lines from Supplementary Fig.~S2, drawn on the constant used there (band: other line shapes). Middle panel: data minus each background (points, mean of seven channels) and the 4d lines that belong to this tail (black; grey band: other line shapes). Lower panel: each background minus the tail, $\Delta I_{\mathrm{B}}$. Both in percent of the maximum. Tail and lines depend on the assumed line shape, so a background close to them is not thereby shown to be right. (b)~Secondary/principal line-area ratios of one spectrum, measured $\div$ SESSA (default cross sections), for \RatPairs{} pairs (the Fe\,2s window, which holds another line, is left out). Windows: $\pm$3 measured FWHM per component, at least $\pm$4\,eV. bg-NN tied to the data at both ends of each window (filled stars) and survey-wide (open stars), Shirley (squares), linear (circles) and Tougaard with the standard loss curve (diamonds); all but the survey-wide one meet the data at the window ends (means over 1\,eV). Negative differences are kept. Grey band: $\pm$10\% around $R_{\mathrm{meas}}/R_{\mathrm{SESSA}}=1$ (vertical line), $R$ being the line-area ratio; $E_{\mathrm{B}}$: binding energy; $I_{\max}$: spectrum maximum.}
\label{fig:intraspectrum}
\end{figure*}

\paragraph{Peak tails and region fits.} On intense measured lines, the fitted
Voigt envelope sits above the data in the flat post-peak region: a Gaussian-trained
background absorbs part of the Lorentzian tail. On \nWingTailStd{} standards the median excess is \WingGaussAbs$\,\sigma_{\mathrm{noise}}$ ($\sigma_{\mathrm{noise}}$: noise of the measured spectrum) with the Gaussian and \WingVoigtAbs$\,\sigma_{\mathrm{noise}}$ with the Voigt convention. An iterative \emph{wing handoff}
(fit the peaks, subtract the fitted tails outside the mask, re-infer the background, refit), starting from the Voigt-convention background, as the program does, brings it to
\WingHandoffAbs$\,\sigma_{\mathrm{noise}}$ and raises the fitted principal-line area by a median of \WingAreaMed\% (\WingAreaMin{} to \WingAreaMax\%). It is a convention switch, not an error reduction, and it depends on the peak model (Supplementary Sec.~S22).

\begin{figure*}[t]
\centering
\includegraphics[width=\textwidth]{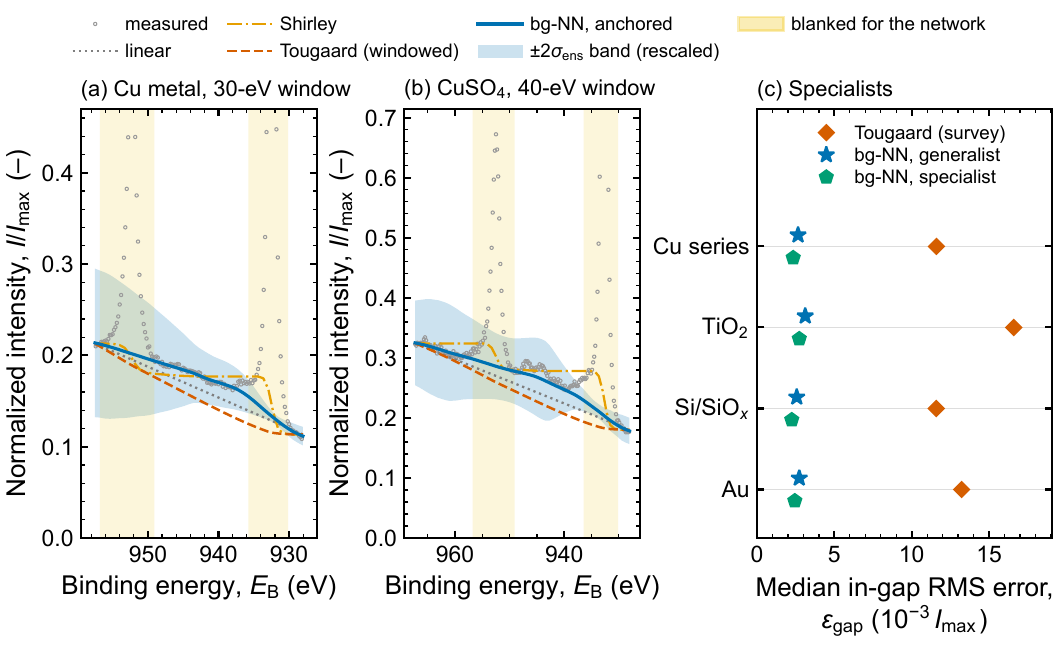}
\caption{The analyst's view: measured Cu\,2p regions and specialist fine-tuning (points:
measured data; lines: backgrounds). Cu\,2p analysis region of the measured survey of
(a)~Cu metal and (b)~CuSO$_4$, a compound absent from all general training, on the
window an analyst would choose (Cu: the doublet,
928--958\,eV, just outside its tails; CuSO$_4$: the doublet with its shake-up satellites, 928--968\,eV; the second satellite falls off up to about 970\,eV), every
construction with 3-channel-averaged endpoints and the network anchored to the same window
(rescaled $\pm2\sigma_{\mathrm{ens}}$ band; peaks clipped). Shaded: the channels the automatic mask blanks in this measured spectrum before the network sees it (Sec.~\ref{sec:inpainting}); it has nothing to do with the masks used in training. In the
CuSO$_4$ panel the automatic mask blanks the two main lines and leaves the shake-up satellites
(940--948 and 960--965\,eV) in the input, so the network and the linear (window) and Tougaard
constructions run beneath them while Shirley rises in one step behind each line; the
satellites' intensity is thus assigned differently by the constructions, and without a truth
the panel illustrates shapes, not accuracy. (c)~Median RMS error over the masked channels (in-gap error) $\varepsilon_{\mathrm{gap}}$ (in $10^{-3}\,I_{\max}$, $I_{\max}$ the spectrum maximum) on system
configurations held out of each fine-tune: generalist bg-NN, the model trained on all training materials, (stars), specialists, fine-tuned on the one system, (pentagons)
and survey Tougaard (diamonds). Si/SiO$_x$ without the configurations with false iodine lines (Supplementary Sec.~S4). $E_{\mathrm{B}}$: binding energy.}
\label{fig:measured}
\end{figure*}

Figure~\ref{fig:measured}(a,b) shows the region mode on the
Cu\,2p analysis region of measured Cu and CuSO$_4$, a
compound absent from all general training, with every method anchored at the same endpoints. In the CuSO$_4$ panel the automatic mask blanks the two main lines; the 2p$_{3/2}$ shake-up
satellite (940--948\,eV) lies beyond its reach of two component widths and is unmasked, so the network treats
it as loss structure and runs just beneath it, as linear (window) and Tougaard do, while Shirley rises
in one step behind each line. Without a known truth the panel illustrates the shapes, not
their accuracy, and it marks a limit of the mask for satellites more than two component widths
above the line.

\subsection{Weak and minority lines}
\label{sec:weak}
A separate held-out set places \WeakNLines{} lines as 5\,at.\% minorities (Supplementary Sec.~S23). The survey background without an anchor is unusable for integration below about 2\% of the survey maximum (median area error \WeakUnancMid--\WeakUnancLow\%), because the inputs are normalized by that maximum. With the window anchor the error is \WeakAncDepTwo\% between 2 and 10\%, \WeakAncDepMid\% between 0.5 and 2\% and \WeakAncDepLow\% below 0.5\% of the maximum: the automatic mask blanks none of the lines below 2\%. The local mask lowers the middle value to \WeakAncLocMid\% but not the last (\WeakAncLocLow\%). Lines below 2\% of the survey maximum therefore need the window anchor and the local mask.

\subsection{Model variants: labels and line widths}
\label{sec:revision}
Four variants of the training labels were compared with the initial version, which was trained on uncorrected labels with SESSA's original line widths. Under the peaks they cannot be told apart from it within the scatter between retrained networks; survey-wide the model used here is better on every held-out material (\LWOneSixBSurvey\% against \LWOneFourSurvey\%, median). The margin over windowed Tougaard under the peaks is an ensemble margin: single members reach $(\SeedNarrowMean\pm\SeedNarrowStd)\times10^{-3}$. The measured test does not separate the variants. All of them are listed in Supplementary Sec.~S24.

\subsection{From generalist to specialist: system-specific fine-tuning}
\label{sec:specialist}
For a known material system the ensemble can be trained further on a dense grid of simulations of that system, which takes minutes on a laptop. For Au, Si with native oxide, TiO$_2$ and a Cu series this lowers the median error over the masked channels (in-gap error, Sec.~\ref{sec:baselines}) on configurations held out of the fine-tune by \SpecGainLo{} to \SpecGainHi\% in each of the four systems, and on \SpecSoundWins{} of \SpecSoundN{} configurations, in simulation [Fig.~\ref{fig:measured}(c); labels and controls: Supplementary Sec.~S4].  On the measured Cu-series standards both backgrounds follow the data between the peaks.

\section{Discussion and limitations}
\label{sec:limitations}

\subsection{Limits of the method itself}
\label{sec:ownlimits}
Not every error comes from the simulation. Three choices of the method, and its energy grid, set limits that would remain with a perfect simulation.

\paragraph{Masking.} The network reads what the mask misses as background, and it has to infer what the mask removes. The
automatic mask is the weakest component of the method, and most of the remaining failures on measured spectra trace to it rather than to the network. It finds peaks by a threshold relative to the survey maximum and therefore misses broad weak lines (Au and Pt 4s, Sec.~\ref{sec:measured}); it also leaves shake-up satellites more than two component widths from their line in the input, where they count as background (Pd\,3p, CuSO$_4$).
bg-NN also rises too early in front of several metal lines.
Two half widths in front of the maximum it lies \RatEarlyDlinesLo{} to \RatEarlyDlinesHi\% of the line height above its level further out for the 4d lines of Pt, Au, Ta and W [data: \RatEarlyDlinesDataLo{} to \RatEarlyDlinesDataHi\%; Fig.~\ref{fig:intraspectrum}(a)], 5\% for Pd\,3p (data: 17\%) and 7\% for Fe\,2p (data: 8\%), although Fe\,2p is narrow. For ten other narrow lines it is 1 to 3\% (data: 1 to 13\%). Co\,2p is not counted, because Auger lines lie in front of it. For the broad lines the probable cause is that their wing reaches beyond the automatic mask, and the training lines have no such wing. The reason for Fe\,2p is not known. The areas of such lines can come out too small.

\paragraph{Normalization.} Inputs are normalized by the survey maximum, so the network's level precision is of order
$10^{-3}$ of that maximum (median far-tail error $\WeakTailErr\times10^{-4}$, Sec.~\ref{sec:weak}). Minority lines below $\sim$2\% of the maximum must therefore be quantified with the window anchor (Sec.~\ref{sec:weak}).
On the measured standards this shows at the broad s lines (2s of Cu, Ni and Co, Pd\,3s, 4s of Ta, W, Pt and Au): the survey-wide background lies above the data by \RatEndsLowBE\% of the line height at the low-binding-energy end of their windows and below them by \RatEndsHighBE\% at the high-binding-energy end (medians of the eight lines). Tying the background to the window ends removes both differences, but it does not bring the area ratios closer to SESSA overall. A second, locally normalized input channel is the
obvious remedy, and it requires retraining.

\paragraph{Interpolation.} Under a line the label is a bridge between the flanks, chosen by convention. A structure under the line that this bridge does not show can be neither learned nor tested. A label of this kind also favors every method that interpolates (Sec.~\ref{sec:benchmark}). In measured spectra, tails, satellites and noise reach the channels next to the mask as well. A straight line and the Gaussian-convention network both take tail intensity there for background (Sec.~\ref{sec:measured}). On simulated lines with symmetric Lorentzian tails of 1.0\,eV, the form used in training, the network trained on such tails is closer than a straight line (automatic mask, survey-wide, \TailLineOneAutUnitPeakCloser{} of \nNarrowLines{} lines), at 0.5\,eV only in part, at 0.2\,eV not. Without tails the line is more accurate, and up to 0.5\,eV Tougaard in the same window is more accurate than the network. On the \RatPairs{} measured pairs this network is not separated from a straight line across the mask (median $|\ln|$ \GapVmVoigtMedln{} against \GapMeFiveMedln{} to \GapMeThreeMedln, closer on \GapVmPairVoigtFiveCloser{} to \GapVmPairVoigtThreeCloser{} of the \RatPairs; every interval of the difference includes zero), nor from the Gaussian-convention network; the gain on simulated tails is not seen there (Supplementary Sec.~S7).

\paragraph{Energy grid.} Measured spectra are
rebinned onto the 0.70\,eV training grid, which under-samples the narrowest lines,
and the loss onset of each label remains that of SESSA's broader line (Sec.~\ref{sec:augment}).

\subsection{What simulated truth can and cannot validate}
\label{sec:discussion}
\label{sec:highres}
The labels are only as good as the simulation (full study: Supplementary Sec.~S11). The truth is SESSA's: for \nShapeUniversal{} of the \nShapeMaterials{} bulk materials, though for none of the lines of Table~\ref{tab:narrow}, its loss
function is the universal kernel; its near-line inelastic tail
depends on the simulated window, by up to \GeStepFine-fold below Ge\,3d; its optical loss functions miss structure such as
the bulk plasmon of Ge (Supplementary Fig.~S7); and the measured inelastic step per unit peak area exceeds the
simulated one several-fold. On \nHrRegions{} simulated fine regions windowed Tougaard is excellent (median under-peak RMS $\HrTgRms\times10^{-3}$), while bg-NN scores $\HrNNRms\times10^{-3}$ and even the exact survey background, interpolated and anchored, $\HrOracleRms\times10^{-3}$. This comparison is bounded by the simulation, and fine-region validation of bg-NN rests on measured data
(Sec.~\ref{sec:measured}). Rough surfaces, laterally heterogeneous samples and charging insulators under flood guns are not in the training set; the training contains no x-ray satellites, and the
energy grid, excitation sources (Al/Mg K$\alpha$) and survey range are those of laboratory
instruments.

A more complete simulation could therefore improve the approach. The lines were simulated here as Gaussians, without lifetime tails, although SESSA offers other line shapes; intrinsic satellites are not included as separate lines; surface excitations, which SESSA offers as an option, were not yet tested; most materials carry the universal loss function, because SESSA's database holds no optical data for them; and with SESSA's default setting, used here, one loss function applies at all depths of a layered sample. Part of this can be changed by settings, part needs new data. Whether better labels also give better results on measured spectra remains to be shown: adding lifetime tails and intrinsic plasmons to the training peaks did not remove the tail excess on measured lines (Supplementary Sec.~S2).

\subsection{The line-shape convention}
\label{sec:lineshape}
The training peaks are Gaussian, so the network learns that the flank level outside a line
equals the background level. Measured core lines are Voigt or Doniach--\v{S}unji\'{c}
profiles whose Lorentzian and asymmetry tails carry intensity far outside any peak mask; a
Gaussian-trained network absorbs that tail intensity into the background, which is plainly visible on intense elemental lines (Sec.~\ref{sec:measured}). The background-versus-tail split is not identifiable from
a single spectrum; every subtraction method resolves it by convention, the one used here included. Fitting standards and unknowns under the same convention reduces the resulting area bias, but the bias cancels only as far as line shapes and tails are the same in both. The measured validation tests the background through ratios and shapes, not absolute
compositions, and a composition benchmark on independently characterized alloys or
compounds remains to be done.

\section{Conclusion}
Running a transport simulation twice, once without the electrons that lost energy, turns XPS
background subtraction from an operator-dependent construction into a supervised problem. The main advance of this work is the method, more than this particular version of the network. The simulated spectra of the dataset, the material split and the evaluation scripts, with the straight line as a simple baseline, offer a first benchmark for further developments (see the Data Availability Statement).

On held-out materials the network reaches, with no fit window and no cross-section parameter, the under-peak accuracy that universal Tougaard reaches only with a well-chosen window or cross-section. On clean simulated spectra, blanking the peak and bridging the gap gives a lower mean error than the classical backgrounds in the wide window, whichever bridge is used, though against Tougaard not on every line nor on the compounds. A straight line across the mask with one or three channels at each end is more accurate there than the survey-wide network; on held-out surveys with counting and additive noise the network has the lower error over all masked channels (reference mask). The survey inference needs no window, and its measured line-area ratios typically depend less on the integration window than with the classical backgrounds; this comes from masking, not from learning. The measured test shows no gain in accuracy.

Better reference data are needed as much as better backgrounds. A ratio near one can also hide an error that both lines share; a next step is to compare lines and tails for several lines of one metal, which could show such errors.

The network can be retrained as the simulations improve; whether that also improves measured spectra remains to be shown. A next version could take its level from a straight line across the mask and learn only the deviation from it. Alternatively, the network could predict the loss function, and the background would follow as in Tougaard's method; measured tails could help to find it. Neither has been tested; noise, line wings, satellites and surface losses would need separate treatment. Any transport code that can run the same sample with and without energy losses could supply the labels; only SESSA was used here. The recipe is not specific to XPS and should carry over to Auger backgrounds and to other spectroscopies in which a simulation can generate signal and background separately. 

\section*{\NoCaseChange{SUPPLEMENTARY MATERIAL}}
See the supplementary material for the labels and their check, training details, the peak mask, Tougaard variants, the two line-shape conventions, the measured ratios with all pairs, negative results, and the full benchmark, noise, uncertainty, weak-line and model-variant results.

\section*{Data Availability Statement}
The simulation data that support the findings of this study have been submitted to TU Wien Research Data under a CC BY 4.0 licence; the
record is under review by the repository and will be public under the reserved DOI \url{https://doi.org/10.48436/snvsh-ank49}
\citep{xpsdatasets2026}, described in a data paper in preparation \citep{valtiner_datapaper}. The dataset repeats the configurations used here with SESSA~2.3; the labels used in this article are those of the replication record. A replication record for this article is publicly available on Zenodo at https://doi.org/10.5281/zenodo.25711920; it holds the labels used here, the material split, the evaluation outputs from which the numbers, tables and figures are generated (exceptions in Supplementary Sec.~S25), and the scripts (Apache-2.0 licence). The weights of both conventions are publicly available on Zenodo at https://doi.org/10.5281/zenodo.25711917 (CC BY-NC 4.0, free of charge for academic and other non-commercial research). The measured spectra, the SESSA~2.2.2 spectra behind the labels, the SESSA spectra behind the ratios with Scofield's cross sections and the development git repository are available from the author on request.

Version 1.1.0 of The Analyst~\textbar{}~XPS, which runs this background model, will be released on Zenodo under the reserved DOI https://doi.org/10.5281/zenodo.25711936; the automatic mask of this article is that of version 1.1.0, and this version gives all results on measured spectra obtained with the automatic mask, with the Gaussian convention selected where the Voigt convention is not named and with the lines fitted without weights; the other forms of the mask use the research code in the replication record, and the curves of Fig.~\ref{fig:measured}(a,b) are drawn with the research code, whose mask is the same on all measured spectra. Its code is free software (AGPL-3.0-or-later); a commercial licence for TU Wien's own code and the weights (not the third-party libraries it builds on) is available on request from TU Wien, through the Institute of Applied Physics. Supplementary Sec.~S25 lists what the records contain, what they leave out, and the software versions.

\begin{acknowledgments}
This research was funded in part by the Austrian Science Fund (FWF) 10.55776/COE5 (Cluster of
Excellence MECS, Materials for Energy Conversion and Storage). The financial support by the Christian
Doppler Research Association, the Austrian Federal Ministry of Economy, Energy and Tourism and the
National Foundation for Research, Technology and Development through the Christian Doppler Laboratory
for Surface and Interface Engineering, with the industrial partners voestalpine and Infineon,
is gratefully acknowledged. The author thanks W.~S.~M. Werner for SESSA (NIST Standard Reference Database~100)
and for discussions. The author also thanks A.~Nenning for the asymmetry parameters in the laboratory's standards workbook.
For open access purposes, the author has applied a CC BY public copyright license to any author
accepted manuscript version arising from this submission.

\end{acknowledgments}

\section*{Author Declarations}
\subsection*{Conflict of Interest}
The author develops The Analyst~\textbar{}~XPS, which includes the background model of this paper. Its code is free software; TU Wien, the author's employer, offers commercial licences for the code and the weights (Data Availability Statement). The author has no other interests to disclose.
\subsection*{Author Contributions}
\textbf{Markus Valtiner:} Conceptualization; Methodology; Software;
Formal analysis; Investigation; Data curation; Writing -- original draft; Writing -- review \& editing.

\section*{\NoCaseChange{USE OF AI TOOLS}}
The analysis, training and figure-generation code and the drafts of the text were written in agentic sessions with large language models (Claude, Anthropic; Claude Opus~5, 5.5 and 5.6, Claude Fable~5, 5.1 and 5.2 and, for a few short tasks, Claude Sonnet~5.5; September to December 2026) working under the author's direction. All tables and figures and the numbers they report are written by scripts from the archived data and models (Data Availability Statement), and most numbers in the text are inserted directly from the scripts' output. Further model sessions re-ran the computations and compared the reported numbers with their generating scripts, and every reference with a DOI was checked against Crossref; these checks complement, and do not replace, the author's verification. The author designed the study, made every scientific decision, checked the results and the text, and takes full responsibility for the content.

\bibliographystyle{aipnum4-1}
\bibliography{refs}

\end{document}


\title{Supplementary Material for: Learning the inelastic background of XPS survey spectra: a neural background model trained on paired-simulation zero-loss labels}
\author{Markus Valtiner}
\email{valtiner@iap.tuwien.ac.at}
\affiliation{Institute of Applied Physics, TU Wien, Wiedner Hauptstra\ss e 8--10, 1040 Vienna, Austria}
\date{29 December 2026}
\maketitle

\renewcommand{\thesection}{S\arabic{section}}
\renewcommand{\thetable}{S\arabic{table}}
\renewcommand{\thefigure}{S\arabic{figure}}
\setcounter{section}{0}\setcounter{table}{0}\setcounter{figure}{0}

\section{Decoder choice: ripple versus step}
\label{sec:s_decoder}
Whether the period-2 ripple of the transposed-convolution decoder should be
removed in the architecture rather than by the output filter was tested on the initial version's training
set. Replacing each transposed convolution by a resize convolution ($\times$2 linear or
nearest-neighbor upsampling followed by a 3-tap convolution) and retraining the full
five-member ensemble on identical data removes the ripple (\DecResizeRippleX- and
\DecNearestRippleX-fold lower) and improves the survey-wide error (\DecBaseSurvey\% $\to$
\DecResizeSurvey\% and \DecNearestSurvey\%), but worsens the anchored under-peak error
($\DecBaseAnc\to\DecResizeAnc$ and $\DecNearestAnc$; all $\times10^{-3}$; worse on
\DecResizeWorse{} and \DecNearestWorse{} of the \nNarrowLines{} lines) and the high-count
noise-ladder error ($\DecBaseNoise\to\DecResizeNoise$ and $\DecNearestNoise\times10^{-3}$).
Interpolating upsamplers trade the sharpness of the inelastic step under each line for a
better far-field level. Because the region mode re-pins the level through the
window endpoints, the step shape is what matters, and the Gaussian-convention model keeps the
transposed-convolution decoder with the fixed output filter. The Voigt-convention model,
whose Lorentzian-tailed lines have less abrupt steps, was better with the resize decoder on
clean held-out surveys and uses it. This ablation and the lineage study of Sec.~IV\,I use \LineageNSeeds{} seeds per arm; the
runtime-augmentation ablations of Sec.~\ref{sec:s_negative} do not.

\section{Negative results}
\label{sec:s_negative}
\paragraph{Mask-jitter augmentation (seed-controlled, \AblNSeeds{} seeds per arm).} The control
arm is the recipe of the main text (seed 0 reproduces the model's first member to every digit); the jitter arm
adds mask erosion by 3 to dilation by 10 bins and the automatic-rule mask with probability 0.3
during training, with everything else identical and seeds paired. Jitter raises the clean
under-peak error \AblRatioNarrow-fold ($\AblJitNarrow\pm\AblJitStd$ vs.\
$\AblCtrlNarrow\pm\AblCtrlStd\times10^{-3}$, paired $t$-test $p=\AblPNarrow$; anchored
\AblRatioNarrowA-fold), the area error \AblRatioArea-fold and the survey error \AblRatioSurvey-fold
($\AblJitSurvey$ vs.\ \AblCtrlSurvey\%). The damage is confined to high count rates: on the noise
ladder the ratio is \AblRatioNoiseHigh{} at \SI{30000}{\counts\per\second}, \AblRatioNoiseMid{} at
\SI{3000}{\counts\per\second} and \AblRatioNoiseLow{} at \SI{50}{\counts\per\second}
($p=\AblPNoiseLow$), and the validation loss, computed on augmented (noisy) spectra, is slightly
lower for the jitter arm (ratio \AblRatioValMSE), so checkpoint selection cannot detect it.
On
clean surveys the jitter arm places a background under the line far above the truth for
every mask width tried, including the reference windows, so the failure is not a mask-width
mismatch; the likely cause, untested, is that the automatic-rule masks used in training leave
peak shoulders in the low-noise inputs, which the network learns to read as background. An earlier
single-seed comparison of the initial version had reported a \AblMaskSingleSeedRatio-fold degradation; with paired seeds
on the final recipe the effect is an order of magnitude larger. Measured-floor and
transmission-tilt priors were individually neutral on the simulated benchmarks and changed the
sign, but not the size, of the inter-peak excess on measured metals (single seed, indicative).

\paragraph{Physics-augmented retrain.} A five-member variant trained with
Doniach--\v{S}unji\'{c} lifetime wings and an intrinsic plasmon series added to the training
peaks (the intrinsic part assigned to the label) was built to remove the post-peak tail
excess on measured lines. It did not: over \nWingCur{} curated standards the median
$|$envelope excess$|$ without the handoff is \WingCurVpNo{} against \WingCurGaussNo{}
$\sigma_{\mathrm{noise}}$ for the initial version (with the handoff \WingCurVpHo{} vs.\
\WingCurGaussHo), Fe and Ti remain for every model (all fitted with an earlier version of the fitting code than the results of the main text), and on the simulated benchmarks it is
worse (anchored under-peak $\VpAnc\times10^{-3}$, in-gap $\VpGap\times10^{-3}$; survey
\VpSurvey\%). It is not used here.

\section{\NoCaseChange{FORMS OF THE PEAK MASK}}
\label{sec:s_masks}
The main text reports one automatic mask. In all, \MaskFormsN{} forms and settings were defined, and this section lists them so that the choice can be judged. During development 28 of them were scored, \MaskFormsDevN{} on the measured pairs and \MaskFormsBothN{} on the simulated lines; the measured scores of the other 12 were computed only for this article, after the choice; all scores are for the same network (v6b). They fall into four groups. The \emph{uncapped rule} takes every peak above 2\% of the survey maximum with its window at 75\% of the prominence, and has neither a cap nor a noise condition. A \emph{plain cap} ends each window at a fixed number of half-prominence widths from the apex. A \emph{satellite cap} is the plain cap at 1.5 widths, extended over a shoulder further out, on both sides or only towards higher binding energy (one side); without further words the one-sided form that reaches three widths is meant. A \emph{component cap} measures the cap in widths of the single line component; the automatic mask belongs to this group. Table~\ref{tab:s_maskforms} gives every form.

On the simulated benchmarks the satellite cap fails on Ti\,2p and V\,2p (raw under-peak error \DepNarrowTi{} and $\DepNarrowV\times10^{-3}$, against \RefNarrowTi{} and $\RefNarrowV\times10^{-3}$ with the reference windows), because its width is that of the plasmon bump it takes for a peak. The mean error of the ten lines is $\DepNarrowNN\times10^{-3}$ raw and $\DepNarrowNNA\times10^{-3}$ anchored, the area error \DepAreaNNA\%. Without a noise condition it blanks nearly the whole survey at low count rates: the in-gap error is $\DepGapNN\times10^{-3}$, the error at \SI{50}{\counts\per\second} $\DepNoiseLow\times10^{-3}$, and the band covers \DepCovTwoSigma\% of the bins at $2\sigma_{\mathrm{ens}}$ and would need a factor of \DepSigmaInflation. With the noise condition added, the in-gap error is $\DepGateGapNN\times10^{-3}$, but the error of the clean lines stays at $\DepGateNarrowNN\times10^{-3}$. Extending the cap of the automatic mask over satellites raises the clean error from \FixNarrowNN{} to $\FixSatNarrowNN\times10^{-3}$, whenever a loss onset lies within the reach of the extension.

All measured values in this section use integration windows of at most 12\,eV to each side and count negative differences between data and background as zero. On the measured pairs (Tables~\ref{tab:s_maskforms} and \ref{tab:s_measured}) \MaskFormsLowerN{} of the \MaskFormsOthersN{} other forms scored during development have a lower median $|\ln r|$ than the automatic mask (\MSRGlobMedlnr): the plain cap at 1.5 widths (\MSSixBPlainMedlnr) and at one width (\MSVarTightMedlnr); the cap of the automatic mask when it is extended over satellites within three widths, without the noise condition (\MSVarFinalSatMedlnr, with Pd\,3p at \MSVarFinalSatPd{} instead of \MSRFixPdThreeP); the uncapped rule with window widths from a local prominence (\MSVarLocalMedlnr, although it is further from SESSA on \MSVarLocalFurther{} of the \MSNClean{} pairs); the one-sided satellite cap that reaches three widths, in four settings (\MSVarSatMedlnr{} each); and the same applied only where a side exceeds four widths (\MSVarGuardFourMedlnr). Three of the forms scored only after the choice have a lower median too. On these \MSNClean{} pairs none of the \MaskFormsLowerAllN{} can be told apart from the automatic mask: the 95\% interval of each difference of the medians (paired bootstrap over the pairs) contains zero. Anchored at the window endpoints the satellite cap has the lower median as well (\MSVarSatAnchMedlnr{} against \MSRAnchMedlnr), and over the seven grid alignments of Sec.~\ref{sec:s_ratios} it scatters less ($\MSVarSatPhaseMean\pm\MSVarSatPhaseSd$ against $\PhRelMean\pm\PhRelSd$). The automatic mask was chosen because, among the \MaskFormsBothN{} forms scored on both tests, none has a lower error on the simulated lines, and because it does not run away at Pt\,4d and Ta\,4d and does not follow the noise; not for its score on these pairs. Three other forms share this lowest error. One of them has a cap of 1.5 instead of 2 widths and no noise condition: the simulated lines do not separate the two, and on the measured pairs, scored only after the choice, the narrower cap has the lower median (\MSVarNarrowMedlnr), but it is closer to SESSA on \MSVarNarrowCloser{} pairs and further away on \MSVarNarrowFurther. The choice was made with these pairs in view, so they are not an independent test of the mask.

On Pt\,4d and Ta\,4d the window of the uncapped rule runs along the high-binding-energy inelastic plateau (Pt: \MaskPtAutoSpan\,eV, binding energy \MaskPtAutoLo--\MaskPtAutoHi\,eV; Ta: \MaskTaAutoSpan\,eV), so the network never sees the step; the ratios are \MSSixBAutoPtFourD{} and \MSSixBAutoTaFourD. With the automatic mask (Pt: \MaskPtCompSpan\,eV) the same network gives \MSRGlobPtFourD{} and \MSRGlobTaFourD, and the median $|\ln r|$ over the \MSShPairs{} pairs goes from \MSSixBAutoMedlnr{} to \MSRGlobMedlnr.

\section{Specialist fine-tuning: results and caveats}
\label{sec:s_specialist}
A learned background need not stop at one general model. For a known material system,
the same recipe specializes: generate a dense SESSA variation grid for that system
(emission angle, contamination thickness, composition) and fine-tune the general
ensemble at low learning rate ($10^{-4}$, 8 epochs; minutes on a laptop). This is demonstrated on
four systems chosen to span the use cases: Au (a metal with strong interband loss
structure), Si with native oxide, TiO$_2$, and a Cu chemical series (Cu, Cu$_2$O, CuCl$_2$,
CuSO$_4$, CuI, Cu(NO$_3$)$_2$); every member but Cu$_2$O also exists as a measured standard, CuSO$_4$ anhydrous, CuCl$_2$ also as the dihydrate and the nitrate as the hemipentahydrate, all measured as in Ref.~\citenum{farkas_thesis}. Au, Si and
TiO$_2$ are general test materials; the specialist systems are held out of general training
entirely (CuO, an existing training material, is used as fine-tuning context only and
excluded from evaluation claims), and a quarter of each system's configurations are
additionally held out of the fine-tune itself. Table~\ref{tab:specialist} and
Fig.~6(c) show the result: on configurations held out of the fine-tune, the
specialists lower the generalist's median in-gap error on every system, by
\SpecGainLo{} to \SpecGainHi\% (Au \SpecAuGain\%, Si/SiO$_x$ \SpecSiOxGain\%, TiO$_2$
\SpecTiOTwoGain\%, Cu series \SpecCuSeriesGain\%; the specialist is better on
\SpecAuWins/\SpecAuN{}, \SpecSiOxWins/\SpecSiOxN, \SpecTiOTwoWins/\SpecTiOTwoN{} and \SpecCuSeriesWins/\SpecCuSeriesN{} configurations, in the same order), and both sit a factor of \SpecTgRatioLo{} to \SpecTgRatioHi{} below survey Tougaard. On the measured Cu-series standards (input blanked with the uncapped rule), including salts never present in
any general training and two hydrates, CuCl$_2\!\cdot\!2$H$_2$O and Cu(NO$_3$)$_2\!\cdot\!2.5$H$_2$O, each evaluated against an anhydrous simulation, generalist and specialist backgrounds both follow the inter-peak data; the
caveats of that comparison (band gaps of the Cu$^{2+}$ salts, handbook-vs-DFT density of
Cu(NO$_3$)$_2$, the risk of over-fitting a single-material grid such as Au with $n=\SpecAuN$
held-out configurations) follow below. The
practical rule mirrors transfer learning generally: specialize on a chemically varied grid;
for a single-material grid, fine-tune gently.

In \nIodinePairs{} simulated configurations of SiO$_2$ on Si the layer formula was misread by the input script, and the spectra contain iodine lines that the sample does not have. They are not part of the dataset of \nDatasetPairs{} pairs. \SpecIodineTuned{} of them were among the \SpecSiOxTunedN{} configurations used to fine-tune the Si/SiO$_x$ specialist, and this fine-tuning was not repeated; the \SpecIodineEval{} among the \SpecSiOxNAll{} held-out configurations are left out of the evaluation, which leaves \SpecSiOxN.

The specialists were fine-tuned and evaluated on labels before the Auger correction and with SESSA's original line widths, while the general model was trained on corrected labels and narrower lines. This difference explains little of the gain: for the initial version, which was trained on the same kind of data as its specialists, the same fine-tuning lowers the error by \SpecInitialSiOxGain{} to \SpecInitialCuSeriesGain\% by system and helps on \SpecInitialSoundWins{} of the same \SpecSoundN{} configurations (now \SpecGainLo{} to \SpecGainHi\% and \SpecSoundWins). From the medians over all \SpecSoundN{} configurations together the gain is \SpecInitialSoundGain\% (now \SpecSoundGain\%); this is a ratio of medians over a mixed set, not a mean over the systems. For a single system the gain differs by several percentage points between the two versions.

\begin{table*}[t]
\centering
\caption{Specialist vs.\ generalist vs.\ survey Tougaard: median in-gap RMS error
($\times10^{-3}$) on system configurations held out of the fine-tune; configurations with false iodine lines left out.}
\label{tab:specialist}
{\footnotesize\begin{tabular}{lrrrr}
\toprule
System & Held-out configurations & Specialist & Generalist & Tougaard (survey) \\
\midrule
Au & 5 & \textbf{2.4} & 2.7 & 13.2 \\
Si/SiO$_x$ & 19 & \textbf{2.2} & 2.6 & 11.6 \\
TiO$_2$ & 10 & \textbf{2.7} & 3.1 & 16.6 \\
Cu series & 19 & \textbf{2.3} & 2.7 & 11.6 \\
\bottomrule
\end{tabular}
}
\end{table*}

The band gaps used for the CuCl$_2$/CuSO$_4$/Cu(NO$_3$)$_2$ simulations are
color/charge-transfer-edge based (DFT gaps are unusable for these Cu$^{2+}$ charge-transfer
insulators), and the anhydrous Cu(NO$_3$)$_2$ density carries a $\sim$12\% handbook-vs-DFT
spread; both are weak levers, stated for completeness. Hydrates are not simulated: the measured CuCl$_2\!\cdot\!2$H$_2$O and Cu(NO$_3$)$_2\!\cdot\!2.5$H$_2$O are compared with anhydrous simulations, while the measured CuSO$_4$ is anhydrous, like its simulation. Single-material fine-tuning carries an
in-domain/sim-to-real trade-off: with only \SpecAuN{} held-out configurations, the Au
specialist's in-domain gain (\SpecAuGain\%) is the least certain of the four, and in earlier
runs a full-strength Au fine-tune overshot the measured Au standard while a gentler one did
not; the chemically diverse Cu-series fine-tune shows no such trade-off and transfers
cleanly to measured standards (Sec.~IV\,J).

\section{\NoCaseChange{TOUGAARD VARIANTS ON THE BENCHMARK LINES}}
\label{sec:s_tougaard}
Table~\ref{tab:s_tougaard} extends Table~I of the main text by further Tougaard prescriptions on the same lines, window and endpoints (Sec.~III\,F).

With the window or the
cross-section parameter chosen per line against the truth, windowed Tougaard reaches
$\AWTgOracle\times10^{-3}$ with the best of all windows per line (Sec.~IV\,B; $\TgBestWindowMean\times10^{-3}$ if only the wide windows of $\pm$15--35\,eV are searched) and $\TgBestCMean\times10^{-3}$ with the best $C$ on the wide window, close to the anchored network on the fixed rule ($\AWNNARule\times10^{-3}$), which with the same per-line freedom reaches $\AWNNAOracle\times10^{-3}$
(Sec.~IV\,E). Further Tougaard prescriptions are compared in Table~\ref{tab:s_tougaard}: $B$ fitted 30--50\,eV below the line group, the three-parameter cross-section of the material class \citep{tougaard1997universality} with the constants tabulated by \citet{tougaard2010energyloss}, and SESSA's own normalized loss kernel with no free parameter. In these the level at the high-kinetic-energy end of the window (mean of three channels) is subtracted before the integral and added again, and the background is not forced to meet the data at the other end. With $B$ fitted (level taken at the high-kinetic-energy end only) the wide-window error on Au, Ti and V is \DTgBAu, \DTgBTi{} and $\DTgBV\times10^{-3}$ (Table~\ref{tab:s_tougaard}), higher than in the form of Table~I; with SESSA's own kernel, which is not available for an unknown sample, Tougaard is below the survey inference on \DTgKBeatsNNTOne{} and below the anchored network on \DTgKBeatsNNATOne{} of the \DTgKNLines{} lines on the wide window, and on the analyst window below the survey inference on \DTgKBeatsNNKThree{} and below the anchored network on \DTgKBeatsNNAKThree.

\begin{table*}[t]
\centering
\caption{Under-peak RMS error ($\times10^{-3}$ of the survey maximum) of further Tougaard prescriptions on the \nNarrowLines{} lines of Table~I (wide window, three-channel-averaged endpoints), beside bg-NN. Universal kernel ($C=1643$\,eV$^2$) with $B$ fitted 30--50\,eV below the line group; three-parameter cross-section with $B$, $C$ and $D$ as tabulated for the material class \citep{tougaard2010energyloss} (Mg in the Al class; --: no class); SESSA's own loss kernel at the line's energy, normalized, with no free parameter; the same with $B$ fitted; the normalized universal kernel, with no free parameter. n/a: the fit region is dominated by another line ($\ge$50\% of the principal's maximum). SESSA's kernel is the simulation's own and is not available for an unknown sample. In this window the label exceeds the spectrum by more than $5\times10^{-4}$ of the maximum on \LabelExcessNTi{} of \LabelExcessNWinTi{} bins for Ti and \LabelExcessNV{} of \LabelExcessNWinV{} for V (at most $\LabelExcessMaxTi$ and $\LabelExcessMaxV\times10^{-3}$).}
\label{tab:s_tougaard}
{\footnotesize\begin{tabular}{llrrrrrrr}
\toprule
Element & Line & \shortstack[r]{universal,\\$B$ fitted} & \shortstack[r]{three-\\parameter} & \shortstack[r]{SESSA\\kernel} & \shortstack[r]{SESSA kernel,\\$B$ fitted} & \shortstack[r]{universal,\\normalised} & bg-NN & \shortstack[r]{bg-NN,\\anchored} \\
\midrule
Cu & 2p$_{3/2}$ & 3.1 & -- & 4.5 & 1.8 & 2.7 & 2.4 & 1.9 \\
Fe & 2p$_{3/2}$ & 5.1 & -- & 1.8 & 2.3 & 3.8 & 1.4 & 1.7 \\
Ni & 2p$_{3/2}$ & 1.7 & -- & 2.1 & 0.68 & 4.2 & 2.8 & 2.7 \\
Mo & 3d$_{5/2}$ & 4.2 & -- & 0.42 & 0.52 & 4.2 & 1.1 & 0.90 \\
Au & 4f$_{7/2}$ & 15 & -- & 2.2 & 2.4 & 16 & 1.1 & 1.3 \\
Ti & 2p$_{3/2}$ & 14 & -- & 5.3 & 5.7 & 15 & 4.3 & 2.6 \\
V & 2p$_{3/2}$ & 14 & -- & 4.1 & 4.2 & 14 & 3.5 & 3.1 \\
Si & 2p$_{3/2}$ & n/a & 1.2 & 0.64 & n/a & 1.1 & 0.78 & 2.1 \\
Ge & 3d$_{5/2}$ & 0.11 & 0.12 & 0.18 & 0.18 & 0.13 & 0.54 & 0.53 \\
Mg & 2p$_{3/2}$ & n/a & 0.014 & 0.024 & n/a & 0.12 & 1.7 & 1.6 \\
\bottomrule
\end{tabular}
}
\end{table*}

\section{\NoCaseChange{CLASSICAL CONSTRUCTIONS AGAINST SIMULATED SURVEYS}}
\label{sec:s_failure}
\begin{figure}[t]
\centering
\includegraphics[width=\columnwidth]{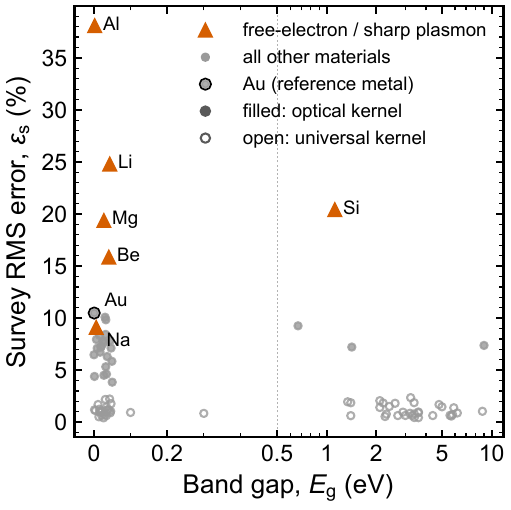}
\caption{Survey RMS error $\varepsilon_{\mathrm{s}}$ of the survey Tougaard background
against the simulated background for \nTgGapMats{} materials is \emph{not} driven by the band gap
$E_{\mathrm{g}}$ (metals at $E_{\mathrm{g}}=0$, horizontally jittered; axis linear below 0.5\,eV, dotted line,
and logarithmic above): the failures (triangles, labeled) are the free-electron materials whose sharp plasmon loss structure the
smooth universal cross-section cannot represent, including the semiconductor Si, while
most gapped materials sit near \TgGappedMedian\% (median, $n={}$\nTgGapped); for most of them
SESSA used the universal kernel itself (Sec.~III\,A). Filled markers: SESSA's optical-data loss function (the triangles included); open: the universal cross-section, which the Tougaard construction shares, so those materials agree by construction (median \TgUnivMed\%), while the optical-data materials lie at a median of \TgOptMed\% (interquartile range \TgOptQOne--\TgOptQThree\%, triangles included). Au (black ring) is the
reference metal of the text.}
\label{fig:failuremap}
\end{figure}

Survey-wide, Shirley deviates from the simulated background by a median
\ShirleySurveyMedianAll\% across \nSurveyMats{} materials (including the five compounds of the Cu specialist series, Sec.~IV\,J: Cu$_2$O, CuCl$_2$, CuI, Cu(NO$_3$)$_2$ and CuSO$_4$): its
proportional-to-area assumption cannot represent the slow rise of the loss background. The
survey Tougaard construction is far better behaved (median \TougaardSurveyMedianAll\%), and
its errors concentrate in one physical class (Fig.~\ref{fig:failuremap}): gap-bearing
materials show a median deviation of \TgGappedMedian\% ($n={}$\nTgGapped) against
\TgMetalsMedian\% for metals ($n=\nTgMetals$), and the outliers are the free-electron-like,
sharp-plasmon materials (Al \TgAl\%, Li \TgLi\%, Si \TgSi\%, Mg \TgMg\%, Be \TgBe\%, Na
\TgNa\%) plus Au (\TgAu\%) with strong interband structure. This is the universality-class
picture of \citet{tougaard1997universality}, here quantified against transport-simulated
backgrounds. It is a statement about SESSA's differential inverse mean free paths, which
reproduce the bulk plasmons of \PlasmonMaxDevEls to within \PlasmonMaxDev\,eV of the literature
$\hbar\omega_{\mathrm{p}}$ but not Ge's (Sec.~V\,B). Sorted by the kernel shape SESSA applied (Sec.~III\,A), survey Tougaard deviates by a median \TgUnivMed\% (interquartile range \TgUnivQOne--\TgUnivQThree\%, $n=\TgUnivN$) where that shape is the universal one and by \TgOptMed\% (\TgOptQOne--\TgOptQThree\%, $n=\TgOptN$) where it is optical; Ge (\TgSurvGe\%), GaAs (\TgSurvGaAs\%) and SiO$_2$ (\TgSurvSiOTwo\%) all belong to the latter.
The survey-wide failure also does not reach the under-peak
region of a windowed $\pm25$\,eV fit: there windowed Tougaard is the best method on
\TgBestLines{} (Table~I), because the plasmon losses lie mostly outside the
line. The learned background does not resolve sharp plasmon losses either: for held-out Mg the
label carries the bulk-plasmon loss peaks \MgPlasmonOneLabel{} and \MgPlasmonTwoLabel\,eV below Mg\,2p, which bg-NN smooths through, and Mg is its worst elemental survey
error (\SurveyMgNN\% vs.\ \SurveyMgTg\% for survey Tougaard). This is neither a resolution
limit nor a failure specific to the held-out material: on the training materials Al and Li the
network renders replicas of the same width to \PlasAlRendered{} and \PlasLiRendered{} of their
label height, on held-out Si to \PlasSiRendered, and on training Na, like Mg, not at all. The
discriminator is the replica's amplitude in survey-normalized units: rendered above about
5\% of the survey maximum (Al \PlasAlHeight\%, Si \PlasSiHeight\%), missed below about 1\%
(Mg \PlasMgHeight\%, Na \PlasNaHeight\%). Mg's replicas are small only because its KLL
Auger line sets the normalization. A learned loss function removes the universal-class
failure; the amplitude floor of a survey-normalized regression remains (Sec.~V).

\section{\NoCaseChange{THE TWO LINE-SHAPE CONVENTIONS SIDE BY SIDE}}
\label{sec:s_conventions}
Table~\ref{tab:s_v6b_v5r} scores the Gaussian-convention model of the main text and the Voigt-convention model in one pipeline (Sec.~IV\,I). The Lorentzian widths on which the latter was trained are nominal: on the 0.70\,eV grid the tails of narrow lines are weaker than their width implies: of the part of the tail beyond 3.2\,eV the training spectra keep \TailKeptFifth\% at a width of 0.2\,eV, \TailKeptHalf\% at 0.5\,eV and \TailKeptUnit\% at 1.0\,eV.
\begin{table*}[t]
\centering
\caption{The Gaussian-convention model (v6b), which every table and figure of the main text scores, and the Voigt-convention model (v5r), scored in one pipeline against the same labels. All labels of this paper follow the Gaussian convention, so the comparison does not test the Voigt model's behavior at line edges. The window of Table~I is the wide window of Table~II, so the rows for the two coincide.}
\label{tab:s_v6b_v5r}
{\footnotesize\begin{tabular}{lrr}
\toprule
Quantity & \shortstack[r]{Gaussian-convention\\model (v6b)} & \shortstack[r]{Voigt-convention\\model (v5r)} \\
\midrule
Table I window, under-peak RMS, bg-NN, mean ($\times10^{-3}$) & 2.0 & 3.3 \\
Table I window, under-peak RMS, bg-NN anchored, mean ($\times10^{-3}$) & 1.8 & 3.0 \\
Table I window, under-peak RMS, bg-NN, median ($\times10^{-3}$) & 1.6 & 3.0 \\
Table I window, $|\Delta A/A|$, bg-NN, mean (\%) & 1.4 & 2.5 \\
Table I window, $|\Delta A/A|$, bg-NN anchored, mean (\%) & 1.4 & 1.6 \\
wide analyst window, bg-NN, mean ($\times10^{-3}$) & 2.0 & 3.3 \\
wide analyst window, bg-NN anchored, mean ($\times10^{-3}$) & 1.8 & 3.0 \\
survey-wide RMS, bg-NN, median (\%) & 3.4 & 4.8 \\
in-gap RMS, pooled ($\times10^{-3}$) & 3.29 & 3.81 \\
under-peak RMS at the highest count level, median ($\times10^{-3}$) & 1.3 & 2.5 \\
under-peak RMS at the lowest count level, median ($\times10^{-3}$) & 4.0 & 4.5 \\
windowed, lowest count level, bg-NN, median ($\times10^{-3}$) & 3.8 & 4.7 \\
windowed, lowest count level, bg-NN anchored, median ($\times10^{-3}$) & 6.2 & 5.7 \\
high-KE tail, $|$bg$-$label$|$, median ($\times10^{-4}$) & 4 & 15 \\
label inside $\pm2\sigma_{\mathrm{ens}}$ (\%) & 81 & 87 \\
\bottomrule
\end{tabular}
}
\end{table*}

Tables~\ref{tab:s_tails_survey} and \ref{tab:s_tails_tied} give the test on simulated lines with symmetric Lorentzian tails (Sec.~V). The test spectra are line signal plus label, not SESSA's sum. At 1.0\,eV, survey-wide, the network trained on tails has the lower mean error under the mask than each of the three lines, with the automatic mask (\TailNetVoigtAutUnitPeakMean{} against \TailLineFiveAutUnitPeakMean{} to \TailLineOneAutUnitPeakMean) and with the reference mask (\TailNetVoigtRefUnitPeakMean{} against \TailLineFiveRefUnitPeakMean{} to $\TailLineOneRefUnitPeakMean\times10^{-3}$); with the reference mask it is closer than the lines with three and five channels on only \TailLineThreeRefUnitPeakCloser{} and \TailLineFiveRefUnitPeakCloser{} of \nNarrowLines{} lines, so the advantage does not hold on enough lines. At 0.5\,eV it is ahead over the whole window, but under the mask it is closer than the line with five channels on only \TailLineFiveAutHalfPeakCloser{} of \nNarrowLines{} lines. All methods still count part of the tail as background: at 1.0\,eV the net area is off by \gapint{\TailNetVoigtAutUnitAreaMean}\% for the network and by \gapint{\TailLineFiveAutUnitAreaMean} to \gapint{\TailLineOneAutUnitAreaMean}\% for the lines (automatic mask). Not on every line: on Mg\,2p the Voigt-convention network misses 23\% of the net area at every width, the lines 2 to 9\%; on Ge\,3d it misses 10 to 11\%, the lines 3 to 10\%.

Two older networks, trained on the same materials and labels, one without and one with such tails, show what the tails in the training do: with the automatic mask the second has the lower error on \TailPairFifthPeakCloser{} to \TailPairUnitPeakCloser{} of \nNarrowLines{} lines from 0.2\,eV up, and on \TailPairZeroPeakCloser{} of \nNarrowLines{} without tails. This is an effect of the training, not an advantage over a straight line. Tied to the window ends, the network is closer than the lines with three and five channels on only 5 of \nNarrowLines{} lines at 1.0\,eV (automatic mask); with the reference mask the line with five channels has the lower mean. At 0.2\,eV it is ahead of the lines there, but so are the means of the Gaussian-convention network, so this is not due to the tails.

Table~\ref{tab:s_voigt_measured} gives the Voigt-convention network on the \RatPairs{} measured pairs, without the wing handoff. The rule for ``closer'' was fixed before the run: the 95\% interval of the paired difference of the medians excludes zero, at least 18 of the \RatPairs{} pairs are closer, and the \GapNWhole{} pairs and Scofield's cross sections point the same way. By this rule the network is separated neither from any of the three lines nor from the Gaussian-convention network. The two pairs whose line the mask leaves open count against the straight line. On the other \GapNWhole{} pairs the network is closer on \GapVmWhPairVoigtFiveCloser{} to \GapVmWhPairVoigtThreeCloser. A loss of tail that is alike in both lines of a pair drops out of the ratio, so this test does not show whether the tails are treated rightly.

The pairs were also split by the natural width of the secondary line \citep{campbell2001}; the split was fixed before the run, and no test was planned for it. On the 12 pairs above 3\,eV the median $|\ln|$ of the Voigt-convention network is \GapVmBroadVoigtMedln{} against \GapVmBroadOneMedln, \GapVmBroadThreeMedln{} and \GapVmBroadFiveMedln{} for the line with one, three and five channels (closer on \GapVmBroadOneCloser, \GapVmBroadThreeCloser{} and \GapVmBroadFiveCloser), on the other 13 it is \GapVmRestVoigtMedln{} against \GapVmRestOneMedln, \GapVmRestThreeMedln{} and \GapVmRestFiveMedln{} (closer on \GapVmRestOneCloser, \GapVmRestThreeCloser{} and \GapVmRestFiveCloser). Two of the twelve, Au\,4s and Pt\,4s, are open and count against the line; without them the network is closer on \gapdiff{\GapVmBroadOneCloser}{\GapNOpen}, \gapdiff{\GapVmBroadThreeCloser}{\GapNOpen}{} and \gapdiff{\GapVmBroadFiveCloser}{\GapNOpen}{} of ten. Widths above 3\,eV, and those of eight of the other 13 pairs, lie outside the range used in training (0.05 to 1.5\,eV).
 These are too few pairs to decide.

\begin{table*}[t]
\centering
\caption{The Voigt-convention network on the \RatPairs{} measured pairs, beside bg-NN (Gaussian convention), the straight line across the automatic mask and the window backgrounds. $|\ln|$: of the ratio to SESSA. \GapNWhole{} pairs: those whose secondary line is masked. ``Closer'': number of pairs on which the Voigt-convention network of the same form is closer to SESSA than the row. ``Difference'': median $|\ln|$ of the Voigt-convention network minus that of the row, with the 95\% interval of the paired difference (in Table~\ref{tab:s_gapmeasured} the difference is counted as row minus bg-NN).}
\label{tab:s_voigt_measured}
{\footnotesize\begin{tabular}{lrrrrrrr}
\toprule
 & \multicolumn{3}{c}{25 pairs} & 23 pairs & Scofield & \multicolumn{2}{c}{Voigt network against the row} \\
Background & median $|\ln|$ & median ratio & within 25\,\% & median $|\ln|$ & median $|\ln|$ & closer & difference \\
\midrule
\multicolumn{8}{l}{\emph{Survey-wide}} \\
Voigt-convention network & 0.123 & 0.900 & 18 & 0.121 & 0.122 &  &  \\
bg-NN & 0.154 & 0.973 & 15 & 0.125 & 0.120 & 16 & $-$0.03 [$-$0.15, +0.07] \\
Straight line, 1 channel & 0.117 & 0.890 & 16 & 0.116 & 0.147 & 17 & +0.01 [$-$0.13, +0.06] \\
Straight line, 3 channels & 0.120 & 0.912 & 17 & 0.113 & 0.160 & 18 & +0.00 [$-$0.12, +0.07] \\
Straight line, 5 channels & 0.109 & 0.908 & 17 & 0.109 & 0.159 & 16 & +0.01 [$-$0.10, +0.07] \\
\multicolumn{8}{l}{\emph{Window backgrounds, against the survey-wide Voigt network}} \\
Shirley (window) & 0.153 & 1.012 & 16 & 0.137 & 0.114 & 14 & $-$0.03 [$-$0.12, +0.06] \\
Linear (window) & 0.176 & 0.987 & 16 & 0.176 & 0.119 &  &  \\
Tougaard (window) & 0.207 & 1.014 & 14 & 0.192 & 0.137 & 15 & $-$0.08 [$-$0.18, +0.03] \\
\midrule
\multicolumn{8}{l}{\emph{Tied to the window ends}} \\
Voigt-convention network & 0.181 & 0.973 & 16 & 0.181 & 0.124 &  &  \\
bg-NN & 0.213 & 0.957 & 14 & 0.185 & 0.151 & 16 & $-$0.03 [$-$0.06, +0.07] \\
Straight line, 1 channel & 0.188 & 0.929 & 13 & 0.179 & 0.183 & 15 & $-$0.01 [$-$0.16, +0.07] \\
Straight line, 3 channels & 0.173 & 0.946 & 14 & 0.144 & 0.148 & 17 & +0.01 [$-$0.13, +0.08] \\
Straight line, 5 channels & 0.167 & 0.947 & 14 & 0.123 & 0.116 & 17 & +0.01 [$-$0.11, +0.09] \\
\bottomrule
\end{tabular}
}
\end{table*}

\begin{table*}[h]
\centering
\caption{Ten held-out lines with symmetric Lorentzian tails, no noise, analyst window, survey-wide form: means over the lines.}
\label{tab:s_tails_survey}
{\scriptsize\begin{tabular}{lrrrrrrrr}
\toprule
 & \multicolumn{4}{c}{Automatic mask} & \multicolumn{4}{c}{Reference mask} \\
Lorentzian width (eV) & 0.0 & 0.2 & 0.5 & 1.0 & 0.0 & 0.2 & 0.5 & 1.0 \\
\midrule
\multicolumn{9}{l}{Error under the mask ($\times10^{-3}$)} \\
bg-NN, Voigt convention & 2.97 & 4.79 & 10.17 & 16.60 & 2.79 & 4.92 & 10.16 & 18.12 \\
bg-NN, Gaussian convention & 1.95 & 4.16 & 12.21 & 22.90 & 1.84 & 4.47 & 12.61 & 30.66 \\
older network, no tails in training & 2.60 & 4.94 & 12.24 & 22.53 & 2.43 & 5.12 & 12.46 & 31.17 \\
older network, tails in training & 3.36 & 3.98 & 9.15 & 16.23 & 3.39 & 3.83 & 8.69 & 18.25 \\
straight line across the mask, 1 ch & 1.29 & 4.88 & 14.04 & 25.36 & 1.10 & 6.10 & 15.48 & 35.38 \\
straight line across the mask, 3 ch & 1.81 & 4.67 & 12.09 & 21.71 & 1.49 & 5.17 & 12.17 & 27.21 \\
straight line across the mask, 5 ch & 2.57 & 5.10 & 11.68 & 20.36 & 2.09 & 5.16 & 11.03 & 23.65 \\
PCHIP across the mask & 0.23 & 5.35 & 15.08 & 27.13 & 0.32 & 6.83 & 17.42 & 38.60 \\
linear (window) & 3.22 & 6.51 & 12.82 & 26.22 & 3.22 & 6.51 & 12.82 & 26.22 \\
Shirley (window) & 6.42 & 9.50 & 15.66 & 28.95 & 6.42 & 9.50 & 15.66 & 28.95 \\
Tougaard (window) & 1.77 & 2.72 & 8.20 & 21.04 & 1.77 & 2.72 & 8.20 & 21.04 \\
\midrule
\multicolumn{9}{l}{Error over the whole window ($\times10^{-3}$)} \\
bg-NN, Voigt convention & 3.07 & 4.51 & 9.15 & 15.08 & 2.93 & 4.56 & 9.26 & 16.52 \\
bg-NN, Gaussian convention & 2.03 & 3.90 & 10.78 & 20.44 & 1.94 & 4.09 & 11.20 & 26.99 \\
older network, no tails in training & 2.50 & 4.57 & 10.80 & 20.24 & 2.33 & 4.66 & 11.13 & 27.59 \\
older network, tails in training & 3.35 & 3.77 & 8.16 & 14.68 & 3.40 & 3.56 & 7.80 & 16.57 \\
straight line across the mask, 1 ch & 1.04 & 4.30 & 12.16 & 22.69 & 0.90 & 5.18 & 13.33 & 30.71 \\
straight line across the mask, 3 ch & 1.48 & 4.16 & 10.75 & 19.96 & 1.21 & 4.62 & 11.26 & 25.59 \\
straight line across the mask, 5 ch & 2.13 & 4.51 & 10.52 & 19.01 & 1.70 & 4.67 & 10.64 & 23.58 \\
PCHIP across the mask & 0.19 & 4.60 & 12.90 & 24.06 & 0.25 & 5.67 & 14.71 & 32.98 \\
linear (window) & 3.15 & 6.07 & 12.16 & 25.30 & 3.15 & 6.07 & 12.16 & 25.30 \\
Shirley (window) & 6.01 & 9.01 & 15.07 & 28.20 & 6.01 & 9.01 & 15.07 & 28.20 \\
Tougaard (window) & 1.98 & 3.02 & 8.39 & 21.04 & 1.98 & 3.02 & 8.39 & 21.04 \\
\midrule
\multicolumn{9}{l}{$|\Delta A/A|$ over the whole window (\%)} \\
bg-NN, Voigt convention & 4.03 & 5.16 & 7.62 & 9.91 & 3.89 & 5.41 & 8.15 & 11.24 \\
bg-NN, Gaussian convention & 2.20 & 3.65 & 7.35 & 11.44 & 2.17 & 3.92 & 8.16 & 15.37 \\
older network, no tails in training & 3.19 & 4.72 & 7.75 & 11.72 & 3.06 & 4.84 & 8.49 & 16.04 \\
older network, tails in training & 2.12 & 2.46 & 5.34 & 8.32 & 2.14 & 2.45 & 5.53 & 9.71 \\
straight line across the mask, 1 ch & 0.56 & 3.07 & 7.42 & 12.14 & 0.46 & 3.76 & 8.76 & 16.98 \\
straight line across the mask, 3 ch & 0.86 & 2.97 & 6.67 & 10.81 & 0.63 & 3.33 & 7.43 & 14.26 \\
straight line across the mask, 5 ch & 1.31 & 3.21 & 6.57 & 10.36 & 0.93 & 3.33 & 6.98 & 13.08 \\
PCHIP across the mask & 0.07 & 3.26 & 7.80 & 12.75 & 0.13 & 4.05 & 9.45 & 17.97 \\
linear (window) & 1.80 & 4.11 & 7.99 & 14.41 & 1.80 & 4.11 & 7.99 & 14.41 \\
Shirley (window) & 3.22 & 5.72 & 9.50 & 15.75 & 3.22 & 5.72 & 9.50 & 15.75 \\
Tougaard (window) & 1.05 & 1.71 & 5.63 & 12.14 & 1.05 & 1.71 & 5.63 & 12.14 \\
\bottomrule
\end{tabular}
}
\end{table*}
\begin{table*}[h]
\centering
\caption{As Table~\ref{tab:s_tails_survey}, with the networks and the fills tied to the data at the ends of the window.}
\label{tab:s_tails_tied}
{\scriptsize\begin{tabular}{lrrrrrrrr}
\toprule
 & \multicolumn{4}{c}{Automatic mask} & \multicolumn{4}{c}{Reference mask} \\
Lorentzian width (eV) & 0.0 & 0.2 & 0.5 & 1.0 & 0.0 & 0.2 & 0.5 & 1.0 \\
\midrule
\multicolumn{9}{l}{Error under the mask ($\times10^{-3}$)} \\
bg-NN, Voigt convention & 0.83 & 4.37 & 12.62 & 26.70 & 0.82 & 4.50 & 12.53 & 27.53 \\
bg-NN, Gaussian convention & 0.74 & 4.43 & 14.70 & 30.57 & 0.71 & 4.76 & 14.03 & 33.73 \\
older network, no tails in training & 0.78 & 4.36 & 14.36 & 29.91 & 0.78 & 4.66 & 13.83 & 33.24 \\
older network, tails in training & 1.07 & 3.89 & 12.37 & 26.42 & 1.10 & 4.02 & 11.91 & 27.24 \\
straight line across the mask, 1 ch & 1.28 & 5.46 & 16.10 & 30.80 & 1.14 & 6.34 & 16.07 & 36.57 \\
straight line across the mask, 3 ch & 1.68 & 5.30 & 14.33 & 28.19 & 1.52 & 5.47 & 12.94 & 28.84 \\
straight line across the mask, 5 ch & 2.23 & 5.59 & 13.78 & 27.12 & 2.09 & 5.45 & 11.83 & 25.45 \\
PCHIP across the mask & 0.29 & 5.87 & 17.10 & 32.35 & 0.37 & 7.06 & 17.98 & 39.77 \\
linear (window) & 3.22 & 6.51 & 12.82 & 26.22 & 3.22 & 6.51 & 12.82 & 26.22 \\
Shirley (window) & 6.42 & 9.50 & 15.66 & 28.95 & 6.42 & 9.50 & 15.66 & 28.95 \\
Tougaard (window) & 1.77 & 2.72 & 8.20 & 21.04 & 1.77 & 2.72 & 8.20 & 21.04 \\
\midrule
\multicolumn{9}{l}{Error over the whole window ($\times10^{-3}$)} \\
bg-NN, Voigt convention & 1.13 & 4.12 & 11.58 & 25.22 & 1.13 & 4.19 & 11.61 & 25.82 \\
bg-NN, Gaussian convention & 0.96 & 4.13 & 13.34 & 28.16 & 0.94 & 4.37 & 12.64 & 30.05 \\
older network, no tails in training & 0.99 & 4.05 & 12.97 & 27.68 & 0.99 & 4.26 & 12.51 & 29.67 \\
older network, tails in training & 1.48 & 3.67 & 11.43 & 24.90 & 1.52 & 3.74 & 11.01 & 25.47 \\
straight line across the mask, 1 ch & 1.05 & 4.86 & 14.18 & 28.08 & 0.94 & 5.42 & 13.91 & 31.90 \\
straight line across the mask, 3 ch & 1.38 & 4.78 & 12.97 & 26.42 & 1.24 & 4.91 & 12.02 & 27.21 \\
straight line across the mask, 5 ch & 1.86 & 5.00 & 12.61 & 25.76 & 1.69 & 4.95 & 11.44 & 25.36 \\
PCHIP across the mask & 0.25 & 5.11 & 14.88 & 29.21 & 0.30 & 5.89 & 15.27 & 34.15 \\
linear (window) & 3.15 & 6.07 & 12.16 & 25.30 & 3.15 & 6.07 & 12.16 & 25.30 \\
Shirley (window) & 6.01 & 9.01 & 15.07 & 28.20 & 6.01 & 9.01 & 15.07 & 28.20 \\
Tougaard (window) & 1.98 & 3.02 & 8.39 & 21.04 & 1.98 & 3.02 & 8.39 & 21.04 \\
\midrule
\multicolumn{9}{l}{$|\Delta A/A|$ over the whole window (\%)} \\
bg-NN, Voigt convention & 0.48 & 2.80 & 7.64 & 14.45 & 0.48 & 2.89 & 7.76 & 14.70 \\
bg-NN, Gaussian convention & 0.41 & 3.13 & 8.62 & 15.74 & 0.42 & 3.32 & 8.41 & 16.68 \\
older network, no tails in training & 0.41 & 2.89 & 8.31 & 15.52 & 0.41 & 3.05 & 8.23 & 16.41 \\
older network, tails in training & 0.63 & 2.62 & 7.59 & 14.25 & 0.67 & 2.72 & 7.46 & 14.46 \\
straight line across the mask, 1 ch & 0.55 & 3.57 & 8.92 & 15.55 & 0.50 & 3.92 & 9.08 & 17.54 \\
straight line across the mask, 3 ch & 0.72 & 3.49 & 8.33 & 14.84 & 0.66 & 3.53 & 7.86 & 15.01 \\
straight line across the mask, 5 ch & 0.95 & 3.61 & 8.12 & 14.53 & 0.93 & 3.52 & 7.43 & 13.90 \\
PCHIP across the mask & 0.12 & 3.72 & 9.26 & 16.00 & 0.17 & 4.21 & 9.77 & 18.52 \\
linear (window) & 1.80 & 4.11 & 7.99 & 14.41 & 1.80 & 4.11 & 7.99 & 14.41 \\
Shirley (window) & 3.22 & 5.72 & 9.50 & 15.75 & 3.22 & 5.72 & 9.50 & 15.75 \\
Tougaard (window) & 1.05 & 1.71 & 5.63 & 12.14 & 1.05 & 1.71 & 5.63 & 12.14 \\
\bottomrule
\end{tabular}
}
\end{table*}

\section{\NoCaseChange{THE TAIL BEHIND THE Pt 4d LINES}}
\label{sec:s_pttail}
\begin{figure*}[!t]
\centering
\includegraphics[width=0.90\columnwidth]{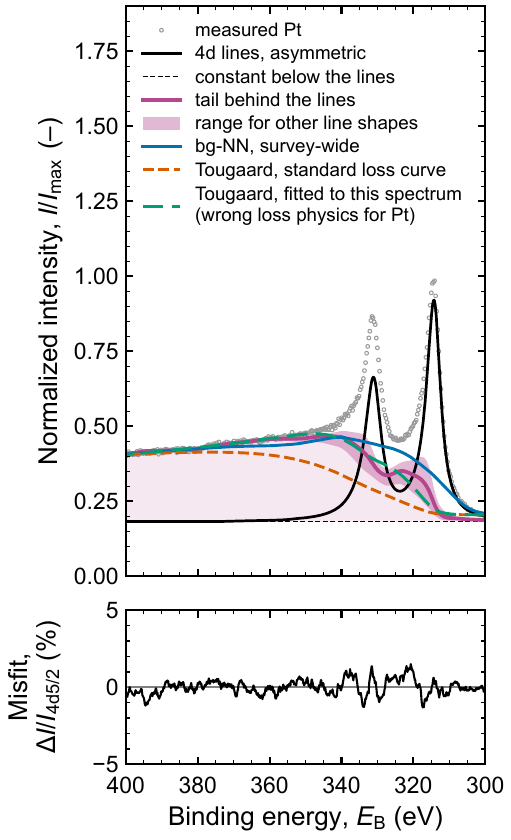}
\caption{The two Pt\,4d lines (black) over a constant (thin, dashed), and the tail behind them (purple, shaded down to the constant). The signal behind 4d is described by what is measured behind Pt\,4f in the same spectrum. Each line is a Doniach--\v{S}unji\'c line \citep{doniach1970} with the published asymmetry of Pt metal \citep{hufner1975} ($\alpha=0.19$), damped behind the line with a decay of 5\,eV; its widths follow the front and the top of 4f. The same asymmetry is assumed for 4f and 4d. The tail is the rest: energy losses, satellites, the weak Pt\,5s line behind 4f, and any asymmetry that the drawn line does not hold. Darker band: $\alpha$ from 0.10, as found on a Pt(111) surface \citep{ahmadi2014}, to 0.22, the upper end of the uncertainty of 0.19, and decays from 3 to 10\,eV. The decay is an assumption. Asymmetry and losses are entangled, and one spectrum does not separate them. The three backgrounds are for comparison only. bg-NN (blue) is survey-wide and not tied to the data. With the drawn line, it lies above the tail under the 4d$_{5/2}$ line and between the lines, and so counts part of the lines as background; behind both lines it lies close to the tail. The Tougaard curves are those of Fig.~5(a). With the standard loss curve (orange, dashed) the background is tied to the data at 300 and 400\,eV. The other one (green, long dashes) starts at the data at 300\,eV, and its loss curve was fitted so that it follows the data from 350 to 400\,eV. Its agreement with the tail there is therefore built in, and its loss curve does not have the shape of the published volume losses of Pt [Fig.~5(a)]. Under the lines it is also the closest of the three to the drawn tail, but there the tail depends on the assumed line shape. That a background lies close to the tail does not show that it is right, because the tail can still hold peak asymmetry as well as losses. The tail is not yet a separate part of the peak model, and no number in this article depends on this fit. Points: measured survey (every third channel). Lower panel: data minus the full fit (lines and tail), mean of nine channels, in percent of the height of 4d$_{5/2}$ above bg-NN.}
\label{fig:s_pttail}
\end{figure*}

A single asymmetric line per component does not describe Pt\,4d well: the tail measured behind the 4f lines of the same spectrum also follows each 4d line (Fig.~\ref{fig:s_pttail}). Close to a line this signal holds the asymmetry of the line together with its first losses, farther behind it mostly losses. Where one ends and the other begins is not known: published asymmetries of Pt differ \citep{hufner1975,ahmadi2014}, and it is open how far behind the line the asymmetry reaches. Fig.~\ref{fig:s_pttail} therefore shows the tail as a band. If the asymmetry had no end, the line would also take up part of the tail far behind it. The peak model used here does not yet treat it separately, and how to divide it between peak and background remains open.

\section{Measured within-spectrum test: per-variant summary}
\label{sec:s_measuredtab}
All results of the main text on measured spectra with the automatic mask are those of version 1.1.0 of The Analyst~\textbar{}~XPS (Data Availability Statement of the main text), including its area-conserving rebin onto the network's grid. The other columns of Table~\ref{tab:s_measured} run the network weights through the same rebin in the research code.

The peak-tail results of the main text use the line fits of the same version. The Lorentzian width of 2p$_{1/2}$ relative to 2p$_{3/2}$ is held at 1.70 for Cu and 1.85 for Ni \citep{campbell2001}, and is free between 1 and 3 for metallic Fe and Ti; in the fits with a symmetric Voigt it is held at 2.78 for Fe. The other doublets have equal widths. All these fits, for the tail excess and for the areas, are made without weights. The default setting of the program weights by counting noise and gives other values for single standards. Single values are finer than the fits are certain. They depend on the end of the fit window: for Cu\,2p one more channel (0.1\,eV) raises the background in the tail by about $2\,\sigma_{\mathrm{noise}}$, so differences of one or two $\sigma_{\mathrm{noise}}$ between single standards should not be interpreted. A second set of start values changed the fitted Cu\,2p area by 2.8\% (tested for Cu only). On \WingBoundN{} of the \nWingStd{} standards the Lorentzian width of at least one of the two fits, without and with the handoff, ends at its lower limit of 0.1\,eV, and for Fe\,2p the asymmetry ends at its upper limit of 0.15. The fit windows of Pd\,3d (327.1 to 348.4\,eV) and Co\,2p (770.0 to 801.1\,eV) hold part of another structure (a satellite; Co Auger lines). Without these two the range of the area rise is the same, and its median is \RatHandoffMedClean\% instead of \WingAreaMed\%. With a symmetric Voigt the fitted Fe\,2p line is \WingFeSymFwhm{} instead of \WingFeFwhm\,eV wide. Two results do not depend on this: the median rise of the line area, \WingAreaMed\% in an earlier and in the final version of the fitting code, and that the handoff lowers the median tail excess.

Each measured line area is divided by the analyser transmission at the mean kinetic energy
$E$ of the line's components and by the angular factor of its shell, and is restored for the
standard's own carbon film; the line ratio is then formed from the corrected areas. The
transmission is the analytic function $T(E)=E_{\mathrm{p}}\,[a^{2}/(a^{2}+R^{2})]^{b}$ with
$R=E/E_{\mathrm{p}}$ and the pass energy of the standards, $E_{\mathrm{p}}=27$\,eV. Its
coefficients, $a=65.942$ and $b=0.493$, are the instrument's transmission calibration that its
spectrum files of the measurement period (2025) carry in their header; the merged exports of the
standards carry no header. $T$ falls with kinetic energy, so the correction is largest for a pair
of lines far apart in kinetic energy and small for a pair close together. The angular factor is
the dipole form $1-(\beta/4)(3\cos^{2}\gamma-1)$ at the source--analyser angle $\gamma=45^\circ$,
normalized to an s shell ($\beta=2$), with asymmetry parameters $\beta$ calculated from
polynomials in the atomic number, after Ref.~\citenum{reilman1976}. The carbon-film restore multiplies the area by
$\exp[t/(\lambda\cos45^\circ)]$: $\lambda$ is the TPP-2M inelastic mean free path \citep{tanuma1994} of
CH$_2$ (0.95\,g\,cm$^{-3}$) at the line's kinetic energy, multiplied by 0.96, the 45$^\circ$/0$^\circ$
ratio of the effective attenuation length in the overlayer simulations of the companion study \citep{valtiner_rsf}; the factor cancels, since
$t$ is derived with the same $\lambda$: $t$ is the thickness of a uniform CH$_2$ film that gives the
standard's own C\,1s intensity relative to the graphite standard. The simulated ratio is formed
from the zero-loss intensity in the same windows, taken from zero-loss surveys of the elements
computed with SESSA~2.2.2, and counts everything a window holds. In the Co\,2p window that
includes the Co L$_3$M$_{23}$M$_{45}$ and L$_3$M$_{23}$N$_1$ Auger lines within 3\,eV of
Co\,2p$_{3/2}$, which the measured window holds as well, so the three Co ratios also depend on
SESSA's Auger intensities; with the survey-wide background and without the three Co pairs the median ratio is 0.973 and the typical deviation 12\%.
\begin{table*}[h]
\centering
\caption{Within-spectrum line-area ratios (measured $\div$ SESSA; SESSA: zero-loss surveys of the elements computed with SESSA~2.2.2, in the same windows, which reach at most 12\,eV to each side; negative differences count as zero) on the oxygen-free
VersaProbe standards for the initial version (v4) and the model (v6b) with the uncapped rule, and for the model with the plain cap, the satellite cap and the automatic mask of the main text (forms of the mask: Sec.~\ref{sec:s_masks}); the pairs Au\,4s, Pt\,4s, Pt\,4d and Ta\,4d, and three further pairs that
move with the cap; summary over the \MSNClean{} pairs other than Fe\,2s, whose window holds a second line.
Window-stable: the ratio changes by less than 30\% between windows of 2 and 5 widths, here at most 8 and 20\,eV to each side.
Area-conserving rebin onto the 0.70\,eV grid, nominal alignment.}
\label{tab:s_measured}
{\footnotesize\begin{tabular}{lrrrrr}
\toprule
measured/SESSA & v4, uncapped & v6b, uncapped & v6b, plain cap & v6b, satellite cap & v6b, automatic mask \\
\midrule
Pt 4d / 4f & 1.73 & 1.74 & 1.19 & 1.19 & 1.03 \\
Ta 4d / 4f & 1.50 & 1.50 & 1.04 & 1.17 & 1.00 \\
W 4d / 4f & 0.87 & 0.88 & 0.96 & 1.06 & 0.96 \\
Pd 3p / 3d & 0.91 & 0.91 & 0.72 & 0.89 & 0.73 \\
Ni 3p / 2p & 1.22 & 1.20 & 1.14 & 1.49 & 1.04 \\
Au 4s / 4f & 0.39 & 0.46 & 0.46 & 0.46 & 0.46 \\
Pt 4s / 4f & 0.42 & 0.31 & 0.31 & 0.31 & 0.31 \\
\midrule
median $|\ln r|$, all clean pairs & 0.134 & 0.182 & 0.131 & 0.156 & 0.159 \\
pairs within $\pm$25\% & 16/25 & 15/25 & 18/25 & 17/25 & 16/25 \\
window-stable pairs ($<$30\%) & 24/25 & 24/25 & 25/25 & 24/25 & 25/25 \\
\bottomrule
\end{tabular}
}
\end{table*}
\begin{table*}[h]
\centering
\caption{All \MaskFormsN{} forms and settings of the peak mask, with the same network (v6b). Left (windows of at most 12\,eV to each side): median $|\ln r|$ over the \MSNClean{} measured pairs of Table~\ref{tab:s_measured} and the ratio measured $\div$ SESSA of three pairs whose windows are critical; survey-wide background, area-conserving rebin, nominal alignment. Right: mean under-peak error of the ten simulated lines of Table~I of the main text, relative to the spectrum maximum, for the survey inference and with the window anchor. A dash means not scored on the simulated lines; a dagger marks forms whose measured scores were computed only after the automatic mask had been chosen. Widths are half-prominence widths for the plain and the satellite caps (the one-sided forms take a shoulder from 1\% of the prominence and follow its tail, the two-sided ones from 3\%), and widths of the single line component for the component caps. Only the automatic mask, its weak-line form and the satellite cap where stated have the noise condition.}
\label{tab:s_maskforms}
{\footnotesize\begin{tabular}{lrrrrrr}
\toprule
form of the mask & \shortstack[r]{median\\$|\ln r|$} & Pt\,4d & Ta\,4d & Pd\,3p & \shortstack[r]{simulated,\\survey ($10^{-3}$)} & \shortstack[r]{simulated,\\anchored ($10^{-3}$)} \\
\midrule
uncapped rule & 0.182 & 1.74 & 1.50 & 0.91 & 5.12 & 6.32 \\
uncapped, window widths from a local prominence & 0.140 & 0.91 & 0.92 & 0.61 & -- & -- \\
plain cap, 1 half-prominence width & 0.133 & 1.00 & 1.11 & 0.62 & -- & -- \\
plain cap, 1.5 half-prominence widths & 0.131 & 1.19 & 1.04 & 0.72 & -- & -- \\
plain cap, 2 half-prominence widths & 0.165 & 1.19 & 1.00 & 0.83 & -- & -- \\
satellite cap, both sides, reach 3 widths & 0.164 & 0.95 & 1.15 & 0.75 & -- & -- \\
satellite cap, both sides, reach 4 widths & 0.261 & 0.94 & 1.06 & 0.75 & -- & -- \\
satellite cap, both sides, reach 5 widths & 0.234 & 1.05 & 1.07 & 0.76 & -- & -- \\
satellite cap, one side, reach 4 widths & 0.167 & 1.19 & 1.15 & 0.89 & -- & -- \\
satellite cap, one side, reach 3 widths & 0.156 & 1.19 & 1.17 & 0.89 & 6.02 & 6.85 \\
satellite cap, one side, only where a side exceeds 3 widths & 0.156 & 1.19 & 1.15 & 0.92 & 6.06 & 6.89 \\
satellite cap, one side, only where a side exceeds 4 widths & 0.141 & 1.19 & 1.15 & 0.92 & 6.06 & 6.89 \\
satellite cap, one side, with noise condition & 0.156 & 1.19 & 1.17 & 0.89 & 6.02 & 6.85 \\
satellite cap, one side, with weak-line search & 0.156 & 1.19 & 1.15 & 0.89 & 6.53 & 7.16 \\
component cap, 1.5 widths$^{\dagger}$ & 0.146 & 1.00 & 1.04 & 0.65 & 3.13 & 4.79 \\
component cap, 2 widths$^{\dagger}$ & 0.159 & 1.03 & 1.00 & 0.73 & 3.25 & 5.62 \\
component cap, 3 widths$^{\dagger}$ & 0.172 & 1.19 & 0.99 & 0.87 & 4.94 & 5.75 \\
component cap 2, satellites within 3 widths$^{\dagger}$ & 0.137 & 1.03 & 1.15 & 0.84 & -- & -- \\
component cap 1.5, satellites within 10\,eV$^{\dagger}$ & 0.171 & 1.00 & 0.99 & 0.85 & -- & -- \\
component cap 2, satellites within 10\,eV$^{\dagger}$ & 0.165 & 1.03 & 0.99 & 0.85 & 6.11 & 6.56 \\
component cap 3, satellites within 10\,eV$^{\dagger}$ & 0.172 & 1.19 & 0.99 & 0.85 & -- & -- \\
component cap 2, no weak broad bump blanked$^{\dagger}$ & 0.169 & 1.03 & 1.00 & 0.73 & 1.91 & 2.37 \\
component cap 2, weak broad bumps capped at 1$^{\dagger}$ & 0.169 & 1.03 & 1.00 & 0.73 & 2.99 & 4.81 \\
component cap 2, no weak broad bump blanked, satellites within 10\,eV$^{\dagger}$ & 0.171 & 1.03 & 0.98 & 0.85 & 3.13 & 3.33 \\
component cap 2, weak broad bumps capped at 1, satellites within 10\,eV$^{\dagger}$ & 0.171 & 1.03 & 0.99 & 0.85 & 4.24 & 5.78 \\
component cap 2, loss bumps not blanked & 0.159 & 1.03 & 1.00 & 0.73 & 1.91 & 2.37 \\
component cap 1.5, loss bumps not blanked$^{\dagger}$ & 0.146 & 1.00 & 1.03 & 0.65 & 1.91 & 2.37 \\
component cap 2, loss bumps not blanked, satellites within 3 widths & 0.135 & 1.03 & 1.14 & 0.84 & 2.60 & 3.25 \\
component cap 2, loss bumps not blanked, weak lines & 0.159 & 1.03 & 0.98 & 0.73 & 1.99 & 2.51 \\
automatic mask with weak-line search & 0.159 & 1.03 & 0.98 & 0.73 & 1.99 & 2.51 \\
\midrule
automatic mask (this article) & 0.159 & 1.03 & 1.00 & 0.73 & 1.91 & 2.37 \\
\bottomrule
\end{tabular}
}
\end{table*}

\section{\NoCaseChange{DETAILS OF THE MEASURED RATIOS}}
\begin{figure*}[h]
\centering
\includegraphics[width=\textwidth]{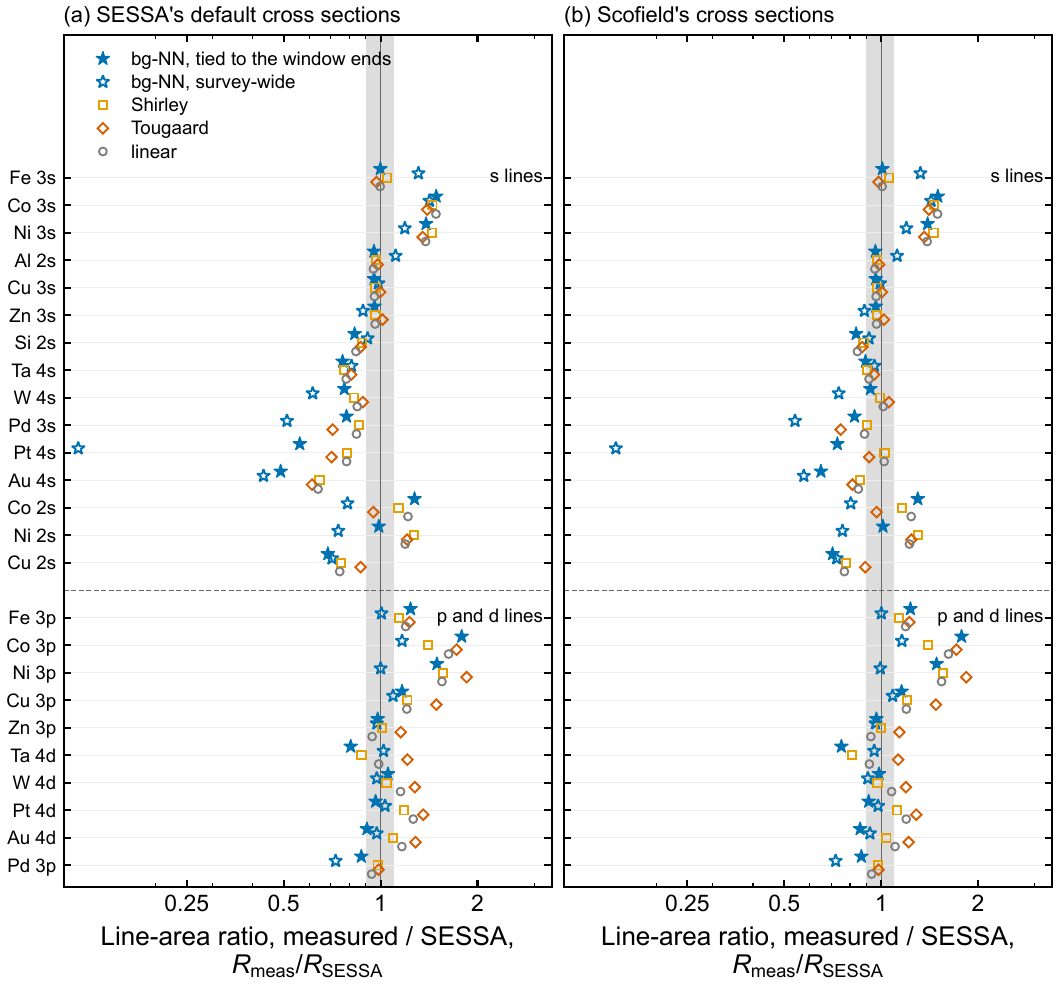}
\caption{Line-area ratios measured $\div$ SESSA for \RatPairs{} pairs with (a)~SESSA's default and (b)~Scofield's cross sections. bg-NN tied to the window ends (filled stars) and survey-wide (open stars), Shirley (squares), Tougaard (diamonds) and linear (window) (circles); windows of $\pm$3 measured FWHM per component, at least $\pm$4\,eV, without an upper limit. For Zn\,3p the high-binding-energy end of Shirley is set by hand; not for linear (window) and Tougaard. Grey band: $\pm$10\%.}
\label{fig:s_ratios_tied}
\end{figure*}

\begin{table*}[t]
\centering
\caption{Straight line across the automatic mask on the measured pairs, with one, three and five channels at each end, beside bg-NN. Median $|\ln r|$ with SESSA's default and with Scofield's cross sections; ``difference'': 95\% interval of the paired difference of the medians, row minus bg-NN of the same form (survey-wide or tied to the window ends); ``closer'': number of pairs on which the row is closer to SESSA than that bg-NN; $p$: sign test, not corrected for several comparisons. Right: the \GapNWhole{} pairs whose secondary line is masked. Among all \RatPairs{} pairs Au\,4s and Pt\,4s are open and count as farthest from SESSA for every fill of the mask. ``Learned shape'': bg-NN inside the mask, tied to the data at the ends of the mask with one, three or five channels.}
\label{tab:s_gapmeasured}
{\footnotesize\begin{tabular}{lrrrr@{\hspace{1em}}rrrr@{\hspace{1em}}rrr}
\toprule
 & \multicolumn{4}{c}{default, \RatPairs{} pairs} & \multicolumn{4}{c}{Scofield, \RatPairs{} pairs} & \multicolumn{3}{c}{default, \GapNWhole{} pairs} \\
Background & median & difference & closer & $p$ & median & difference & closer & $p$ & median & closer & $p$ \\
\midrule
\multicolumn{12}{l}{\emph{Survey-wide}} \\
bg-NN & \RatMedln &  &  &  & \RatScMedln &  &  &  & \GapWhMeSvMedln &  &  \\
Straight line, 1 channel & \GapMeOneMedln & \GapPairOneNetLo{} to \GapPairOneNetHi & \GapPairOneNetCloser & \GapPairOneNetSignP & \GapMeOneScMedln & \GapPairOneScNetLo{} to \GapPairOneScNetHi & \GapPairOneScNetCloser & \GapPairOneScNetSignP & \GapWhMeOneMedln & \GapWhPairOneNetCloser & \GapWhPairOneNetSignP \\
Straight line, 3 channels & \GapMeThreeMedln & \GapPairThreeNetLo{} to \GapPairThreeNetHi & \GapPairThreeNetCloser & \GapPairThreeNetSignP & \GapMeThreeScMedln & \GapPairThreeScNetLo{} to \GapPairThreeScNetHi & \GapPairThreeScNetCloser & \GapPairThreeScNetSignP & \GapWhMeThreeMedln & \GapWhPairThreeNetCloser & \GapWhPairThreeNetSignP \\
Straight line, 5 channels & \GapMeFiveMedln & \GapPairFiveNetLo{} to \GapPairFiveNetHi & \GapPairFiveNetCloser & \GapPairFiveNetSignP & \GapMeFiveScMedln & \GapPairFiveScNetLo{} to \GapPairFiveScNetHi & \GapPairFiveScNetCloser & \GapPairFiveScNetSignP & \GapWhMeFiveMedln & \GapWhPairFiveNetCloser & \GapWhPairFiveNetSignP \\
Learned shape, 1 channel & \GapMeEndOneMedln & \GapPairEndOneNetLo{} to \GapPairEndOneNetHi & \GapPairEndOneNetCloser & \GapPairEndOneNetSignP & \GapMeEndOneScMedln & \GapPairEndOneScNetLo{} to \GapPairEndOneScNetHi & \GapPairEndOneScNetCloser & \GapPairEndOneScNetSignP & \GapWhMeEndOneMedln & \GapWhPairEndOneNetCloser & \GapWhPairEndOneNetSignP \\
Learned shape, 3 channels & \GapMeEndThreeMedln & \GapPairEndThreeNetLo{} to \GapPairEndThreeNetHi & \GapPairEndThreeNetCloser & \GapPairEndThreeNetSignP & \GapMeEndThreeScMedln & \GapPairEndThreeScNetLo{} to \GapPairEndThreeScNetHi & \GapPairEndThreeScNetCloser & \GapPairEndThreeScNetSignP & \GapWhMeEndThreeMedln & \GapWhPairEndThreeNetCloser & \GapWhPairEndThreeNetSignP \\
Learned shape, 5 channels & \GapMeEndFiveMedln & \GapPairEndFiveNetLo{} to \GapPairEndFiveNetHi & \GapPairEndFiveNetCloser & \GapPairEndFiveNetSignP & \GapMeEndFiveScMedln & \GapPairEndFiveScNetLo{} to \GapPairEndFiveScNetHi & \GapPairEndFiveScNetCloser & \GapPairEndFiveScNetSignP & \GapWhMeEndFiveMedln & \GapWhPairEndFiveNetCloser & \GapWhPairEndFiveNetSignP \\
\midrule
\multicolumn{12}{l}{\emph{Tied to the window ends}} \\
bg-NN & \RatTieMedln &  &  &  & \RatScTieMedln &  &  &  & \GapWhMeTieMedln &  &  \\
Straight line, 1 channel & \GapMeOneTieMedln & \GapPairOneTieNetLo{} to \GapPairOneTieNetHi & \GapPairOneTieNetCloser & \GapPairOneTieNetSignP & \GapMeOneTieScMedln & \GapPairOneTieScNetLo{} to \GapPairOneTieScNetHi & \GapPairOneTieScNetCloser & \GapPairOneTieScNetSignP & \GapWhMeOneTieMedln & \GapWhPairOneTieNetCloser & \GapWhPairOneTieNetSignP \\
Straight line, 3 channels & \GapMeThreeTieMedln & \GapPairThreeTieNetLo{} to \GapPairThreeTieNetHi & \GapPairThreeTieNetCloser & \GapPairThreeTieNetSignP & \GapMeThreeTieScMedln & \GapPairThreeTieScNetLo{} to \GapPairThreeTieScNetHi & \GapPairThreeTieScNetCloser & \GapPairThreeTieScNetSignP & \GapWhMeThreeTieMedln & \GapWhPairThreeTieNetCloser & \GapWhPairThreeTieNetSignP \\
Straight line, 5 channels & \GapMeFiveTieMedln & \GapPairFiveTieNetLo{} to \GapPairFiveTieNetHi & \GapPairFiveTieNetCloser & \GapPairFiveTieNetSignP & \GapMeFiveTieScMedln & \GapPairFiveTieScNetLo{} to \GapPairFiveTieScNetHi & \GapPairFiveTieScNetCloser & \GapPairFiveTieScNetSignP & \GapWhMeFiveTieMedln & \GapWhPairFiveTieNetCloser & \GapWhPairFiveTieNetSignP \\
Learned shape, 1 channel & \GapMeEndOneTieMedln & \GapPairEndOneTieNetLo{} to \GapPairEndOneTieNetHi & \GapPairEndOneTieNetCloser & \GapPairEndOneTieNetSignP & \GapMeEndOneTieScMedln & \GapPairEndOneTieScNetLo{} to \GapPairEndOneTieScNetHi & \GapPairEndOneTieScNetCloser & \GapPairEndOneTieScNetSignP & \GapWhMeEndOneTieMedln & \GapWhPairEndOneTieNetCloser & \GapWhPairEndOneTieNetSignP \\
Learned shape, 3 channels & \GapMeEndThreeTieMedln & \GapPairEndThreeTieNetLo{} to \GapPairEndThreeTieNetHi & \GapPairEndThreeTieNetCloser & \GapPairEndThreeTieNetSignP & \GapMeEndThreeTieScMedln & \GapPairEndThreeTieScNetLo{} to \GapPairEndThreeTieScNetHi & \GapPairEndThreeTieScNetCloser & $<$0.001 & \GapWhMeEndThreeTieMedln & \GapWhPairEndThreeTieNetCloser & \GapWhPairEndThreeTieNetSignP \\
Learned shape, 5 channels & \GapMeEndFiveTieMedln & \GapPairEndFiveTieNetLo{} to \GapPairEndFiveTieNetHi & \GapPairEndFiveTieNetCloser & $<$0.001 & \GapMeEndFiveTieScMedln & \GapPairEndFiveTieScNetLo{} to \GapPairEndFiveTieScNetHi & \GapPairEndFiveTieScNetCloser & $<$0.001 & \GapWhMeEndFiveTieMedln & \GapWhPairEndFiveTieNetCloser & $<$0.001 \\
\bottomrule
\end{tabular}
}
\end{table*}
\label{sec:s_ratios}
The windows of Fig.~5(b) of the main text have no upper limit. Shirley, linear (window), Tougaard and the tied bg-NN take their level from means over 1\,eV at both ends, under both lines of a pair. Figure~\ref{fig:s_ratios_tied} and Table~\ref{tab:s_ratios_four} give all pairs with two cross-section tables. The dependence on the window in the main text is the median of the largest minus the smallest ratio at 2, 3 and 5 widths, relative to that at 3. For Tougaard it has \RatSpanN{} pairs, because for Co\,2s the widest window holds no positive loss signal. The paired 95\% interval of the difference between the survey-wide bg-NN and each classical background is \RatSpanSvShLo{} to \RatSpanSvShHi{} points for Shirley, \RatSpanSvLinLo{} to \RatSpanSvLinHi{} for the linear (window) background and \RatSpanSvTgLo{} to \RatSpanSvTgHi{} for Tougaard. On the \RatSpanN{} pairs that have all five backgrounds the change is \RatSpanCommonSv\% (survey-wide), \RatSpanCommonTie\% (tied), \RatSpanCommonSh\% (Shirley), \RatSpanCommonLin\% (linear (window)) and \RatSpanCommonTg\% (Tougaard). A straight line across the automatic mask can be compared on the \GapNWhole{} pairs whose secondary line is masked: Au\,4s and Pt\,4s are open. There the change is \GapWhSpanSv\% (survey-wide bg-NN), \GapWhSpanTie\% (tied), \GapWhSpanSh\% (Shirley), \GapWhSpanLin\% (linear (window)) and \GapWhSpanTg\% (Tougaard; \gapdiff{\GapNWhole}{1} pairs, again without Co\,2s), against \GapSpanOne, \GapSpanThree{} and \GapSpanFive\% for the line with one, three and five channels at each end; the paired difference between the line with one channel and the survey-wide bg-NN is \GapSpanOneNetDelta{} points (95\% interval \GapSpanOneNetLo{} to \GapSpanOneNetHi). Tied to the window ends the line changes by \GapSpanOneTie, \GapSpanThreeTie{} and \GapSpanFiveTie\%, and the interval of the difference to the tied bg-NN includes zero. Table~\ref{tab:s_gapmeasured} compares the line with SESSA. Negative differences are kept. This matters for the survey-wide bg-NN, which lies above the data before broad weak lines: with the cut its median $|\ln r|$ would be \RatCutSvMedln{} instead of \RatMedln, and Pt\,4s would come out at \RatCutPtFourS{} instead of \RatPtFourS. The other medians change by at most 0.02. Against Shirley with one channel at each end, the tied bg-NN is closer to SESSA on \RatPairTieOneNNCloser{} of the \RatPairs{} pairs (sign test $p=\RatPairTieOneSignP$), and on \RatPairTieScOneNNCloser{} ($p=\RatPairTieScOneSignP$) with Scofield's cross sections. For Pd\,3s the data at the high-binding-energy end of the window lie about 1\% of the line height below the other end; the tied backgrounds are nearly flat there.

Survey-wide, all fills of the mask give ratios below SESSA's (medians \GapMeOneMedian, \GapMeThreeMedian{} and \GapMeFiveMedian{} for the straight line): they count the wings of a line outside the mask as background, for the two lines of a pair by different amounts. None of the intervals between the line and bg-NN in Table~\ref{tab:s_gapmeasured} excludes zero, and neither background is favored. Against Shirley the survey-wide line is not separated either; tied to the window ends the line is closer to SESSA than Shirley on only \GapPairOneTieShCloser, \GapPairThreeTieShCloser{} and \GapPairFiveTieShCloser{} of the \RatPairs{} pairs ($p=\GapPairOneTieShSignP$, \GapPairThreeTieShSignP{} and \GapPairFiveTieShSignP). Both filled between the same ends of the mask, the straight line is closer to SESSA than the learned shape on \gapdiff{\gapdiff{\RatPairs}{\GapPairEndOneLineCloser}}{\GapNOpen}, \gapdiff{\gapdiff{\RatPairs}{\GapPairEndThreeLineCloser}}{\GapNOpen}{} and \gapdiff{\gapdiff{\RatPairs}{\GapPairEndFiveLineCloser}}{\GapNOpen}{} of the \RatPairs{} pairs survey-wide for one, three and five channels, with \GapNOpen{} pairs equal ($p=\GapPairEndOneLineSignPNoEq$, \GapPairEndThreeLineSignPNoEq{} and \GapPairEndFiveLineSignPNoEq{} without them), and on \gapdiff{\gapdiff{\RatPairs}{\GapPairEndOneTieLineCloser}}{\GapNOpen}, \gapdiff{\gapdiff{\RatPairs}{\GapPairEndThreeTieLineCloser}}{\GapNOpen}{} and \gapdiff{\gapdiff{\RatPairs}{\GapPairEndFiveTieLineCloser}}{\GapNOpen}{} when both are tied to the window ends as well ($p=\GapPairEndOneTieLineSignPNoEq$, \GapPairEndThreeTieLineSignPNoEq{} and \GapPairEndFiveTieLineSignPNoEq). Between the survey-wide bg-NN and Shirley the sign of the difference changes when only the \GapNWhole{} pairs are counted, with both cross-section tables; it stays not separated.

All bg-NN values carry an alignment scatter, determined with windows of at most 12\,eV to each side: the
result depends on where the 0.1\,eV measured channels fall within a 0.70\,eV grid bin.
Shifting the measured energy scale by fractions of a bin (0--0.6\,eV in 0.1\,eV steps, \PhN{} alignments)
moves the median $|\ln|$ between \PhRelMin{} and \PhRelMax{} ($\PhRelMean\pm\PhRelSd$). Point sampling at the bin
centers instead of the rebin gives \PhRelPointMean{}$\pm$\PhRelPointSd. Shirley needs no grid and has no alignment scatter. Differences below the alignment scatter (\PhRelSd) in median $|\ln|$ are not resolved by this test.

SESSA's defaults differ from Scofield's cross sections \citep{scofield1976} mainly for the 4s lines of Ta, W, Pt and Au, which are \RatPcsLow{} to \RatPcsHigh\% higher relative to 4f, and for their 4d lines, which are \RatPcsDLow{} to \RatPcsDHigh\% lower. The factors are ratios of zero-loss line areas in pairs of simulations that differ only in the table. The cross sections of Trzhaskovskaya and Yarzhemsky \citep{trzhaskovskaya2018}, continued from 1500 to 1486.6\,eV on a log-log line, are \RatTrzLow{} to \RatTrzHigh\% above Scofield's for these 4s lines. The Pt spectrum has a step of \RatPtStep{} $\pm$ \RatPtStepErr\,\% from one channel to the next at 700\,eV binding energy, which is taken for an artifact of the recording or merging. The data are not corrected; no integration window crosses it, but the network sees it.

In the wide window of Fig.~5(a) of the main text, the net area of Pt\,4d from 300 to 345\,eV depends on where the window ends. With the far end at 360, 380 and 400\,eV it is larger than with 345\,eV by \RatPtGrowTieSixty, \RatPtGrowTieEighty{} and \RatPtGrowTie\% for the tied bg-NN, by \RatPtGrowTgSixty, \RatPtGrowTgEighty{} and \RatPtGrowTg\% for Tougaard with the standard loss curve, and by \RatPtGrowShSixty, \RatPtGrowShEighty{} and \RatPtGrowSh\% for Shirley. The shape of bg-NN is fixed and only a straight line changes with the window, so its smaller growth is partly built in and no evidence of accuracy. The net area with the fitted Tougaard curve is \RatPtFitOverTieLo{} to \RatPtFitOverTieHi{} times that of the tied bg-NN when the fit starts between 345 and 360\,eV. The fit assumes that no signal of the lines lies beyond its start.

\begin{figure*}[p]
\centering
\includegraphics[width=\textwidth]{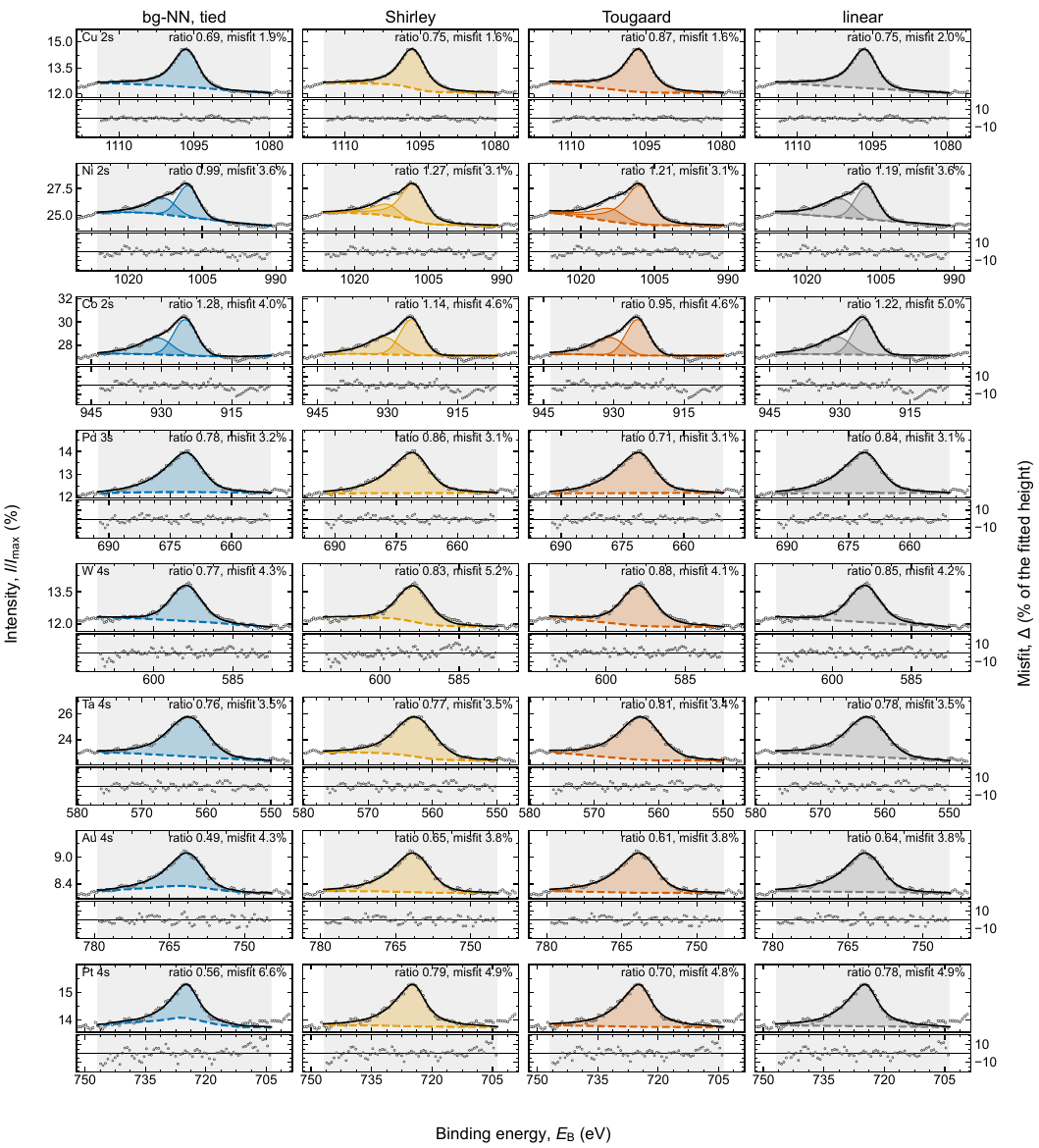}
\caption{Fits of the eight deep s lines on four backgrounds tied to the data at the window ends (means over 1\,eV). Upper panels: data (points), background (dashed), components (colored) and sum (black). Lower panels: data minus fit, on one scale within a figure but not between Figs.~\ref{fig:s_fits_deep}--\ref{fig:s_fits_pd}. Points: running means over 3, 5 or 9 channels, only every second to seventh drawn. Grey: integration window. Ratio: to the main line, measured $\div$ SESSA (default cross sections), from the area between data and background, not from the fitted peaks (Table~\ref{tab:s_ratios_four}). It also holds the principal line, whose background changes with it and whose fit is not shown. One channel more in the means at the window ends (11 instead of 10) changes the ratios by \FitEndsMedian\% (median) and by at most \FitEndsMax\%. Misfit: root mean square in percent of the fitted height. A single component has no physical meaning. The least good fits are Pt\,4s (\FitMisPtRestLow{} to \FitMisPtRestHigh\%; \FitMisPtTie\% with the tied bg-NN), W\,4s with Shirley (5.2\%) and Co\,2s (\FitMisCoLow{} to \FitMisCoHigh\%).}
\label{fig:s_fits_deep}
\end{figure*}

\begin{figure*}[p]
\centering
\includegraphics[width=\textwidth]{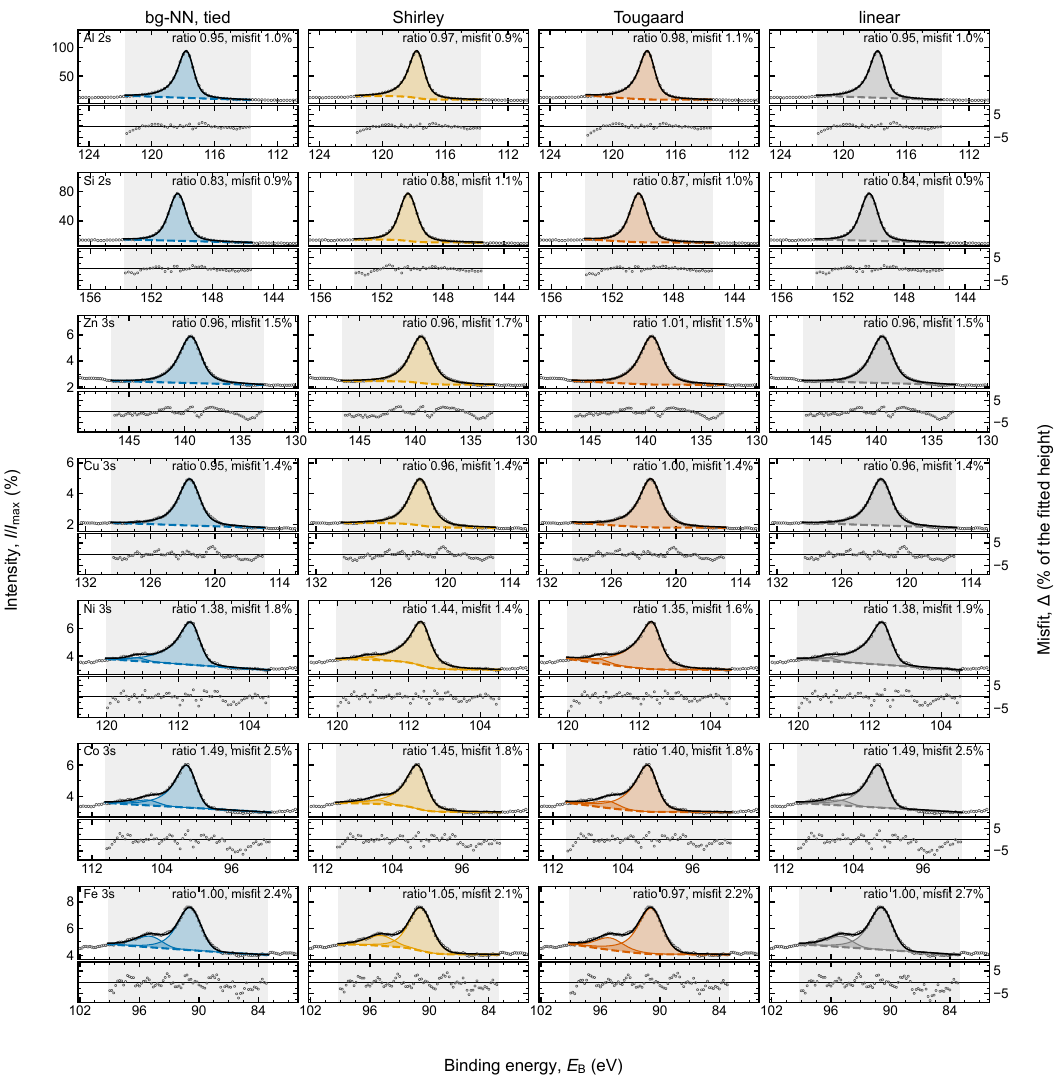}
\caption{As Fig.~\ref{fig:s_fits_deep}, for the seven shallow s lines.}
\label{fig:s_fits_shallow}
\end{figure*}

\begin{figure*}[p]
\centering
\includegraphics[width=\textwidth]{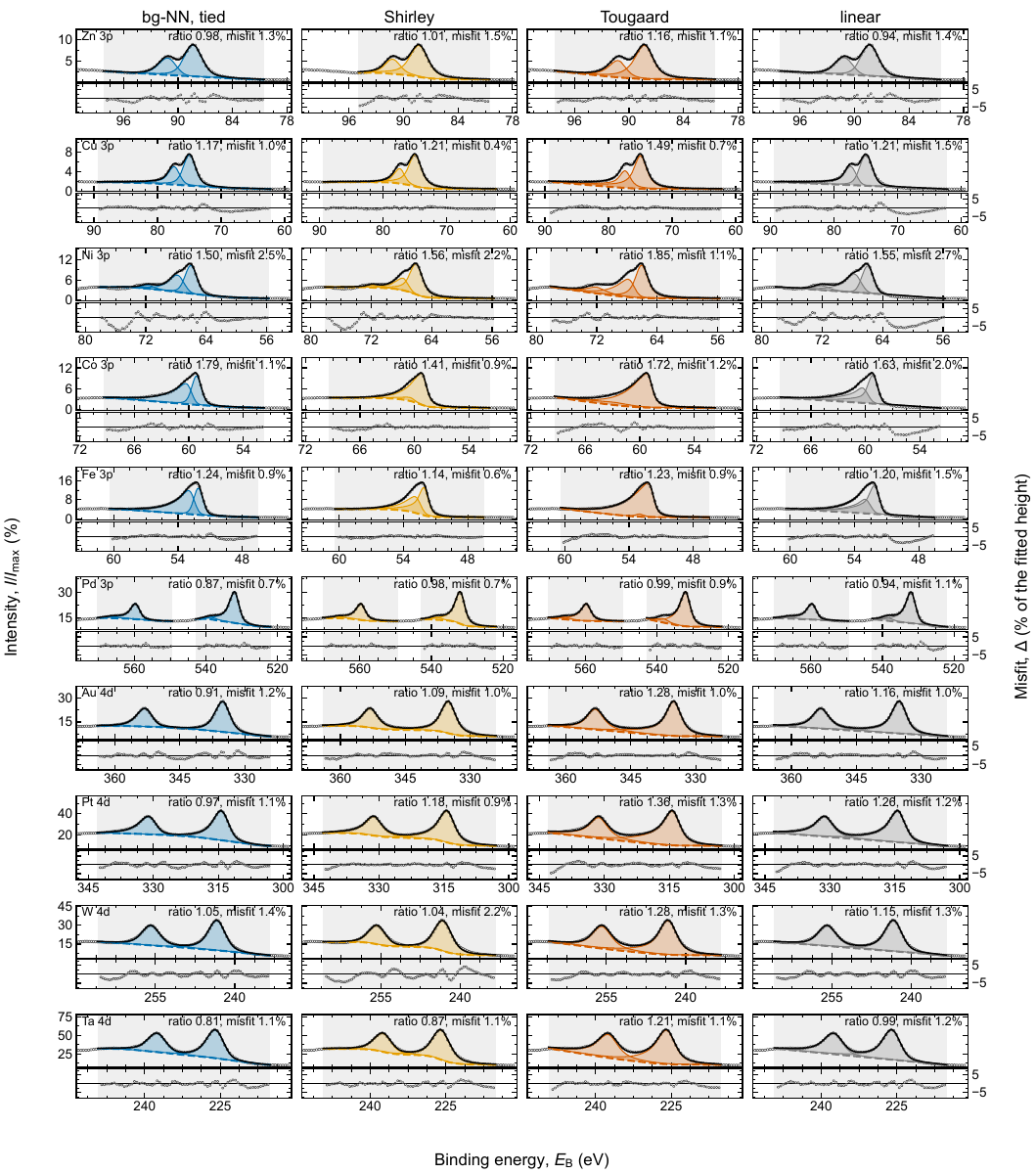}
\caption{As Fig.~\ref{fig:s_fits_deep}, for the ten p and d lines. The two windows of Pd\,3p are fitted separately; ratio and misfit are for both together. For Zn\,3p Shirley's window ends at 95\,eV.}
\label{fig:s_fits_pd}
\end{figure*}

Figures~\ref{fig:s_fits_deep}--\ref{fig:s_fits_pd} show a fit of every secondary line on each of the four tied backgrounds. The ratios do not use these fits: they come from the area between the data and the background. Each line is described by one to three components, a Voigt line and the same line with a one-sided exponential tail to higher binding energy. Free are the position of the first component, the distances of the others within fixed limits, a common Gaussian width, a common decay length, the Lorentzian width of each component and all areas, which cannot be negative; all within fixed limits. In 31 of the 104 fits one or more parameters stand at a limit, in most of them a Lorentzian width at its lower limit of 0.1\,eV; for Au~4s it is the position. All channels of a window have the same weight. The misfit is the root mean square of data minus fit over the window, after a running mean of 3, 5 or 9 channels (windows up to 12, up to 25 and above 25\,eV), in percent of the highest point of the fitted line. Its median over the \RatPairs{} lines is \FitMisTie\% with the tied bg-NN, \FitMisSh\% with Shirley, \FitMisTg\% with Tougaard and \FitMisLin\% with the linear (window) background; for one line the four values differ by \FitMisSpread{} points (median; at most \FitMisSpreadMax). On \FitBestAlone{} lines one background alone has the smallest misfit to one decimal; on \FitBestClosest{} of them it is also the one closest to SESSA, where chance would give \FitBestChance. Even close fits leave line-area ratios typically \FitDevLow{} to \FitDevHigh\% away from the simulation, depending on background and cross sections. For Co\,2s the data dip below all four backgrounds on the low-binding-energy side of the line, which components with positive areas cannot follow. The upper panels show 70 to 110 points each; the misfit uses all channels.

\begin{table*}[h]
\centering
\caption{Every pair except Fe\,2s, measured $\div$ SESSA, with five backgrounds and two cross-section tables; half-window of the secondary line; ratio of the default to Scofield's cross sections for the pair.}
\label{tab:s_ratios_four}
{\footnotesize\begin{tabular}{llrrrrrrrrrrrr}
\toprule
 & & & & \multicolumn{5}{c}{SESSA's default cross sections} & \multicolumn{5}{c}{Scofield's cross sections} \\
Element & pair & \shortstack[r]{half-window\\(eV)} & \shortstack[r]{default /\\Scofield} & \shortstack[r]{bg-NN,\\survey} & \shortstack[r]{bg-NN,\\tied} & Shirley & \shortstack[r]{linear\\(window)} & Tougaard & \shortstack[r]{bg-NN,\\survey} & \shortstack[r]{bg-NN,\\tied} & Shirley & \shortstack[r]{linear\\(window)} & Tougaard \\
\midrule
Zn & 3s / 2p & 6.9 & 1.01 & 0.88 & 0.96 & 0.96 & 0.96 & 1.01 & 0.89 & 0.96 & 0.97 & 0.97 & 1.02 \\
Zn & 3p / 2p & 8.1 & 0.99 & 0.97 & 0.98 & 1.01 & 0.94 & 1.16 & 0.96 & 0.97 & 1.00 & 0.93 & 1.14 \\
Cu & 2s / 2p & 17.4 & 1.03 & 0.71 & 0.69 & 0.75 & 0.75 & 0.87 & 0.73 & 0.71 & 0.78 & 0.77 & 0.89 \\
Cu & 3s / 2p & 7.2 & 1.01 & 0.98 & 0.95 & 0.96 & 0.96 & 1.00 & 0.99 & 0.96 & 0.97 & 0.96 & 1.01 \\
Cu & 3p / 2p & 12.9 & 0.99 & 1.09 & 1.17 & 1.21 & 1.21 & 1.49 & 1.09 & 1.16 & 1.20 & 1.20 & 1.48 \\
Ni & 2s / 2p & 17.7 & 1.03 & 0.74 & 0.99 & 1.27 & 1.19 & 1.21 & 0.76 & 1.01 & 1.30 & 1.22 & 1.24 \\
Ni & 3s / 2p & 9.3 & 1.01 & 1.19 & 1.38 & 1.44 & 1.38 & 1.35 & 1.20 & 1.39 & 1.45 & 1.39 & 1.36 \\
Ni & 3p / 2p & 10.5 & 0.99 & 1.00 & 1.50 & 1.56 & 1.55 & 1.85 & 0.99 & 1.49 & 1.55 & 1.54 & 1.84 \\
Co & 2s / 2p & 18.6 & 1.02 & 0.79 & 1.28 & 1.14 & 1.22 & 0.95 & 0.80 & 1.30 & 1.16 & 1.24 & 0.97 \\
Co & 3s / 2p & 9.6 & 1.01 & 1.42 & 1.49 & 1.45 & 1.49 & 1.40 & 1.43 & 1.50 & 1.46 & 1.50 & 1.41 \\
Co & 3p / 2p & 8.1 & 0.99 & 1.17 & 1.79 & 1.41 & 1.63 & 1.72 & 1.16 & 1.78 & 1.40 & 1.62 & 1.71 \\
Fe & 3s / 2p & 8.1 & 1.01 & 1.31 & 1.00 & 1.05 & 1.00 & 0.97 & 1.32 & 1.01 & 1.06 & 1.01 & 0.98 \\
Fe & 3p / 2p & 6.3 & 0.99 & 1.01 & 1.24 & 1.14 & 1.20 & 1.23 & 1.00 & 1.23 & 1.14 & 1.19 & 1.22 \\
Pd & 3s / 3d & 21.3 & 1.05 & 0.51 & 0.78 & 0.86 & 0.84 & 0.71 & 0.54 & 0.83 & 0.90 & 0.89 & 0.75 \\
Pd & 3p / 3d & 10.5 & 1.00 & 0.73 & 0.87 & 0.98 & 0.94 & 0.99 & 0.72 & 0.87 & 0.98 & 0.93 & 0.98 \\
Si & 2s / 2p & 4.2 & 1.01 & 0.91 & 0.83 & 0.88 & 0.84 & 0.87 & 0.92 & 0.84 & 0.88 & 0.84 & 0.87 \\
Au & 4s / 4f & 17.4 & 1.33 & 0.43 & 0.49 & 0.65 & 0.64 & 0.61 & 0.57 & 0.65 & 0.86 & 0.85 & 0.81 \\
Au & 4d / 4f & 11.1 & 0.95 & 0.97 & 0.91 & 1.09 & 1.16 & 1.28 & 0.92 & 0.86 & 1.04 & 1.10 & 1.22 \\
Al & 2s / 2p & 4.0 & 1.01 & 1.11 & 0.95 & 0.97 & 0.95 & 0.98 & 1.12 & 0.96 & 0.97 & 0.96 & 0.99 \\
Pt & 4s / 4f & 21.6 & 1.30 & 0.12 & 0.56 & 0.79 & 0.78 & 0.70 & 0.15 & 0.73 & 1.02 & 1.02 & 0.92 \\
Pt & 4d / 4f & 11.4 & 0.95 & 1.03 & 0.97 & 1.18 & 1.26 & 1.36 & 0.98 & 0.91 & 1.12 & 1.20 & 1.29 \\
W & 4s / 4f & 16.5 & 1.20 & 0.62 & 0.77 & 0.83 & 0.85 & 0.88 & 0.74 & 0.93 & 0.99 & 1.01 & 1.06 \\
W & 4d / 4f & 10.2 & 0.93 & 0.97 & 1.05 & 1.04 & 1.15 & 1.28 & 0.91 & 0.98 & 0.97 & 1.08 & 1.19 \\
Ta & 4s / 4f & 13.5 & 1.17 & 0.81 & 0.76 & 0.77 & 0.78 & 0.81 & 0.95 & 0.89 & 0.91 & 0.92 & 0.95 \\
Ta & 4d / 4f & 11.4 & 0.93 & 1.02 & 0.81 & 0.87 & 0.99 & 1.21 & 0.95 & 0.75 & 0.81 & 0.92 & 1.13 \\
\bottomrule
\end{tabular}
}
\end{table*}

\clearpage
\section{SESSA's windowed simulations and output grid}
\label{sec:s_window}
\begin{figure*}[t]
\centering
\includegraphics[width=\textwidth]{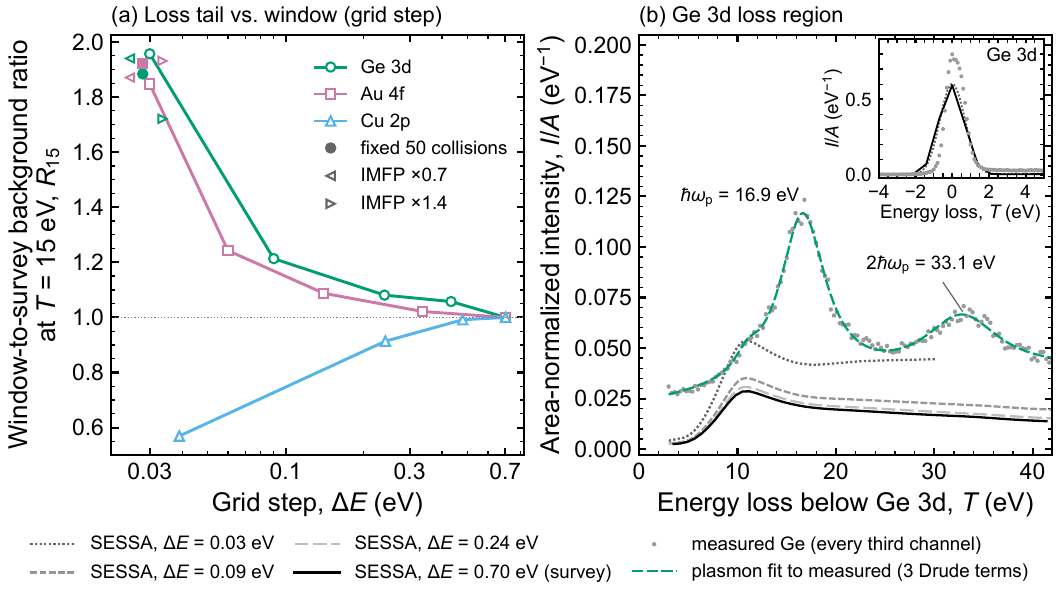}
\caption{SESSA's simulated inelastic background depends on the output window (nested
kinetic-energy windows, identical samples, SESSA v2.3.0). (a)~Background 15\,eV below the
line, relative to the full-survey window ($R_{15}$), against the grid step $\Delta E$ (2048 channels per
window, so the window narrows as the step is refined): for Ge\,3d and Au\,4f no line enters or leaves the window, yet the loss tail grows
up to $\sim$2$\times$ in the narrowest windows; at a fixed window the grid changes it by at most \SessaGridWinMaxPct\% (Sec.~\ref{sec:s_window}) (filled symbols: fixed 50 collisions instead of SESSA's
automatic count); for Cu\,2p narrow windows exclude the LMM Auger and higher-lying lines,
whose losses are then missing; open triangles: IMFP scaled by 0.7 ($\triangleleft$) and 1.4
($\triangleright$), offset horizontally for visibility; lines guide the eye. (b)~Ge\,3d loss
region for four windows (lines; the 0.03\,eV window ends at $T\approx30$\,eV), each scaled
to unit zero-loss area $A$ (intensity $I/A$ against energy loss $T$), with the measured Ge standard (points, every third channel,
above-line level removed, unit peak area) and its fitted plasmon model (dashed: the sum of three Drude terms (surface plasmon, bulk
plasmon $\hbar\omega_{\mathrm{p}}$ and $2\hbar\omega_{\mathrm{p}}$) on a linear inelastic
background). Inset: the primary Ge\,3d line
on the same scale: position and area are reproduced, but the Gaussian line
shape set in the simulation ($\sigma_{\mathrm{G}}=0.6$\,eV; apparent FWHM \GeFwhmSessa--\GeFwhmSessaFine\,eV) is
broader than the measured 3d doublet (\GeFwhmMeas\,eV). Zero-loss intensities agree across
all windows to \LadderZlDev\%.}
\label{fig:sessawin}
\end{figure*}

The labels are only as exact as the simulation, and three properties of SESSA set the
limits of what can be validated. First, a
simulation restricted to an energy window contains the inelastic intensity of the lines inside
that window only, so windowed runs are not a valid truth for analysis regions (below Cu\,2p a
$\pm$30\,eV window carries \CuNarrowR{} of the survey background 15\,eV below the line).
Second, even with no line entering or leaving the window, the near-line loss tail grows as the
window narrows, up to \GeStepFine-fold below Ge\,3d in the narrowest window (2048 channels of 0.03\,eV),
independently of the collision count, of the mean free path and of the output grid: at a fixed step of 0.027\,eV the peak-normalized Ge\,3d background 8\,eV below the line, relative to the survey's, falls from \SessaWinRatioFiftyFive{} in a \SessaWinWidthFiftyFive-eV window to \SessaWinRatioEightEighty{} in an \SessaWinWidthEightEighty-eV one, while at a fixed window the grid changes it by at most \SessaGridWinMaxPct\%; SESSA's near-line inelastic
tail depends on the simulated window, and the survey labels, simulated over the full range, change by at most \SessaGridSurveyMaxPct\% when the survey grid is refined. Third, measured spectra cannot settle the question, because SESSA's loss function
misses the dominant structure: the measured Ge\,3d loss region is governed by the bulk plasmon
at \GeBulkE\,eV and its double excitation, whereas every SESSA window shows a single smooth
loss maximum near \GeSessaLossMax\,eV (Fig.~\ref{fig:sessawin}); even for
Au\,4f, which has no sharp plasmon, the measured inelastic step per unit peak area is
\AuMeasOverSurvey- and \AuMeasOverFine-fold the survey- and narrow-window values.

Analysts fit high-resolution region scans, so the analyst's actual object was simulated:
\nHrRegions{} paired-run regions (primary and auto-detected secondary lines of \nHrSolids{}
elemental solids, 2048 channels over $\pm$30\,eV, $\approx$0.03\,eV sampling), and the window protocol was run on them at half-widths of 10--25\,eV. For the \emph{classical}
constructions this benchmark is fully self-consistent: on clean elemental fine regions
windowed Tougaard is excellent (median under-peak RMS $\HrTgRms\times10^{-3}$,
$|\Delta A/A|=\HrTgArea\%$, window-choice span only \HrWinTg{} percentage points of
$|\Delta A/A|$), while Shirley ($\HrShRms\times10^{-3}$, $\HrShArea\%$) and linear (window)
($\HrLinRms\times10^{-3}$, $\HrLinArea\%$, \HrWinLin{} points window span) remain poor.

For the survey-informed bg-NN, this campaign exposed a validation limit of the simulation
itself, which was traced with a controlled nested-window test (Fig.~\ref{fig:sessawin}:
identical sample definitions, one SESSA version, only the kinetic-energy window varied).
Zero-loss intensities are consistent across windows (area ratio within \LadderZlDev\% for
all \nLadderWin{} controlled windows, and within 0.5\% for \nZlAgree{} of the \nZlTotal{}
archived region/survey pairs). The inelastic part is not, for the two reasons given above: a windowed simulation contains the inelastic intensity only of the lines inside
its window, and a line's own loss tail grows as the window narrows, independently of the
collision count and of the IMFP (scaling SESSA's IMFP by 0.7 and 1.4 scales the zero-loss
intensity as expected, \ImfpZlLo$\times$ and \ImfpZlHi$\times$, but changes the
fine-to-survey ratio by at most \ImfpMaxDev\%), and of the output grid: at a fixed step of 0.027\,eV the peak-normalized Ge\,3d background 8\,eV below the line, relative to the survey's, is \SessaWinRatioFiftyFive, \SessaWinRatioOneTen, \SessaWinRatioTwoTwenty, \SessaWinRatioFourForty{} and \SessaWinRatioEightEighty{} in windows \SessaWinWidthFiftyFive, \SessaWinWidthOneTen, \SessaWinWidthTwoTwenty, \SessaWinWidthFourForty{} and \SessaWinWidthEightEighty\,eV wide, while in the \SessaWinWidthFiftyFive-eV window 2048, 8192 and 32768 channels agree within \SessaGridWinMaxPct\%, and refining the survey grid up to 32768 channels changes the background of Ge, Si and Au by at most \SessaGridSurveyMaxPct\%. Across the \nZlTotal{} archived elements,
inclusion and window width together give window/survey background ratios of \VtwoMin--\VtwoMax{} at
15\,eV loss. Scored against region truth, the exact survey background itself (interpolated
and anchored) has a median error of $\HrOracleRms\times10^{-3}$, and bg-NN scores
$\HrNNRms\times10^{-3}$; the windowed spectra also idealize the classical benchmark, since
each region is background-free on its high-kinetic-energy side.

\section{\NoCaseChange{CONSTRUCTION OF THE LABELS}}
\label{sec:s_labels}
This section gives the details behind Sec.~III\,A of the main text.

\paragraph{Peak-matched subtraction.} One property of this construction must be handled:
the two runs are simulated independently, so under an intense line the raw pointwise
difference carries a residual proportional to the peak's own shape: the full run's
zero-loss peak differs in amplitude from the zero-loss run's by \ZlDevMinPct--\ZlDevMaxPct\% on the ten benchmark lines (ratio \ZlAmpMin--\ZlAmpMax, below unity on \ZlNBelowOne{} and above on \ZlNAboveOne{} of them; the fitted shift $\delta E$ below is \ZlShiftMaxAbs\,eV on every line), producing bipolar cancellation residuals under the lines. The residuals do not average out over repeated runs with the same settings. Every
label is therefore built by \emph{peak-matched} subtraction: per zero-loss peak zone, an amplitude $s$ and a
sub-channel shift $\delta E$ of the zero-loss template are fitted against the full spectrum
above a local flank bridge and $s\,n_{\mathrm{zl}}(E-\delta E)$ is subtracted; the channels
within $\pm4.5$\,eV of each zero-loss peak maximum are then replaced by a shape-preserving
monotone (PCHIP) interpolation \citep{fritsch1980} anchored on the background either side. The label is
therefore transport output everywhere except in these windows, where it is a physically
constrained interpolation of the flanks. This is benign wherever the loss function is small
within a few eV of zero loss, but it smooths genuine structure where losses set in below
$\sim$5\,eV (alkali plasmons, low-energy interband losses of the noble and late transition
metals, small-gap onsets). As validation, re-fitting the residual zero-loss amplitude
$\alpha$ on the matched labels collapses it from 1.3--6\% (raw subtraction) to $\le0.1$\% on
9 of the 10 benchmark lines (0.46\% on Au). Peak matching and the interpolation are part of how the label is defined, and all benchmarks score against the labels as defined here.

\paragraph{Auger support cut.} A second, smaller defect concerns Auger lines. SESSA renders
them sharp in the full run but broadened in the zero-loss run, so $n_0-n_{\mathrm{zl}}$
leaves a negative dent flanked by a positive spike under some Auger features. The zero-loss support used in the peak-matched subtraction is therefore restricted to the line cores
(\texttt{match\_background(\ldots, support\_cut=True)}), which removes the artifact without
touching the inter-peak label. Besides the \nDatasetPairs{} pairs of the dataset the label store holds \nStoreNotDataset{} configurations that were not used to train the general model: \StoreExtraSeriesN{} of Au and the Cu series for the specialists, \StoreExtraCarbonN{} with thin layers of graphitic carbon, and \nIodinePairs{} of SiO$_2$ on Si with false iodine lines (Sec.~\ref{sec:s_specialist}). Over the \AugerNLabels{} label pairs (the \nLabelStore{} pairs of the label store and \nAnchorPairs{} $\lambda$-anchor runs) the correction changes bins in \AugerFracChanged\% of them; the number of
labels whose residual zero-loss amplitude exceeds 1\% falls from \AugerAlphaOneBefore{} to
\AugerAlphaOneAfter{}, and those above 5\% from \AugerAlphaFiveBefore{} to
\AugerAlphaFiveAfter{}. The benchmarked model is
trained and evaluated on the corrected labels; on the \nNarrowLines{} benchmark lines of
Table~I, none of whose windows contains an Auger line, the classical
baselines are unchanged.

\paragraph{What bounds the label.} Four properties of the chain bound what ``exact''
means. (i)~Within $\pm4.5$\,eV of each zero-loss maximum the label is an interpolation, and
this is the region the under-peak metric scores. (ii)~The full run's zero-loss peak differs by \ZlDevMinPct--\ZlDevMaxPct\% from
the zero-loss run's, in either direction, an inconsistency of the same order as the area errors
compared in Sec.~IV\,B. (iii)~SESSA's near-line tail depends on the simulated energy window:
15\,eV below Ge\,3d and Au\,4f it grows by up to \GeStepFine$\times$
and \AuStepFine$\times$ in the narrowest windows, whereas refining the output grid changes it by at most \SessaGridWinMaxPct\% at a fixed window and by at most \SessaGridSurveyMaxPct\% on the survey (Sec.~V\,B). (iv)~SESSA has no Ge bulk
plasmon.

The measured excess of the inelastic step (Sec.~III\,A) is partly surface and intrinsic loss
that the simulation omits \citep{simonsen1997, gnacadja2020}. In region mode the endpoint anchor absorbs the missing step, and the network contributes the SESSA-like part of the background shape.

\paragraph{Which loss function the labels carry.} SESSA takes the differential inverse
inelastic mean free path from its optical-data database where a material is listed and falls
back to Tougaard's universal cross-section otherwise \citep{werner2024sessa}; the campaign driver of this work
set neither, so the choice was SESSA's. The kernel was read back from SESSA~2.3, the version of the label-store re-simulation, with the campaign's parameters for each of the \nShapeMaterials{} bulk materials (the non-layered systems of the dataset, that is \nShapeTrain{} of the \nTrainMat{} training, \nShapeVal{} of the \nValMat{} validation and \nShapeTest{} of the \nTestMat{} test systems, and \nShapeNoSplit{} materials outside it) and for the oxide overlayers, and its shape was compared with the universal form $T/(C+T^2)^2$ ($T$: energy loss; $C=1643$\,eV$^2$). The two classes separate cleanly: every universal-class kernel matches this form to a relative $L_2$ residual of at most \ShapeThreshUniversal, and every other kernel misses it by at least \ShapeResidOpticalMin{} (\ShapeResidOpticalMinMaterial). For every material read back, SESSA~2.3 uses optical loss data
exactly when its optical database has an entry for that material, and Tougaard's universal cross-section otherwise: \nShapeOptical{} materials carry optical loss functions (\ShapeOpticalList), \nShapeUniversal{} materials and both overlayers the universal kernel. The v2.2.2 campaign that produced the labels applies the same documented rule \citep{werner2024sessa}, and its database entries for these materials are taken to be the same. The universal kernels peak at \ShapePeakUniversalMin--\ShapePeakUniversalMax\,eV loss, the optical ones anywhere between \ShapePeakOpticalMin\,eV (\ShapePeakOpticalMinMaterial) and \ShapePeakOpticalMax\,eV (\ShapePeakOpticalMaxMaterial). Every line of Table~I comes from a material with optical data, as does SiO$_2$; TiO$_2$, Al$_2$O$_3$, Cu$_2$O, the alloys and most other compounds carry the universal kernel, the same one the Tougaard construction uses.
This holds for samples without an overlayer, as in Table~I and the survey comparison (Fig.~\ref{fig:failuremap}). In a layered sample SESSA, with its default setting, applies the loss function of the uppermost layer at all depths. This is seen in the v2.2.2 spectra of Al, Si, Mg and Be: under 0.2\,nm of CH$_2$ their plasmon losses are replaced by the smooth universal shape, and under 0.5\,nm of carbon by the losses of carbon. Of the \nDatasetPairs{} pairs, 352 have no overlayer, 864 are covered by CH$_2$, 176 by carbon and 162 by an oxide or another solid. The 864 pairs under CH$_2$ therefore carry the universal kernel whatever the material below is. The dataset therefore holds no example of a sharp substrate loss structure below a thin contamination layer, which measured spectra can show.
This has two consequences for what follows. The learned background is, for the samples with the universal kernel, a learned
\emph{transport} solution with the universal kernel (multiple scattering, depth
distribution and the step it produces), not a learned loss function; and the
compound-class agreement of the survey Tougaard construction with the simulation
(Sec.~IV\,B) is a same-kernel result, whereas every line of Table~I also tests the loss-function physics.

\section{\NoCaseChange{CHECK OF THE SIMULATION INPUT}}
\label{sec:s_simcheck}
After the benchmark was frozen, a fault was found in the way the simulations had been fed. SESSA's command-line interface drops the input line that straddles each 4096-byte read of its standard input. A lost input line keeps the area of the photoemission line but resets its shape, width or shift to the defaults. In scripted runs this hits only long peak-definition blocks. The simulations were repeated without the fault and compared. The repeated runs use a driver that paces its input and reads every peak back.

First, the $\sigma_{\mathrm{G}}=0.3$\,eV campaign (set~2 of Sec.~IV\,I) was repeated with its inelastic-mean-free-path (IMFP) anchors and the high-entropy-alloy validation spectra. The zero-loss shape changes in \RerunFracTwo\% of the campaign (\RerunNTwo{} of \RerunTotTwo), in \RerunFracAnc\% of the anchors and in all \RerunTotHea{} high-entropy-alloy spectra. Under the peaks the label moves by a median of $\RerunUpMed\times10^{-3}$ and at most $\RerunUpMax\times10^{-3}$, with 95\% of the changes below $\RerunUpPNinetyFive\times10^{-3}$, i.e.\ at or below the convention floor of Sec.~III\,A of the main text; no line area moves by more than \RerunAreaMax\%. Scored on the corrected set-2 labels, the mean under-peak root-mean-square (RMS) error of every model variant changes by less than $0.01\times10^{-3}$. The $\sigma_{\mathrm{G}}=0.3$\,eV variant was also retrained on the corrected labels with identical augmentation draws and seeds. The five-member ensemble error on the held-out labels of the original campaign (set~1) falls from \RerunEnsOld{} to $\RerunEnsNew\times10^{-3}$, but the changes member by member (\RerunMemOld{} to $\RerunMemNew\times10^{-3}$, single-seed spread $\RerunMemStd\times10^{-3}$, lower on \RerunMemBetter{} of 5 seeds, paired $p=\RerunMemP$) and of the survey-wide median (\RerunSurvOld\% against \RerunSurvNew\%, $p=\RerunSurvP$) stay within the retraining scatter.

Second, the complete label store of the final model was repeated on SESSA~2.3 \citep{werner2026sessa} (\LinNAll{} configurations, \LinNTrain{} of them in the dataset, across the training, validation and test materials). Under the peaks the labels of the \nDatasetPairs{} pairs of the dataset move by a median of $\LinUpMed\times10^{-3}$, with 95\% of the changes below $\LinUpPNinetyFive\times10^{-3}$ and at most $\LinUpMax\times10^{-3}$; the changes of the \nStoreOtherExcluded{} other sound configurations are of the same size (median $\LinOtherUpMed\times10^{-3}$, 95\% below $\LinOtherUpPNinetyFive\times10^{-3}$, at most $\LinOtherUpMax\times10^{-3}$), and the \nIodinePairs{} with false iodine lines (Sec.~\ref{sec:s_specialist}) are left out; the peak-to-total area moves by a median of \LinAreaMed\%. Scored on these labels without retraining, the held-out error of the final five-member ensemble is $\LinEnsClean\times10^{-3}$ against $\LinEnsAc\times10^{-3}$ on the original labels. Member by member (\LinMemOld{} to $\LinMemNew\times10^{-3}$, single-seed spread $\LinMemStd\times10^{-3}$, paired $p=\LinMemP$; survey-wide median \LinSurvOld\% against \LinSurvNew\%, $p=\LinSurvP$) no metric moves beyond the single-seed spread. The measured standards are not scored against the simulated labels.

\section{\NoCaseChange{TRAINING DATA AND NETWORK}}
\label{sec:s_training}
\paragraph{Augmentation.}
Each labeled pair is expanded into 48 variants sampling the experimental degrees of
freedom of a laboratory spectrometer: Gaussian instrument broadening
(full width at half maximum, FWHM $\sim\mathcal{U}[0.3,1.5]$\,eV) on top of the Gaussian line shape set in SESSA ($\sigma_{\mathrm{G}}=0.6$\,eV, i.e.\ FWHM \SessaFwhm\,eV;
SESSA's line-width parameter is a standard deviation); rigid energy-calibration
shift ($\mathcal{U}[-0.3,0.3]$\,eV); Poisson counting noise with peak count rates
$N_{\max}\sim\log\mathcal{U}[50,3\times10^4]$\,counts/s per channel; an additive Gaussian
noise term standing in for dark counts and stray electrons (standard deviation
$\mathcal{U}[0.002,0.015]$ of the spectrum maximum); and IMFP
scaling $s_\lambda=\lambda/\lambda_{\mathrm{SESSA}}\sim\mathcal{N}(1,0.04)$, a deliberately
mild perturbation, realized by quadratic interpolation between dedicated SESSA anchor
simulations at perturbed $\lambda$ (not by rescaling the spectra). Broadening is linear, so
$n_0=n_{\mathrm{zl}}+b$ remains exact through the augmentation chain; the noise is applied
to the input only, the label stays clean. This yields \nDatasetSpectra{} spectra, of which
\nTrainSpectra{} (training materials only) are used for optimization.

\paragraph{Line widths.} Even before instrument broadening the simulated lines (FWHM \SessaFwhm\,eV) are
broader than the core lines of a modern monochromated spectrometer (Ge\,3d: \GeFwhmMeas\,eV
measured against \GeFwhmSessa\,eV simulated). For the model, the zero-loss lines of every training pair are therefore re-rendered at narrower widths: each
zero-loss spectrum is decomposed by non-negative least squares into Gaussian components at
the tabulated line energies and re-synthesized with a mixture of narrower $\sigma_{\mathrm{G}}$
(FWHM 0.3--2.0\,eV); the decomposition reproduces the zero-loss spectra to a median RMS of
$\RerenderRms\times10^{-3}$ of the maximum with line areas preserved to \RerenderAreaDev\%. The background label is left unchanged (the re-rendering alters only
$n_{\mathrm{zl}}$), so the loss onset in each label remains that of SESSA's broader line, an
inconsistency of the order of the width difference ($\lesssim$1\,eV) confined to the first few
eV below each line, mostly inside the PCHIP window; after instrument broadening the training
lines of the model span FWHM $\approx$0.4--2.5\,eV. Section~IV\,I compares this
choice with three alternatives.

\paragraph{Training and output filter.} Each member of the network has \paramsM{}\,M parameters (4.3\,MB; the \nEnsemble{}-member ensemble 21.5\,MB) and was trained with Adam \citep{kingma2015adam},
learning rate $10^{-3}$, batch 64, \epochs{} epochs; inputs and labels normalized to the
spectrum maximum $I_{\max}$. Members use seeds 0--4 (initialization and data order); each
member is trained for \epochs{} epochs at constant learning rate and the checkpoint with the
lowest validation full-spectrum mean squared error is kept. The validation loss fluctuates between epochs,
so checkpoint choice contributes to the member spread.

Inference takes \TimeCpuMember\,ms per member on a single CPU core.

The decoder upsamples with transposed convolutions (kernel 2, stride 2), whose
non-overlapping kernels write even and odd output channels with different weights and so
imprint a weak period-2 (Nyquist) ripple on the output, the checkerboard artifact of transposed convolutions \citep{odena2016} (amplitude
$\RippleRawCanon\times10^{-4}$ of the spectrum maximum in the raw ensemble mean). It is
invisible under strong lines, but comparable to the signal under lines at $\lesssim$0.5\%
of the maximum. The Nyquist component is removed exactly with a fixed
$[\tfrac14,\tfrac12,\tfrac14]$ filter applied to each member's output before averaging; the
filter changes the smooth background only by $|b''|/4$. All results reported here are for
the filtered output, which also defines the ensemble spread behind the uncertainty band.
Replacing the transposed convolutions by resize convolutions removes the ripple in the
architecture instead and improves the survey-wide level, but softens the inelastic step
under each line and worsens the anchored under-peak error, the quantity region fitting
depends on (Sec.~\ref{sec:s_decoder}); the transposed decoder is kept with the
output filter for the Gaussian convention.

\section{\NoCaseChange{REASONS FOR THE MASK RULE}}
\label{sec:s_maskrule}
In the sudden limit the one-electron subshell cross section, and hence SESSA's single zero-loss line, equals the summed intensity of the main line and its intrinsic satellites \citep{aberg1967}. A background that runs beneath the satellites is therefore the convention consistent with the training label and with first-principles sensitivity factors \citep{valtiner_rsf}. The rule follows this convention only for satellites within two component widths of their line. A satellite further away generally stays in the input and counts as background, because in the spectrum alone it cannot be told from the onset of extrinsic loss. An optional local, noise-gated finder (Sec.~IV\,H) measures
prominences in a 41-channel window against five times the local noise, and also admits
narrow lines that stand $\ge$5\% above their local background. These masks are called the reference mask (zero-loss windows, used for training and for all simulated benchmarks unless stated otherwise), the automatic mask (the rule above) and the local mask. To show what the cap does, the uncapped rule is used as well: the same 2\% search, windows and dilation without the cap, the noise condition and the replica test.

The Tougaard cross-section parameter is benign on average once the background is
anchored in the fit window: varying $C$ over 800--3000\,eV$^2$ moves the mean under-peak
error by \TgCSpreadPct\%, although single lines move several-fold. The choice that
dominates is the one every analyst makes on every spectrum: where to place the fit
window. Moving the window endpoints between $\pm$15 and $\pm$35\,eV changes the Shirley
under-peak error by a median \WinSpreadSh\% of the error itself (absolute span
$\ShWinSpanAbs\times10^{-3}$) and the Tougaard error by \WinSpreadTg\%
($\TgWinSpanAbs\times10^{-3}$) on the held-out lines.

Starting from
the reference mask (\MaskFracTrain\% of bins blanked; median under-peak RMS
$\MaskRmsTrain\times10^{-3}$), \emph{widening} the windows by 5 bins ($\sim$3.5\,eV) changes
the error to $\MaskRmsDilateFive\times10^{-3}$ and by 10 bins to
$\MaskRmsDilateTen\times10^{-3}$: over-masking is nearly free, because the network
reconstructs blanked regions from the surrounding loss structure. \emph{Narrowing} them by 2
bins raises the error to $\MaskRmsErodeTwo\times10^{-3}$, and by 5 bins to
$\MaskRmsErodeFive\times10^{-3}$: unmasked peak wings enter the ``background'' bins and push
the prediction systematically upward. The practical rule is therefore simple and one-sided:
\emph{when in doubt, mask generously}. Without dilation, windows from the prominence search undershoot the
reference windows (\MaskFracApply\% vs.\ \MaskFracTrain\% of bins; under-peak
RMS $\MaskRmsApply\times10^{-3}$); the fixed 3-bin dilation brings the error to
$\MaskRmsApplyDil\times10^{-3}$. Two things go wrong if the windows come from the prominence search alone. First, the 2\% search takes loss structure for peaks: it detects the bulk-plasmon loss bump 20--30\,eV above the 2p lines of Ti (at 484\,eV) and V (at 534\,eV), and likewise the bumps above Mo and Pd 3d and the plasmon chains of Si, Al, Mg and Be. The half-prominence width of such a bump spans tens of eV, so its window blanks the plateau the network needs to see. Second, the search is not noise-aware (Sec.~IV\,C). Across the \nMaskMaterials{} simulated materials it finds \nMaskPeaks{} peaks, \nMaskPeaksLoss{} of them loss structure. Zero-loss components have a single-component width (from the apex curvature) of at most \MaskFcZLNinetyNine\,eV at the 99th percentile, loss bumps at least \MaskFcLossMin\,eV (median \MaskFcLossMedian), and \nMaskLossWeakBroad{} of the \nMaskPeaksLoss{} are both broad ($>4$\,eV) and weak (prominence below half the local base) against \nMaskZLWeakBroad{} of the \nMaskPeaksZL{} zero-loss peaks.

The three conditions of the automatic mask (Sec.~III\,C) follow from this: (i) the cap is measured in the single-component width, two widths on either side of each apex, so a doublet is the union of two component windows; (ii) a broad, weak bump 5--40\,eV on the high-binding-energy side of a peak at least three times as prominent is a loss replica and is not masked (measured Auger envelopes and the broad 4p and 5s lines of the 5d metals have no such parent and keep their windows); (iii) the peak search is noise-gated (windowed prominence above five times the local noise), which stops the rule from following the noise at low count rates.

Blanking the input with the automatic mask instead of the reference windows gives $\FixNarrowNN\times10^{-3}$ raw and $\FixNarrowNNA\times10^{-3}$ anchored on the clean benchmark (Ti \FixNarrowTi, V \FixNarrowV; best on \FixWinNNvsTg{} of \nNarrowLines{} lines against Tougaard), an area error of \FixAreaNNA\%, an in-gap error of $\FixGapNN\times10^{-3}$ against $\GapNNRMS\times10^{-3}$ with the reference windows, a windowed ladder error of $\FixNoiseWNNLow\times10^{-3}$ at \SI{\NoiseLowLevel}{\counts\per\second} and a rescaling factor of \FixSigmaInflation{} (reference \SigmaInflation). The raw error is thus at the reference level ($\FixNarrowNN$ against $\NarrowNN\times10^{-3}$), while the anchored, in-gap and ladder errors and the rescaling factor stay above their reference-window values. The mask blanks \MaskExtraFix{} bins per material outside the reference windows and misses \MaskMissedFix{} bins of lines below the 2\% threshold. The conditions act separately: without the noise condition the clean lines are the same ($\FixNoGateNarrowNN\times10^{-3}$) but the in-gap error rises to $\FixNoGateGapNN\times10^{-3}$. Other forms of the cap tried during development, and where they failed, are listed in Sec.~\ref{sec:s_masks}. The rule was developed with the simulated benchmarks and the measured standards of this article in view; they show how it performs, but they are not an independent test of it. Its case rests on the simulated benchmarks and on the behavior at Pt\,4d and Ta\,4d (Sec.~IV\,G), not on the median of the measured test. Training mask robustness into the network
instead, by mask-jitter augmentation, fails: in a seed-controlled ablation (\AblNSeeds{} seeds per
arm, the recipe of this paper as control) it raises the clean under-peak error
\AblRatioNarrow-fold ($\AblJitNarrow$ vs.\ $\AblCtrlNarrow\times10^{-3}$, paired $p=\AblPNarrow$)
while the validation loss does not see it (Sec.~\ref{sec:s_negative}), so the
robustness is provided by the inference-side rule.

\section{\NoCaseChange{FURTHER BENCHMARK RESULTS}}
\label{sec:s_benchmark}
\paragraph{Benchmark lines.} On the analyst window the network anchored to it is lower than Tougaard on \AWNNAWinsTgRule{} of \nNarrowLines{} lines and lower than linear (window) and Shirley on \AWNNAWinsLin{}
(counted on the unrounded errors; at printed precision Table~II ties it with linear (window) on Mo\,3d and Si\,2p and with all three on Mg\,2p$_{3/2}$, where linear (window) and Shirley are lower before rounding). On the wide window the 95\% bootstrap interval of the mean is \CINarrowMeanTgLo--\CINarrowMeanTgHi{} for Tougaard ($\times10^{-3}$). The best window (the best of all windows per line, chosen against the simulated truth) improves
Tougaard to $\AWTgOracle\times10^{-3}$ and the anchored network to $\AWNNAOracle\times10^{-3}$.
Mg\,2p is the clearest case: on the
analyst window (\AWMgWidth\,eV wide, which stops before the first plasmon replica) every
construction is exact ($\AWMgTg\times10^{-3}$), the survey inference, which smooths the
plasmon ladder, is not ($\AWMgNN\times10^{-3}$), and on the wide window Tougaard appears to win
only because the background under the line is below 1\% of the maximum.

Table~\ref{tab:s_gapline} compares bg-NN with a straight line across the mask on the same ten lines. In the window of Table~I the mean error of its rows is \GapClEndThreeAutTabMean{} to $\GapClFiveAutTabTieMean\times10^{-3}$, against \NarrowLinear{} for linear (window), \NarrowShirley{} for Shirley and $\NarrowTougaard\times10^{-3}$ for Tougaard; the bridges are closer to the label than Tougaard on \GapClFiveAutTabTieCloserTg{} to \GapClOneRefTabCloserTg{} of the \nNarrowLines{} lines. The straight line takes its level from the channels beside the mask, which on clean spectra are close to the label for most lines. The line is closer to the label on most lines survey-wide; with five channels at each end and the automatic mask its mean is higher than that of bg-NN. On the analyst window with both tied to its ends no method is ahead throughout. Tied to the data at the ends of the mask with three channels, the learned shape has the lowest mean of all with the automatic mask but not with the reference mask, and on the measured pairs it is not better (Table~\ref{tab:s_gapmeasured}); this is a reason for a next version, not a result of this one. With the automatic mask, more than half of the error on clean spectra comes from the level next to the lines. Between the same ends of the mask, survey-wide, the mean error of the learned shape against that of the straight line is \GapClEndOneAutTabMean{} against \GapClOneAutTabMean, \GapClEndThreeAutTabMean{} against \GapClThreeAutTabMean{} and \GapClEndFiveAutTabMean{} against $\GapClFiveAutTabMean\times10^{-3}$ with one, three and five channels and the automatic mask, and \GapClEndOneRefTabMean{} against \GapClOneRefTabMean, \GapClEndThreeRefTabMean{} against \GapClThreeRefTabMean{} and \GapClEndFiveRefTabMean{} against $\GapClFiveRefTabMean\times10^{-3}$ with the reference mask. Between the same ends the learned shape is closer than the line on 6, 9 and 9 of the \nNarrowLines{} lines with one, three and five channels and the automatic mask, and on 3, 5 and 8 with the reference mask. Without Ti\,2p its mean with one channel is no longer lower (0.74 against $0.69\times10^{-3}$, automatic mask); with three and five channels it is (0.70 against 1.05 and 0.88 against $1.62\times10^{-3}$). With the reference mask its mean is higher than that of the line with one and three channels.

\begin{table*}[t]
\centering
\caption{Fills of the masked channels on the ten clean held-out lines, window of Table~I of the main text and analyst window: mean and median under-peak error $\varepsilon_{\mathrm{up}}$ ($\times10^{-3}$ of the spectrum maximum), mean area error $|\Delta A/A|$, and number of the ten lines on which the row is closer to the label than bg-NN of the same mask, window and form (``closer''). Channels: number averaged at each end. PCHIP: monotone cubic interpolation. ``Learned shape'': bg-NN inside the mask, tied to the data at the ends of the mask.}
\label{tab:s_gapline}
{\footnotesize\begin{tabular}{lrrrr@{\hspace{2em}}rrrr}
\toprule
 & \multicolumn{4}{c}{reference mask} & \multicolumn{4}{c}{automatic mask} \\
Background & mean & median & area (\%) & closer & mean & median & area (\%) & closer \\
\midrule
\multicolumn{9}{l}{\emph{Window of Table~I (25\,eV beyond the line)}} \\
bg-NN, survey-wide & \GapClNetRefTabMean & \GapClNetRefTabMedian & \GapClNetRefTabArea &  & \GapClNetAutTabMean & \GapClNetAutTabMedian & \GapClNetAutTabArea &  \\
bg-NN, tied to the window ends & \GapClNetRefTabTieMean & \GapClNetRefTabTieMedian & \GapClNetRefTabTieArea &  & \GapClNetAutTabTieMean & \GapClNetAutTabTieMedian & \GapClNetAutTabTieArea &  \\
Straight line across the mask, 1 channel, survey-wide & \GapClOneRefTabMean & \GapClOneRefTabMedian & \GapClOneRefTabArea & \GapClOneRefTabCloser & \GapClOneAutTabMean & \GapClOneAutTabMedian & \GapClOneAutTabArea & \GapClOneAutTabCloser \\
Straight line across the mask, 3 channels, survey-wide & \GapClThreeRefTabMean & \GapClThreeRefTabMedian & \GapClThreeRefTabArea & \GapClThreeRefTabCloser & \GapClThreeAutTabMean & \GapClThreeAutTabMedian & \GapClThreeAutTabArea & \GapClThreeAutTabCloser \\
Straight line across the mask, 5 channels, survey-wide & \GapClFiveRefTabMean & \GapClFiveRefTabMedian & \GapClFiveRefTabArea & \GapClFiveRefTabCloser & \GapClFiveAutTabMean & \GapClFiveAutTabMedian & \GapClFiveAutTabArea & \GapClFiveAutTabCloser \\
Straight line across the mask, 1 channel, tied to the window ends & \GapClOneRefTabTieMean & \GapClOneRefTabTieMedian & \GapClOneRefTabTieArea & \GapClOneRefTabTieCloser & \GapClOneAutTabTieMean & \GapClOneAutTabTieMedian & \GapClOneAutTabTieArea & \GapClOneAutTabTieCloser \\
Straight line across the mask, 3 channels, tied to the window ends & \GapClThreeRefTabTieMean & \GapClThreeRefTabTieMedian & \GapClThreeRefTabTieArea & \GapClThreeRefTabTieCloser & \GapClThreeAutTabTieMean & \GapClThreeAutTabTieMedian & \GapClThreeAutTabTieArea & \GapClThreeAutTabTieCloser \\
Straight line across the mask, 5 channels, tied to the window ends & \GapClFiveRefTabTieMean & \GapClFiveRefTabTieMedian & \GapClFiveRefTabTieArea & \GapClFiveRefTabTieCloser & \GapClFiveAutTabTieMean & \GapClFiveAutTabTieMedian & \GapClFiveAutTabTieArea & \GapClFiveAutTabTieCloser \\
PCHIP across the mask, survey-wide & \GapClPchipRefTabMean & \GapClPchipRefTabMedian & \GapClPchipRefTabArea & \GapClPchipRefTabCloser & \GapClPchipAutTabMean & \GapClPchipAutTabMedian & \GapClPchipAutTabArea & \GapClPchipAutTabCloser \\
PCHIP across the mask, tied to the window ends & \GapClPchipRefTabTieMean & \GapClPchipRefTabTieMedian & \GapClPchipRefTabTieArea & \GapClPchipRefTabTieCloser & \GapClPchipAutTabTieMean & \GapClPchipAutTabTieMedian & \GapClPchipAutTabTieArea & \GapClPchipAutTabTieCloser \\
Learned shape, 1 channel, survey-wide & \GapClEndOneRefTabMean & \GapClEndOneRefTabMedian & \GapClEndOneRefTabArea & \GapClEndOneRefTabCloser & \GapClEndOneAutTabMean & \GapClEndOneAutTabMedian & \GapClEndOneAutTabArea & \GapClEndOneAutTabCloser \\
Learned shape, 3 channels, survey-wide & \GapClEndThreeRefTabMean & \GapClEndThreeRefTabMedian & \GapClEndThreeRefTabArea & \GapClEndThreeRefTabCloser & \GapClEndThreeAutTabMean & \GapClEndThreeAutTabMedian & \GapClEndThreeAutTabArea & \GapClEndThreeAutTabCloser \\
Learned shape, 5 channels, survey-wide & \GapClEndFiveRefTabMean & \GapClEndFiveRefTabMedian & \GapClEndFiveRefTabArea & \GapClEndFiveRefTabCloser & \GapClEndFiveAutTabMean & \GapClEndFiveAutTabMedian & \GapClEndFiveAutTabArea & \GapClEndFiveAutTabCloser \\
Learned shape, 1 channel, tied to the window ends & \GapClEndOneRefTabTieMean & \GapClEndOneRefTabTieMedian & \GapClEndOneRefTabTieArea & \GapClEndOneRefTabTieCloser & \GapClEndOneAutTabTieMean & \GapClEndOneAutTabTieMedian & \GapClEndOneAutTabTieArea & \GapClEndOneAutTabTieCloser \\
Learned shape, 3 channels, tied to the window ends & \GapClEndThreeRefTabTieMean & \GapClEndThreeRefTabTieMedian & \GapClEndThreeRefTabTieArea & \GapClEndThreeRefTabTieCloser & \GapClEndThreeAutTabTieMean & \GapClEndThreeAutTabTieMedian & \GapClEndThreeAutTabTieArea & \GapClEndThreeAutTabTieCloser \\
Learned shape, 5 channels, tied to the window ends & \GapClEndFiveRefTabTieMean & \GapClEndFiveRefTabTieMedian & \GapClEndFiveRefTabTieArea & \GapClEndFiveRefTabTieCloser & \GapClEndFiveAutTabTieMean & \GapClEndFiveAutTabTieMedian & \GapClEndFiveAutTabTieArea & \GapClEndFiveAutTabTieCloser \\
\midrule
\multicolumn{9}{l}{\emph{Analyst window}} \\
bg-NN, survey-wide & \GapClNetRefWinMean & \GapClNetRefWinMedian & \GapClNetRefWinArea &  & \GapClNetAutWinMean & \GapClNetAutWinMedian & \GapClNetAutWinArea &  \\
bg-NN, tied to the window ends & \GapClNetRefWinTieMean & \GapClNetRefWinTieMedian & \GapClNetRefWinTieArea &  & \GapClNetAutWinTieMean & \GapClNetAutWinTieMedian & \GapClNetAutWinTieArea &  \\
Straight line across the mask, 1 channel, survey-wide & \GapClOneRefWinMean & \GapClOneRefWinMedian & \GapClOneRefWinArea & \GapClOneRefWinCloser & \GapClOneAutWinMean & \GapClOneAutWinMedian & \GapClOneAutWinArea & \GapClOneAutWinCloser \\
Straight line across the mask, 3 channels, survey-wide & \GapClThreeRefWinMean & \GapClThreeRefWinMedian & \GapClThreeRefWinArea & \GapClThreeRefWinCloser & \GapClThreeAutWinMean & \GapClThreeAutWinMedian & \GapClThreeAutWinArea & \GapClThreeAutWinCloser \\
Straight line across the mask, 5 channels, survey-wide & \GapClFiveRefWinMean & \GapClFiveRefWinMedian & \GapClFiveRefWinArea & \GapClFiveRefWinCloser & \GapClFiveAutWinMean & \GapClFiveAutWinMedian & \GapClFiveAutWinArea & \GapClFiveAutWinCloser \\
Straight line across the mask, 1 channel, tied to the window ends & \GapClOneRefWinTieMean & \GapClOneRefWinTieMedian & \GapClOneRefWinTieArea & \GapClOneRefWinTieCloser & \GapClOneAutWinTieMean & \GapClOneAutWinTieMedian & \GapClOneAutWinTieArea & \GapClOneAutWinTieCloser \\
Straight line across the mask, 3 channels, tied to the window ends & \GapClThreeRefWinTieMean & \GapClThreeRefWinTieMedian & \GapClThreeRefWinTieArea & \GapClThreeRefWinTieCloser & \GapClThreeAutWinTieMean & \GapClThreeAutWinTieMedian & \GapClThreeAutWinTieArea & \GapClThreeAutWinTieCloser \\
Straight line across the mask, 5 channels, tied to the window ends & \GapClFiveRefWinTieMean & \GapClFiveRefWinTieMedian & \GapClFiveRefWinTieArea & \GapClFiveRefWinTieCloser & \GapClFiveAutWinTieMean & \GapClFiveAutWinTieMedian & \GapClFiveAutWinTieArea & \GapClFiveAutWinTieCloser \\
PCHIP across the mask, survey-wide & \GapClPchipRefWinMean & \GapClPchipRefWinMedian & \GapClPchipRefWinArea & \GapClPchipRefWinCloser & \GapClPchipAutWinMean & \GapClPchipAutWinMedian & \GapClPchipAutWinArea & \GapClPchipAutWinCloser \\
PCHIP across the mask, tied to the window ends & \GapClPchipRefWinTieMean & \GapClPchipRefWinTieMedian & \GapClPchipRefWinTieArea & \GapClPchipRefWinTieCloser & \GapClPchipAutWinTieMean & \GapClPchipAutWinTieMedian & \GapClPchipAutWinTieArea & \GapClPchipAutWinTieCloser \\
Learned shape, 1 channel, survey-wide & \GapClEndOneRefWinMean & \GapClEndOneRefWinMedian & \GapClEndOneRefWinArea & \GapClEndOneRefWinCloser & \GapClEndOneAutWinMean & \GapClEndOneAutWinMedian & \GapClEndOneAutWinArea & \GapClEndOneAutWinCloser \\
Learned shape, 3 channels, survey-wide & \GapClEndThreeRefWinMean & \GapClEndThreeRefWinMedian & \GapClEndThreeRefWinArea & \GapClEndThreeRefWinCloser & \GapClEndThreeAutWinMean & \GapClEndThreeAutWinMedian & \GapClEndThreeAutWinArea & \GapClEndThreeAutWinCloser \\
Learned shape, 5 channels, survey-wide & \GapClEndFiveRefWinMean & \GapClEndFiveRefWinMedian & \GapClEndFiveRefWinArea & \GapClEndFiveRefWinCloser & \GapClEndFiveAutWinMean & \GapClEndFiveAutWinMedian & \GapClEndFiveAutWinArea & \GapClEndFiveAutWinCloser \\
Learned shape, 1 channel, tied to the window ends & \GapClEndOneRefWinTieMean & \GapClEndOneRefWinTieMedian & \GapClEndOneRefWinTieArea & \GapClEndOneRefWinTieCloser & \GapClEndOneAutWinTieMean & \GapClEndOneAutWinTieMedian & \GapClEndOneAutWinTieArea & \GapClEndOneAutWinTieCloser \\
Learned shape, 3 channels, tied to the window ends & \GapClEndThreeRefWinTieMean & \GapClEndThreeRefWinTieMedian & \GapClEndThreeRefWinTieArea & \GapClEndThreeRefWinTieCloser & \GapClEndThreeAutWinTieMean & \GapClEndThreeAutWinTieMedian & \GapClEndThreeAutWinTieArea & \GapClEndThreeAutWinTieCloser \\
Learned shape, 5 channels, tied to the window ends & \GapClEndFiveRefWinTieMean & \GapClEndFiveRefWinTieMedian & \GapClEndFiveRefWinTieArea & \GapClEndFiveRefWinTieCloser & \GapClEndFiveAutWinTieMean & \GapClEndFiveAutWinTieMedian & \GapClEndFiveAutWinTieArea & \GapClEndFiveAutWinTieCloser \\
\bottomrule
\end{tabular}
}
\end{table*}

On the \BlindN{} blind materials (window of Table~I, survey-wide) the mean error of the line with one, three and five channels is \GapBlOneAutTabMean, \GapBlThreeAutTabMean{} and $\GapBlFiveAutTabMean\times10^{-3}$ with the automatic mask, against $\GapBlNetAutTabMean\times10^{-3}$ for bg-NN (line closer on \GapBlOneAutTabCloser, \GapBlThreeAutTabCloser{} and \GapBlFiveAutTabCloser), and \GapBlOneRefTabMean, \GapBlThreeRefTabMean{} and $\GapBlFiveRefTabMean\times10^{-3}$ with the reference mask, against $\GapBlNetRefTabMean\times10^{-3}$ (\GapBlOneRefTabCloser, \GapBlThreeRefTabCloser{} and \GapBlFiveRefTabCloser). With both tied to the ends of the analyst window it is \GapBlOneAutWinTieMean, \GapBlThreeAutWinTieMean{} and $\GapBlFiveAutWinTieMean\times10^{-3}$ against $\GapBlNetAutWinTieMean\times10^{-3}$ with the automatic mask (\GapBlOneAutWinTieCloser, \GapBlThreeAutWinTieCloser{} and \GapBlFiveAutWinTieCloser), and \GapBlOneRefWinTieMean, \GapBlThreeRefWinTieMean{} and $\GapBlFiveRefWinTieMean\times10^{-3}$ against $\GapBlNetRefWinTieMean\times10^{-3}$ with the reference mask (\GapBlOneRefWinTieCloser, \GapBlThreeRefWinTieCloser{} and \GapBlFiveRefWinTieCloser). The classical backgrounds reach \AWBTgRule{} (Tougaard), \AWBLinRule{} (linear (window)) and $\AWBShRule\times10^{-3}$ (Shirley) there. On the ten lines, tied and with the reference mask, bg-NN and the line are level (\GapClNetRefWinTieMean{} against \GapClThreeRefWinTieMean{} to $\GapClFiveRefWinTieMean\times10^{-3}$). Tables~\ref{tab:s_line_ten} to \ref{tab:s_line_blind_analyst} give the values line by line.

Tied to the analyst window and with the automatic mask, the lower mean of bg-NN against the line with one channel rests on one line in each set. On the ten lines it is Ti\,2p (\LoTiNet{} against $\LoTiOne\times10^{-3}$); without it the means are \LoNoTiNet{} for bg-NN and $\LoNoTiOne\times10^{-3}$ for the line. On the blind materials it is Y; without it the difference vanishes (\LoNoYNet{} and $\LoNoYOne\times10^{-3}$). Against the lines with three and five channels bg-NN keeps the lower mean with any one line or material left out.

\begin{table*}[t]
\centering
\caption{Straight line across the mask on the ten clean held-out lines, line by line: under-peak error $\varepsilon_{\mathrm{up}}$ ($\times10^{-3}$ of the spectrum maximum), analyst window, all tied to its ends.}
\label{tab:s_line_ten}
{\footnotesize\begin{tabular}{l@{\hspace{1.5em}}rrrr@{\hspace{1.5em}}rrrr}
\toprule
 & \multicolumn{4}{c}{automatic mask} & \multicolumn{4}{c}{reference mask} \\
Line & bg-NN & 1 ch & 3 ch & 5 ch & bg-NN & 1 ch & 3 ch & 5 ch \\
\midrule
Cu\,2p & \textbf{0.60} & 0.90 & 1.03 & 1.55 & \textbf{0.59} & 0.94 & 0.91 & 1.15 \\
Fe\,2p & 0.74 & \textbf{0.55} & 1.29 & 2.13 & 0.65 & \textbf{0.46} & 0.76 & 1.53 \\
Ni\,2p & 0.64 & \textbf{0.59} & 0.96 & 1.54 & 0.60 & \textbf{0.37} & 0.59 & 1.00 \\
Mo\,3d & 0.64 & \textbf{0.61} & 0.98 & 1.66 & 0.69 & \textbf{0.44} & 0.83 & 1.74 \\
Au\,4f & 0.99 & \textbf{0.50} & 0.70 & 0.77 & 0.93 & \textbf{0.92} & 1.01 & 1.30 \\
Ti\,2p & \textbf{1.36} & 3.65 & 5.60 & 7.55 & 5.07 & 4.23 & 3.12 & \textbf{2.72} \\
V\,2p & 2.66 & 2.35 & \textbf{2.32} & 2.44 & 2.67 & 2.81 & \textbf{2.15} & \textbf{2.15} \\
Si\,2p & 0.31 & \textbf{0.07} & 0.26 & 0.50 & 0.21 & 0.34 & \textbf{0.15} & 0.29 \\
Ge\,3d & \textbf{0.04} & 0.10 & 0.20 & 0.41 & \textbf{0.04} & 0.07 & 0.10 & 0.20 \\
Mg\,2p & \textbf{0.01} & \textbf{0.01} & 0.02 & 0.04 & \textbf{0.01} & \textbf{0.01} & \textbf{0.01} & 0.04 \\
\midrule
mean & \textbf{0.80} & 0.93 & 1.34 & 1.86 & 1.15 & 1.06 & \textbf{0.96} & 1.21 \\
\bottomrule
\end{tabular}
}
\end{table*}

\begin{table*}[t]
\centering
\caption{Straight line across the mask on the \BlindN{} blind materials, window of Table~I of the main text, survey-wide; error as in Table~\ref{tab:s_line_ten}. The mean takes K\,2p for KCl; Cl\,2p is given below it.}
\label{tab:s_line_blind_survey}
{\footnotesize\begin{tabular}{l@{\hspace{1.5em}}rrrr@{\hspace{1.5em}}rrrr}
\toprule
 & \multicolumn{4}{c}{automatic mask} & \multicolumn{4}{c}{reference mask} \\
Material & bg-NN & 1 ch & 3 ch & 5 ch & bg-NN & 1 ch & 3 ch & 5 ch \\
\midrule
Ca & \textbf{1.20} & 1.50 & 2.38 & 3.24 & 1.22 & \textbf{0.49} & 1.19 & 2.05 \\
Y & \textbf{2.39} & 4.21 & 2.40 & 3.01 & \textbf{1.62} & 3.34 & 3.06 & 1.84 \\
Rh & 3.75 & 1.72 & \textbf{1.65} & 1.99 & 4.60 & 3.34 & \textbf{2.08} & \textbf{2.08} \\
Cd & \textbf{1.64} & 2.00 & 2.85 & 3.67 & 2.06 & 1.46 & 1.12 & \textbf{1.07} \\
Ir & 0.99 & \textbf{0.19} & 0.64 & 0.96 & 1.34 & 1.03 & \textbf{0.42} & 0.54 \\
Pb & \textbf{1.63} & 2.46 & 3.17 & 3.85 & \textbf{1.56} & 1.73 & 2.45 & 3.15 \\
MgO & 0.87 & 0.05 & 0.05 & \textbf{0.04} & 0.86 & 0.06 & 0.05 & \textbf{0.04} \\
La$_{2}$O$_{3}$ & 3.05 & \textbf{0.25} & 0.55 & 0.85 & 3.03 & 0.23 & \textbf{0.16} & 0.43 \\
NbN & \textbf{1.20} & \textbf{1.20} & 2.00 & 2.78 & 1.07 & \textbf{0.39} & 0.89 & 1.67 \\
ZrC & 1.17 & \textbf{1.02} & 1.78 & 2.52 & 1.02 & \textbf{0.34} & 0.75 & 1.48 \\
MoS$_{2}$ & \textbf{1.24} & 1.51 & 2.56 & 3.59 & 1.27 & \textbf{0.53} & 1.11 & 2.12 \\
KCl, K\,2p & 1.23 & \textbf{0.54} & 1.15 & 1.74 & 1.19 & \textbf{0.40} & 0.86 & 1.45 \\
InSb & 2.03 & \textbf{1.54} & 2.21 & 2.87 & 2.02 & 0.78 & \textbf{0.66} & 0.73 \\
ZnSe & 4.11 & \textbf{0.26} & 0.61 & 0.95 & 4.01 & 0.31 & \textbf{0.15} & 0.46 \\
NiTi & 3.69 & \textbf{0.28} & 0.65 & 1.02 & 3.44 & 0.34 & \textbf{0.16} & 0.49 \\
Cu$_{13}$Zn$_{7}$ & 4.31 & \textbf{0.28} & 0.65 & 1.02 & 4.06 & 0.33 & \textbf{0.17} & 0.49 \\
\midrule
mean & 2.16 & \textbf{1.19} & 1.58 & 2.13 & 2.15 & \textbf{0.94} & 0.95 & 1.26 \\
KCl, Cl\,2p & 1.09 & \textbf{0.54} & 1.06 & 1.59 & 0.94 & \textbf{0.24} & 0.53 & 1.05 \\
\bottomrule
\end{tabular}
}
\end{table*}

\begin{table*}[t]
\centering
\caption{As Table~\ref{tab:s_line_blind_survey}, analyst window, all tied to its ends.}
\label{tab:s_line_blind_analyst}
{\footnotesize\begin{tabular}{l@{\hspace{1.5em}}rrrr@{\hspace{1.5em}}rrrr}
\toprule
 & \multicolumn{4}{c}{automatic mask} & \multicolumn{4}{c}{reference mask} \\
Material & bg-NN & 1 ch & 3 ch & 5 ch & bg-NN & 1 ch & 3 ch & 5 ch \\
\midrule
Ca & \textbf{0.64} & 1.00 & 1.46 & 1.92 & 0.80 & \textbf{0.49} & 1.19 & 2.05 \\
Y & \textbf{1.75} & 4.21 & 2.40 & 3.01 & 2.58 & 3.34 & 3.06 & \textbf{1.84} \\
Rh & 4.48 & 3.23 & \textbf{3.09} & 3.13 & 4.76 & 3.91 & 2.94 & \textbf{2.86} \\
Cd & \textbf{0.45} & 1.53 & 2.00 & 2.45 & 1.23 & 1.46 & 1.12 & \textbf{1.07} \\
Ir & 0.71 & 0.68 & 0.48 & \textbf{0.36} & 0.88 & 1.03 & \textbf{0.42} & 0.54 \\
Pb & \textbf{1.86} & 3.04 & 3.37 & 3.69 & \textbf{1.72} & 2.72 & 3.21 & 3.71 \\
MgO & 0.06 & \textbf{0.05} & \textbf{0.05} & 0.06 & 0.06 & 0.06 & \textbf{0.05} & \textbf{0.05} \\
La$_{2}$O$_{3}$ & 1.40 & \textbf{0.17} & 0.38 & 0.59 & 1.45 & 0.23 & \textbf{0.16} & 0.43 \\
NbN & \textbf{0.59} & 0.73 & 1.14 & 1.55 & 0.72 & \textbf{0.39} & 0.89 & 1.67 \\
ZrC & \textbf{0.45} & 0.59 & 0.99 & 1.38 & 0.56 & \textbf{0.34} & 0.75 & 1.48 \\
MoS$_{2}$ & \textbf{0.68} & 0.90 & 1.43 & 1.96 & 0.84 & \textbf{0.53} & 1.11 & 2.12 \\
KCl, K\,2p & 0.40 & \textbf{0.39} & 0.80 & 1.23 & \textbf{0.40} & \textbf{0.40} & 0.86 & 1.45 \\
InSb & \textbf{0.50} & 1.22 & 1.59 & 1.96 & \textbf{0.59} & 0.81 & 0.68 & 0.70 \\
ZnSe & 0.62 & \textbf{0.18} & 0.38 & 0.60 & 0.63 & 0.31 & \textbf{0.15} & 0.46 \\
NiTi & 0.72 & \textbf{0.20} & 0.43 & 0.68 & 0.70 & 0.34 & \textbf{0.16} & 0.49 \\
Cu$_{13}$Zn$_{7}$ & 0.60 & \textbf{0.20} & 0.42 & 0.67 & 0.45 & 0.33 & \textbf{0.17} & 0.49 \\
\midrule
mean & \textbf{0.99} & 1.14 & 1.28 & 1.58 & 1.15 & \textbf{1.04} & 1.06 & 1.34 \\
KCl, Cl\,2p & \textbf{0.21} & 0.38 & 0.70 & 1.05 & \textbf{0.24} & \textbf{0.24} & 0.53 & 1.05 \\
\bottomrule
\end{tabular}
}
\end{table*}

On the blind materials the learned shape between the ends of the mask, survey-wide, has a mean error of \GapBlEndOneAutTabMean{} against \GapBlOneAutTabMean, \GapBlEndThreeAutTabMean{} against \GapBlThreeAutTabMean{} and \GapBlEndFiveAutTabMean{} against $\GapBlFiveAutTabMean\times10^{-3}$ for the line with one, three and five channels and the automatic mask, and \GapBlEndOneRefTabMean{} against \GapBlOneRefTabMean, \GapBlEndThreeRefTabMean{} against \GapBlThreeRefTabMean{} and \GapBlEndFiveRefTabMean{} against $\GapBlFiveRefTabMean\times10^{-3}$ with the reference mask. For this variant the set is not blind: it was formed after the results were known. Tying the shape to the ends of the mask takes away \LoShareClAutLo{} to \LoShareClAutHi\% of the mean error of the survey-wide bg-NN on the ten lines and \LoShareBlAutLo{} to \LoShareBlAutHi\% on the blind materials with the automatic mask, and \LoShareClRefLo{} to \LoShareClRefHi\% and \LoShareBlRefLo{} to \LoShareBlRefHi\% with the reference mask.

In the channels next to the mask, at both ends and over the \nNarrowLines{} lines, the spectrum differs from the label by a median of $\MaskEndRefMed\times10^{-3}$ of the spectrum maximum with the reference mask (largest \MaskEndRefMax, V\,2p, low-kinetic-energy side) and of $\MaskEndAutMed\times10^{-3}$ with the automatic mask (largest \MaskEndAutMax).

\paragraph{Compounds and alloys.}
The compound and alloy test materials (\CompAllN{} principal lines on the wide window:
\CompCatN{} cation, \CompAnN{} anion and \CompAlloyN{} minor-alloy lines) give the same
picture with the roles sharpened: the survey inference is best overall
($\CompAllNN\times10^{-3}$ against $\CompAllTg\times10^{-3}$ for windowed Tougaard,
$\CompAllSh\times10^{-3}$ Shirley, $\CompAllLin\times10^{-3}$ linear (window); best on
\CompAllNNBest{} lines) with the tightest area error (\CompAllAreaNN\% mean, worst
\CompAreaNNWorst\%, against \CompAllAreaTg\% and a worst case of \CompAreaTgWorst\% for Tougaard
on the Ni\,2p line of steel, which sits on the Fe LMM Auger group); Tougaard wins the clean
cation windows ($\CompCatTg$ vs.\ $\CompCatNN\times10^{-3}$) and the network the anion windows,
whose endpoints land on plasmon tails ($\CompAnNN$ vs.\ $\CompAnTg\times10^{-3}$), and the
Auger-crowded alloy windows ($\CompAlloyNN$ vs.\ $\CompAlloyTg\times10^{-3}$). With the automatic mask blanking the input the survey inference stays at $\CompAllNNMask\times10^{-3}$ (\CompAllAreaNNMask\% area error). Tied to the window ends, bg-NN has a higher mean ($\CompAllNNA\times10^{-3}$) than Tougaard. The straight line across the mask was not tested on these lines.

\paragraph{Blind set.} The blind materials (the elements Ca, Y, Rh, Cd, Ir and Pb, the binaries MgO, La$_2$O$_3$, NbN, ZrC,
MoS$_2$ and KCl, and InSb, ZnSe, NiTi and brass), simulated once, through the SESSA~2.3.0
service, with the training campaign's parameters, and evaluated once (photoelectron
peaks and backgrounds of the two SESSA versions agree to 0.1\%; Auger intensities differ by 7--19\%). The survey inference reproduces the development numbers:
$\BlindNN\times10^{-3}$ mean under-peak error (median \BlindNNMedian) and \BlindAreaNN\% area
error, against $\BlindTg\times10^{-3}$ (median \BlindTgMedian; $\BlindTgExKCl\times10^{-3}$ without KCl, below) and \BlindAreaTg\% for
wide-window Tougaard, $\BlindSh\times10^{-3}$ Shirley and $\BlindLin\times10^{-3}$ linear (window);
anchored to the same wide window the network gives $\BlindNNA\times10^{-3}$ and \BlindAreaNNA\% area error, most of the former from KCl (below; without KCl $\BlindNNAExKCl\times10^{-3}$ against $\BlindTgExKCl\times10^{-3}$ for Tougaard);
with the automatic mask blanking the input it is $\BlindMaskNN\times10^{-3}$, with no mask
runaway on any line, and the initial version gives $\BlindInitNN\times10^{-3}$. On the analyst
rule the anchored network is again the best construction ($\AWBNNARule\times10^{-3}$, best on
\AWBNNAWinsTg{} of \nAWBLines{} lines) against Tougaard $\AWBTgRule\times10^{-3}$, linear (window)
$\AWBLinRule\times10^{-3}$ and Shirley $\AWBShRule\times10^{-3}$. KCl shows what a window
chosen without looking costs: the wide-window edge of K\,2p lands on Cl\,2s, every
endpoint construction fails there (Tougaard $\BlindKClTg\times10^{-3}$, anchored network
$\BlindKClNNA\times10^{-3}$) and the window-free inference does not
($\BlindKClNN\times10^{-3}$); the analyst rule avoids the line.

\paragraph{Peak areas and survey-wide errors.}
Because the zero-loss spectra give the peak areas, the background-induced peak-extraction
error is also known: mean $|\Delta A/A|$ over the ten lines is \AreaTg\% for windowed
Tougaard, \AreaNNA\% for anchored bg-NN, \AreaNN\% for the survey inference, \AreaLin\% for linear (window) and \AreaSh\% for Shirley.
Tougaard is ahead on this metric; bg-NN's mean is dominated by one line, \AreaWorstEl\,2p
(\AreaWorstNNA\%, a free-electron line on which Tougaard is accurate, \AreaWorstTg\%),
without which the two are \AreaNNAExWorst\% and \AreaTgExWorst\%. Survey-wide on the same
clean test spectra the medians are bg-NN \SurveyNN\%, Tougaard \SurveyTougaard\% and
Shirley \SurveyShirley\%, but the split is bimodal: bg-NN is better on every elemental
material (median \SurveyNNElements\% vs.\ \SurveyTgElements\%) and worse on
\SurveyLossNNvsTgCompounds{} of the \nSurveyCompounds{} compounds and alloys (better only on SiO$_2$) (\SurveyNNCompounds\% vs.\ \SurveyTgCompounds\%;
e.g.\ TiO$_2$ \SurveyTiOTwoNN\% vs.\ \SurveyTiOTwoTg\%), where the survey construction
with a single scale matches the simulation closely because, for all of these compounds and alloys but SiO$_2$, SESSA's loss
function is the same universal kernel (Sec.~III\,A); SiO$_2$, the one compound on which bg-NN is better, is simulated with optical data. On an
independent simulation family with narrower lines (SESSA v2.3.0, $\sigma_{\mathrm{G}}=0.3$\,eV,
Sec.~IV\,I) the ranking against Shirley and linear (window) is unchanged
($\NarrowShTwo\times10^{-3}$ Shirley) and anchored bg-NN ($\NarrowNNAncTwo\times10^{-3}$) and
windowed Tougaard ($\NarrowTgTwo\times10^{-3}$) remain close (bg-NN better on
\WinNNvsTgTwo{} of \nNarrowLines{} lines). On clean simulated fine regions, finally, windowed Tougaard is
excellent (median under-peak RMS $\HrTgRms\times10^{-3}$, $|\Delta A/A|=\HrTgArea\%$), while
Shirley and linear (window) remain poor (Sec.~V\,B).

\section{\NoCaseChange{COUNTING NOISE}}
\label{sec:s_noise}
This section completes Sec.~IV\,C and Fig.~4 of the main text.
Windowed Tougaard is robust:
its median under-peak RMS rises only \NoiseWTgDegrade-fold (\NoiseWTgHigh{} $\to$
$\NoiseWTgLow\times10^{-3}$), whereas survey Tougaard, scaled on the three-channel average at the low-energy end,
degrades \TgNoiseDegrade-fold. The raw survey inference of bg-NN rises
\NoiseWNNDegrade-fold (\NoiseWNNHigh{} $\to$ $\NoiseWNNLow\times10^{-3}$) and stays below
Tougaard at every count rate (\NoiseWTgOverNNHigh$\times$ at the top, \NoiseWTgOverNNLow$\times$
at the bottom of the ladder; better on \NoiseWWinNNvsTgLow{} of \nNoiseWLines{} lines at
\SI{\NoiseLowLevel}{\counts\per\second}). The anchored region mode is less robust: its endpoints
inherit the channel noise like every endpoint construction, and at
\SI{\NoiseLowLevel}{\counts\per\second} it reaches $\NoiseWNNALow\times10^{-3}$ in the first draw, above windowed Tougaard. Each ladder value above is from the first draw. Over \NoiseK{} draws, the medians at \SI{\NoiseLowLevel}{\counts\per\second} (range over the draws, $\times10^{-3}$) are \NoiseLowKWNNMed{} (\NoiseLowKWNNMin--\NoiseLowKWNNMax) for the survey inference, \NoiseLowKWNNAMed{} (\NoiseLowKWNNAMin--\NoiseLowKWNNAMax) for the anchored network, \NoiseLowKTgWinMed{} (\NoiseLowKTgWinMin--\NoiseLowKTgWinMax) for windowed Tougaard and \NoiseLowKShWinMed{} (\NoiseLowKShWinMin--\NoiseLowKShWinMax) for windowed Shirley; survey-wide, bg-NN reaches \NoiseLowKNNMed{} (\NoiseLowKNNMin--\NoiseLowKNNMax) against \NoiseLowKTgSurvMed{} (\NoiseLowKTgSurvMin--\NoiseLowKTgSurvMax) for survey Tougaard. Over the draws the survey inference stays lowest of the constructions drawn in Fig.~4, while the anchored network and windowed Tougaard exchange places: their medians are in the reverse order of the first draw. The same ladder on the analyst window (Sec.~III\,F) gives the
constructions their best case: windowed Tougaard starts level with the survey inference on
clean spectra ($\AWNTgHigh$ vs.\ $\AWNNNHigh\times10^{-3}$) and degrades \AWNTgDegrade-fold to
$\AWNTgLow\times10^{-3}$ at \SI{\NoiseLowLevel}{\counts\per\second}, the survey inference
\AWNNNDegrade-fold to $\AWNNNLow\times10^{-3}$ and stays below Tougaard from
\SI{\AWNNNBeatsTgFrom}{\counts\per\second} downward; the anchored network is the best of the constructions scored there (the straight line across the mask follows at the end of this section)
on clean and moderately noisy spectra ($\AWNNNAHigh\times10^{-3}$ at the top of the ladder) and
stays below windowed Tougaard at every count rate in the first draw ($\AWNNNALow\times10^{-3}$ against $\AWNTgLow\times10^{-3}$ at the bottom; over ten draws bg-NN is ahead in all of them only at 30000 and 10000\,counts/s; from 3000\,counts/s down it is ahead in \LoTgRefWinTieThreeKDraws, \LoTgRefWinTieOneKDraws, \LoTgRefWinTieThreeHundredDraws, \LoTgRefWinTieOneHundredDraws{} and \LoTgRefWinTieFiftyDraws{} of ten), but at low count rates, where its endpoints are noisy, the window-free survey inference comes close to it and is better on three of the four levels from \SI{1000}{\counts\per\second} down. The noise advantage of bg-NN is therefore largest in the survey inference, which aggregates the whole spectrum, and it shrinks where the level
is re-pinned on two noisy endpoints.

A measured spectrum has none, and a mask computed from a noisy spectrum must not follow the noise. At \SI{\NoiseLowLevel}{\counts\per\second} the noise is \NoiseSdPctFifty\% of the maximum (\NoiseSdPctThreeHundred\% at \SI{300}{\counts\per\second}; per-channel standard deviation, median over the channels and surveys), and a plain 2\% prominence search then finds spurious ``peaks'' and blanks nearly the whole survey (Sec.~\ref{sec:s_masks}). The automatic mask has a noise condition for this reason (Sec.~IV\,E). With it the in-gap error is
$\FixGapNN\times10^{-3}$ and the windowed ladder error at \SI{\NoiseLowLevel}{\counts\per\second}
$\FixNoiseWNNLow\times10^{-3}$ on the wide window and $\AWNMaskNNLow\times10^{-3}$ on the analyst
window, below windowed Tougaard at every count rate on the former and from
\SI{\AWNMaskNNBeatsTgFrom}{\counts\per\second} downward on the latter. The robustness of
Fig.~4 therefore belongs to the network given a sensible mask, and a sensible mask can
be computed from the spectrum.

\emph{Straight line across the mask.} On the ladder (automatic mask, survey-wide) there is no count rate at which bg-NN has the lower median in all \NoiseK{} draws against each of the lines with one, three and five channels. At 100 and 50\,counts/s its median is lower than that of the line with one channel in all \GapNoOneAutTabFiftyDraws{} draws, and than those with three and five channels in \GapNoThreeAutTabFiftyDraws{} to \GapNoThreeAutTabOneHundredDraws{} of \NoiseK{} (Table~\ref{tab:s_line_ladder}). In the first draw the automatic mask leaves \GapNoOpenTabOneHundred{} of the scored channels open at 100\,counts/s and \GapNoOpenTabFifty{} at 50\,counts/s; there a fill is the noisy spectrum itself.

On the full held-out set, whose spectra carry counting noise and an additive noise of 0.2 to 1.5\% of the maximum, the pooled error over all masked channels (reference mask) is \GapNsOneRef, \GapNsThreeRef{} and $\GapNsFiveRef\times10^{-3}$ for the line, against $\GapNsNetRef\times10^{-3}$ for bg-NN, which is lower on each of the \the\numexpr\nTestSpectra/48\relax{} configurations; the medians of the configurations are \LoNsMedOneRef, \LoNsMedThreeRef{} and \LoNsMedFiveRef{} against $\LoNsMedNetRef\times10^{-3}$. With 10 and 20 channels at each end the pooled error of the line is \GapNsTenRef{} and $\GapNsTwentyRef\times10^{-3}$, \GapNsTenRefFactor{} times that of bg-NN in both cases: averaging over more channels helps up to about ten and then no further. The line is then closer than bg-NN on \GapNsTenRefCloser{} of the \the\numexpr\nTestSpectra/48\relax{} configurations (smallest factor \GapNsTenRefFactorMin). In \GapNsTenRefShortPct{} and \GapNsTwentyRefShortPct\% of the masked runs fewer free channels than that lie at an end, and the line takes those there are. The values 10 and 20 were chosen after the results for one to five channels were known. With the automatic mask the factors are \GapNsOneAutFactor, \GapNsThreeAutFactor{} and \GapNsFiveAutFactor, but \GapNsOpenPct\% of the scored channels are open there, so these are not factors of interpolation. The learned shape between the ends of the mask takes the noise of these ends: its pooled error is \GapNsEndOneRef, \GapNsEndThreeRef{} and $\GapNsEndFiveRef\times10^{-3}$ (reference mask), no gain over the line. The level that the network finds itself costs accuracy on clean spectra and brings it under noise.

The two tests differ in several ways: the kind of average (median of ten lines against pooled error), the materials, the additive noise, resolution and calibration, and the channels scored. These were not separated.

Pooled like the full set, the ladder also favors bg-NN, survey-wide and from 3000\,counts/s down. In single cases (one line, one count rate, one draw; \LoPoolLowCases{} in all) bg-NN is closer in only \LoPoolLowClosePctLo{} to \LoPoolLowClosePctHi\% (depending on the channels at the ends of the line and on the mask), but its error exceeds $10\times10^{-3}$ in \LoPoolLowBigNetPctHi\% of the cases and that of the line in \LoPoolLowBigPctLo{} to \LoPoolLowBigPctHi\%, and its pooled error is \LoPoolLowFactorLo{} to \LoPoolLowFactorHi{} times lower. The cases are ten lines, not independent tests, so no $p$ value is given. This comparison was made after the results were known. It does not carry over to the tied form: tied to the window ends, with the reference mask, the line with five channels has the lower pooled error in both windows (\LoPoolRefTabTieLowFive{} and \LoPoolRefWinTieLowFive{} against \LoPoolRefTabTieLowNet{} and $\LoPoolRefWinTieLowNet\times10^{-3}$); with three channels the two are not separated (bg-NN is lower in \LoPoolRefTabTieLowThreeDraws{} and \LoPoolRefWinTieLowThreeDraws{} of ten draws). Above 3000\,counts/s nothing is claimed: at \LoOneOutBelowOneRates\,counts/s the gain over the line with one channel, and with the reference mask also over that with three, rests on \LoOneOutTopLine{} alone. Table~\ref{tab:s_line_pooled} gives the values over all seven count rates.

\begin{table*}[t]
\centering
\caption{Straight line across the mask on the noise ladder: median under-peak error of the ten lines ($\times10^{-3}$ of the spectrum maximum) in the first draw, survey-wide, window of Table~I of the main text. Bold: lowest of the row. In brackets: draws of ten in which bg-NN has the lower median.}
\label{tab:s_line_ladder}
{\footnotesize\begin{tabular}{rrrrrr}
\toprule
 & & \multicolumn{3}{c}{straight line across the mask} & Tougaard \\
counts/s & bg-NN & 1 ch & 3 ch & 5 ch & (window) \\
\midrule
\multicolumn{6}{l}{\emph{automatic mask}} \\
30000 & 1.58 & \textbf{1.18} (1) & 1.36 (4) & 1.88 (10) & 3.52 (10) \\
10000 & \textbf{1.40} & 1.50 (3) & 1.49 (6) & 1.89 (10) & 3.25 (10) \\
3000 & 1.63 & 1.74 (7) & \textbf{1.33} (5) & 2.22 (10) & 4.54 (10) \\
1000 & 1.98 & \textbf{1.58} (8) & 2.76 (6) & 3.08 (8) & 5.27 (10) \\
300 & \textbf{2.39} & 3.75 (9) & 3.35 (7) & 3.72 (9) & 4.65 (10) \\
100 & \textbf{2.94} & 7.65 (10) & 6.94 (9) & 5.72 (9) & 5.46 (7) \\
50 & 4.93 & 15.10 (10) & 9.13 (7) & \textbf{4.66} (8) & 5.65 (8) \\
\midrule
\multicolumn{6}{l}{\emph{reference mask}} \\
30000 & 1.48 & 1.17 (0) & \textbf{1.06} (2) & 1.49 (7) & 3.52 (10) \\
10000 & \textbf{1.34} & 1.36 (2) & 1.63 (4) & 1.58 (8) & 3.25 (10) \\
3000 & 1.84 & 1.94 (9) & \textbf{1.33} (5) & 1.72 (6) & 4.54 (10) \\
1000 & \textbf{1.65} & 2.77 (10) & 1.88 (7) & 2.53 (8) & 5.27 (10) \\
300 & 2.41 & 4.09 (10) & \textbf{1.88} (9) & 2.38 (8) & 4.65 (10) \\
100 & \textbf{3.02} & 7.96 (10) & 3.75 (9) & 4.49 (8) & 5.46 (8) \\
50 & \textbf{3.79} & 10.39 (10) & 10.23 (9) & 7.12 (9) & 5.65 (9) \\
\bottomrule
\end{tabular}
}
\end{table*}

\begin{table*}[t]
\centering
\caption{The noise ladder pooled over the ten lines, seven count rates and ten draws, weighted with the scored channels: error ($\times10^{-3}$ of the spectrum maximum), in brackets the draws of ten in which bg-NN is lower, and numbers of the \LoPoolCases{} single cases. Bold: lowest of the row. This comparison was made after the results were known.}
\label{tab:s_line_pooled}
{\footnotesize\begin{tabular}{lrrrrrrr}
\toprule
 & \multicolumn{4}{c}{pooled error} & cases bg-NN closer & \multicolumn{2}{c}{cases above $10\times10^{-3}$} \\
mask & bg-NN & 1 ch & 3 ch & 5 ch & 1 / 3 / 5 ch & bg-NN & 1 / 3 / 5 ch \\
\midrule
\multicolumn{8}{l}{\emph{Window of Table~I, survey-wide}} \\
automatic & \textbf{4.01} & 10.75 (10) & 7.94 (10) & 7.46 (10) & 384 / 370 / 411 & 11 & 128 / 81 / 80 \\
reference & \textbf{3.82} & 9.74 (10) & 6.33 (10) & 5.75 (10) & 417 / 354 / 409 & 11 & 108 / 64 / 49 \\
\midrule
\multicolumn{8}{l}{\emph{Window of Table~I, tied at the window ends}} \\
automatic & \textbf{7.10} & 11.42 (10) & 8.80 (10) & 8.48 (10) & 350 / 323 / 380 & 90 & 159 / 113 / 114 \\
reference & 6.51 & 9.74 (10) & 6.33 (3) & \textbf{5.75} (0) & 333 / 259 / 292 & 61 & 108 / 64 / 49 \\
\midrule
\multicolumn{8}{l}{\emph{Analyst window, survey-wide}} \\
automatic & \textbf{4.02} & 10.79 (10) & 7.97 (10) & 7.48 (10) & 384 / 371 / 411 & 11 & 128 / 81 / 80 \\
reference & \textbf{3.83} & 9.77 (10) & 6.35 (10) & 5.76 (10) & 417 / 355 / 409 & 11 & 108 / 64 / 49 \\
\midrule
\multicolumn{8}{l}{\emph{Analyst window, tied at the window ends}} \\
automatic & \textbf{6.75} & 10.65 (10) & 8.40 (10) & 8.12 (10) & 469 / 422 / 474 & 64 & 117 / 86 / 82 \\
reference & 6.73 & 9.63 (10) & 6.33 (5) & \textbf{5.75} (1) & 478 / 386 / 438 & 62 & 107 / 63 / 48 \\
\bottomrule
\end{tabular}
}
\end{table*}

\section{\NoCaseChange{ABLATION ACROSS METHOD CLASSES}}
\label{sec:s_ablation}
Table~\ref{tab:baselines} answers whether a simpler learner suffices,
class by class, all trained for this work on the same blanked inputs and split, all scored by the same
held-out protocol (anchored, peak-matched truth); no result in the table is taken from the literature. The \emph{linear} class has a measurable
ceiling: the data-optimal universal loss kernel, the best possible Tougaard-class
cross-section, fitted with 64 degrees of freedom against the labels, cuts survey
Tougaard's in-gap error \KernelOverTgIngap-fold (\KernelIngap{} vs.\
$\TgIngapML\times10^{-3}$, the value of Sec.~IV\,C), but remains \KernelOverNN$\times$ the network's under-peak error,
and its least-squares kernel develops unphysical negative lobes and amplifies noise at low
count rates; a fully unconstrained linear operator ($4.2$\,M parameters) is more noise-robust
but improves the under-peak error only to $\RidgeNarrow\times10^{-3}$. \emph{Library
retrieval} (cosine-$k$NN over the \nTrainSpectra-spectrum training corpus of the same \nTrainMat{} materials) is
the memorization control: at $\KnnNarrow\times10^{-3}$ under-peak it is \KnnOverNN$\times$
worse than the network on held-out materials, so bg-NN generalizes across materials rather
than interpolating a simulation library. \emph{Shallow nonlinearity} (gradient-boosted trees
on principal components) matches the linear optimum but closes none of the remaining gap.

Under peaks on clean surveys the best non-deep learner has \BestMLOverNN{} times the error of the network. A straight line across the mask is no learner and is not in the table; on the clean lines it is more accurate than the survey-wide network with one or three channels at each end (Table~\ref{tab:s_gapline}). At trace-level count rates (\NoiseLowLevel\,counts/s)
the picture is more nuanced: the learned linear operator, PCA-ridge and boosted-tree
learners close to within \BestMLOverNNFifty--1.6$\times$ of the network, because
noise, not shape,
then dominates the error, while the Tougaard-class kernels fall
\KernelOverNNFifty--\TgOverNNFifty$\times$ behind.

\begin{table*}[t]
\centering
\caption{Method-class ablation on the identical held-out protocol: mean under-peak RMS
error and background-induced peak-area error (anchored, peak-matched truth), in-gap RMS error
on all augmented held-out spectra, and median under-peak RMS error at
\SI{\NoiseLowLevel}{\counts\per\second}. All rows are scored in one harness, on the Auger-corrected labels
and the physical energy axis. The Tougaard row holds the wide-window construction for the
under-peak and area columns and the survey construction (3-channel-averaged scaling) for the
in-gap and \NoiseLowLevel\,counts/s columns; the bg-NN row is the benchmarked ensemble. Bootstrap 95\%
intervals over lines and materials of the under-peak column (5000 resamples, drawn separately from the interval in Sec.~IV\,B): Tougaard \CIBaseTgClassicNarrowLo--\CIBaseTgClassicNarrowHi, learned kernel \CIBaseKernelNarrowLo--\CIBaseKernelNarrowHi, ridge \CIBaseRidgeNarrowLo--\CIBaseRidgeNarrowHi, PCA + ridge \CIBasePcaRidgeNarrowLo--\CIBasePcaRidgeNarrowHi, boosted trees \CIBaseGbdtNarrowLo--\CIBaseGbdtNarrowHi, $k$NN \CIBaseKnnNarrowLo--\CIBaseKnnNarrowHi{} and bg-NN \CIBaseNNNarrowLo--\CIBaseNNNarrowHi; all columns are in the replication record.}
\label{tab:baselines}
{\footnotesize\begin{tabular}{lrrrr}
\toprule
Method & \shortstack[r]{under-peak\\RMS ($\times10^{-3}$)} & \shortstack[r]{$|\Delta A/A|$\\(\%)} & \shortstack[r]{in-gap RMS\\($\times10^{-3}$)} & \shortstack[r]{\NoiseLowLevel{} counts/s\\($\times10^{-3}$)} \\
\midrule
Tougaard (universal, windowed) & 4.2 & \textbf{1.2} & 12.1 & 13.8 \\
Learned universal kernel (linear, 64 dof) & 7.6 & 2.7 & 8.8 & 12.8 \\
Learned linear operator (ridge, 4.2\,M parameters) & 6.7 & 3.7 & 5.1 & 6.2 \\
PCA + ridge & 7.9 & 4.2 & 5.2 & 5.8 \\
Gradient-boosted trees (on PCs) & 6.5 & 3.4 & 4.6 & 5.2 \\
Library retrieval ($k$NN) & 7.7 & 3.5 & 9.1 & 5.7 \\
\midrule
bg-NN (deep, ensemble) & \textbf{1.8} & 1.4 & \textbf{3.3} & \textbf{4.0} \\
\bottomrule
\end{tabular}
}
\end{table*}

\section{\NoCaseChange{ENSEMBLE UNCERTAINTY}}
\label{sec:s_unc}
The ensemble spread is informative but, as is typical for deep ensembles of five members,
too narrow in absolute scale: on held-out materials \CovOneSigma\% of bins fall within
$1\sigma_{\mathrm{ens}}$ and \CovTwoSigma\% within $2\sigma_{\mathrm{ens}}$ (nominal 68 and
95\%; \CovTwoMin--\CovTwoMax\% at $2\sigma_{\mathrm{ens}}$ by material), and per-bin
$\sigma_{\mathrm{ens}}$ correlates only weakly with the realized error, Pearson $r=\CorrErrStd$
(\CorrErrStdFour{} for the initial version)
(pooled over all bins of four augmented spectra per material). A single global factor
$k_\sigma=\SigmaInflation$ (post-hoc $\sigma$ scaling \citep{laves2020}), chosen as the 95th percentile of $|\mathrm{error}|/2\sigma_{\mathrm{ens}}$
on the held-out set, restores 95\% coverage at $2\sigma$. Because the factor is fitted where
it is evaluated, the restored coverage holds by construction; fitted leave-one-material-out
(on the other \nLooRest{} materials and evaluated on the left-out one), it gives
\LomoCovMean\% coverage (\LomoCovMin--\LomoCovMax\% by material), and fitted on the
12 bulk materials of the validation set ($k_\sigma=\SelValKValRef$) and applied to the test set it
covers \SelValCovWholeRef\% of all bins and \SelValCovUpRef\% of the under-peak bins, so one
global factor transfers across materials with no per-spectrum calibration. On the same held-out materials
re-simulated with narrower lines (set 2 of Sec.~IV\,I) the same construction gives
$k_\sigma=\SigmaInflationTwo$ (raw coverage \CovTwoSigmaTwo\%). Restricted to the under-peak
bins the raw coverage is \CovUpRaw\% and the rescaled \CovUpInfl\%; for the integrated
under-peak area the rescaled band, summed over bins as a fully correlated bound, covers
\AreaCovInfl\% of the \nAreaSpectra{} augmented spectra. The factor belongs to the mask and has to be calibrated with it (Sec.~\ref{sec:s_masks}). With the automatic mask of Sec.~III\,C the raw coverage is
\FixCovTwoSigma\% and the factor \FixSigmaInflation{} (reference windows: \CovTwoSigma\%,
\SigmaInflation); fitted on the same 12 materials instead, the factor is \SelValKValComp{}
and covers \SelValCovWholeComp\% of the test bins (\SelValCovUpComp\% under the peaks,
\SelValCovAreaComp\% at area level), and \SelValKValComp{} is the factor to use with the automatic mask. Analysts thus obtain a
per-bin, globally rescaled background band that can be propagated to peak areas, which classical constructions provide only through the parameter covariance of a fitted background model \citep{herreragomez2020unc, machida2021} and not for the background shape itself, with calibration on independent data still
to be demonstrated.

\section{\NoCaseChange{MEASURED SPECTRA: ACQUISITION AND CONSISTENCY}}
\label{sec:s_measureddet}
The surveys of the standards were taken with 50\,ms dwell, recorded in two halves and merged
(binding energies $-10$ to 640\,eV, then 600 to 1350\,eV after a further 2.5\,min of gas-cluster cleaning \citep{farkas_thesis}; any step at the seam is part of the measured spectrum the network sees); the merged exports carry no acquisition header, so the pass
energy is taken from the acquisition record of Ref.~\citenum{farkas_thesis}.

The rebin onto the 0.70\,eV grid conserves area; point sampling at the channel centers would read one 0.1\,eV channel in seven.

\paragraph{Inter-peak consistency.} On the \IPStd{} standards of Sec.~III\,G (no
truth exists; the reference is the data itself), the raw predicted background follows the data between the peaks: the least-squares global scale on inter-peak bins is
\IPScaleMedian{} (range \IPScaleMin--\IPScaleMax), and the median offset is
\IPOffset$\,\sigma_{\mathrm{noise}}$, where $\sigma_{\mathrm{noise}}$ is the robust
noise level of the measured spectrum (1.4826 times the median absolute deviation of the
inter-peak data from a nine-point running median); in units of the noise per channel after the rebin, the offset is within $1\,\sigma_{\mathrm{noise}}$ on \IPWithinOne{} of the \IPStd{} standards and largest on \IPWorstMat{} (\IPWorstOffset$\,\sigma_{\mathrm{noise}}$, which is \IPWorstShare\% of the spectrum maximum). Because the
inter-peak bins are part of the network's input, this is a consistency check rather than a test of the background under the lines. No figure shows these values; they are listed per standard in the replication record. On
simulated spectra the same ensemble is bias-free to $\SimBiasInterpeak\%$ of the background
level.

\section{\NoCaseChange{Pt 4d IN A WIDE WINDOW}}
\label{sec:s_ptwide}
Figure~5(a) shows how much the backgrounds differ in a wide window. Behind the Pt\,4d lines bg-NN runs a few percent of the maximum below the measured plateau and meets it at about 380\,eV; from 360\,eV to the window end, \RatPtLeftTie\% of the maximum remains on average above it, and \RatPtLeftTg\% above the Tougaard background with the standard loss curve. Under the lines Tougaard lies lower, and its net area up to 345\,eV is \RatPtTgOverTie{} times that of the tied bg-NN. Published loss data for Pt \citep{werner2009}, used in the same way, give nearly the area of the standard curve (\RatPtPubOverTg{} times). A loss curve fitted to this spectrum, with no signal left from 350 to 400\,eV, gives an area between the two (\RatPtFitOverTie{} times that of bg-NN), with the wrong loss physics for Pt: its maximum lies near \RatPtFitMax\,eV, that of the published volume losses near \RatPtPubMax\,eV. It therefore also takes up signal that is not volume loss, probably surface losses and satellites. Its match behind the lines is no evidence for it, because it was fitted there, and the fit assumes that no signal of the lines lies beyond 350\,eV. bg-NN goes further in the same direction and rises already in front of the main line: at 308\,eV it is \RatPtFrontTieEight\% of the maximum above its level at the start of the window, where the data are \RatPtFrontDataEight\% above it, and at 312\,eV \RatPtFrontTieTwelve\% against \RatPtFrontDataTwelve\%. Electrons that have lost energy appear only behind the signal they come from, so this rise cannot be loss of the Pt\,4d lines. Its area is therefore probably too small here. The spectrum alone does not fix the background under the lines. When the far end of the window moves from 345 to 400\,eV, the area up to 345\,eV grows by \RatPtGrowTie\% with the tied bg-NN, by \RatPtGrowTg\% with the standard Tougaard background and by \RatPtGrowSh\% with Shirley; the survey-wide background does not depend on the window by construction. Part of what Tougaard leaves behind the lines can be their real loss tail, which bg-NN mostly counts as background (Fig.~\ref{fig:s_pttail}). Pt\,4d is also one of the lines on which the bg-NN ratio is close to SESSA (\RatPtFourDTie{} tied) and Tougaard's is high (\RatPtFourDTg); for the broad s lines it is the other way round [Fig.~5(b)].

\section{\NoCaseChange{PEAK TAILS AND THE WING HANDOFF}}
\label{sec:s_wing}
On intense measured lines, the fitted
Voigt envelope sits above the data in the flat post-peak region: a Gaussian-trained
background absorbs part of the Lorentzian tail. This was measured on \nWingTailStd{} standards (principal line: Au\,4f, Cu\,2p, Si\,2p, Fe\,2p and Ni\,2p, and Ti\,2p, which is not among the 13 standards of Sec.~III\,G) with the fitting code of the program, without weights: the median
absolute excess of the fitted envelope over the points in the post-peak tail is
\WingGaussAbs$\,\sigma_{\mathrm{noise}}$ with the Gaussian-convention background and
\WingVoigtAbs$\,\sigma_{\mathrm{noise}}$ with the Voigt one. An iterative \emph{wing handoff}
(fit the peaks, subtract the fitted tails outside the mask, re-infer the background with
the Gaussian-convention network, refit) brings it to
\WingHandoffAbs$\,\sigma_{\mathrm{noise}}$; on \nWingBgDrop{} of the \nWingTailStd{} standards (all but Si\,2p) it
lowers the background in the tail zone by \WingBgDropLo--\WingBgDropHi$\,\sigma_{\mathrm{noise}}$, i.e.\
it reassigns a sizeable intensity to the peak model. On the \nWingStd{} standards whose areas were fitted, also without weights, the handoff raises the principal-line area by \WingAreaMed\% (median;
\WingAreaMin{} to \WingAreaMax\%) while lowering the background under the peak by only
\WingBgNetMed\% of the net peak height (at most \WingBgNetMax\%): the window-integrated area
of an asymmetric doublet depends strongly on its tail, and a lower loss-side background lets the fitted
tail absorb what the background had held; with a symmetric Voigt the change is
\WingSymMed\% (median): \WingSymRestN{} standards lie between \WingSymRestLo{} and \WingSymRestHi\%, and Fe\,2p, whose asymmetric line a symmetric Voigt does not describe, is at \WingSymFe\%. The fit models, and how far these numbers carry, are given in Sec.~\ref{sec:s_measuredtab}. The handoff is a convention switch, not an error reduction: it
reassigns the tail intensity to the peak model. It
depends on the peak model. Without the handoff, the tail excess on Fe\,2p is \WingFeGauss{} and \WingFeVoigt$\,\sigma_{\mathrm{noise}}$ and on
Ti\,2p \WingTiGauss{} and \WingTiVoigt$\,\sigma_{\mathrm{noise}}$ (Gaussian and Voigt convention); the
handoff, which re-infers only the background, brings them to $\WingFeHandoff$ and
$\WingTiHandoff\,\sigma_{\mathrm{noise}}$. Training the network on peaks with Doniach--\v{S}unji\'{c} lifetime wings and an intrinsic plasmon series is no substitute for the handoff: it left the tail excess in place and was worse on the simulated benchmarks (Sec.~\ref{sec:s_negative}).

Because the background is inferred before any peak model exists, it cannot
co-adapt to the line shape a subsequent fit selects; the wing handoff of
Sec.~IV\,G is the minimal coupling that restores it.

\section{\NoCaseChange{WEAK AND MINORITY LINES}}
\label{sec:s_weak}
Minority components are quantified on lines far below the survey maximum, where the
network's level precision matters. A dedicated held-out set, simulated separately and never
used in training, places each element's principal line as a 5\,at.\% minority in graphite
and C\,1s as a 5\,at.\% minority in each element: \WeakNLines{} lines with peak-matched
backgrounds, binned by height relative to the survey maximum (Table~\ref{tab:weak}; \WeakNOutsideBins{} further lines of the \WeakNSimulated{} simulated lie above the top bin edge of 1.01 times the survey maximum and are not counted: C\,1s, K\,2p$_{3/2}$ and Ru\,3d$_{5/2}$ as minorities in graphite, which are or overlap graphite's own C\,1s line, the survey maximum; \WeakHostsTrain{} of the \WeakHostsN{} host elements are general training materials as pure solids, \WeakHostsVal{} validation and \WeakHostsTest{} test materials, the dilute systems themselves
are new). Three observations follow. First, the unanchored survey background is unusable for
integration below $\sim$2\% of the maximum (median area error
\WeakUnancMid--\WeakUnancLow\%; \WeakUnancLowFour\% for the initial version in the lowest bin, so the
re-rendered lines did not improve the unanchored level), because inputs are normalized by the global maximum; the
ensemble spread under such lines reaches \WeakSigmaMid--\WeakSigmaLow{} of the line height,
so the model signals this correctly. Second, with the window anchor the error falls to
\WeakAncDepTwo\% between 2 and 10\% of the maximum: the anchor fixes the level, and the
network still supplies the shape. Third, what limits weak lines in practice is the mask. The
automatic mask, with its threshold relative to the global maximum, blanks none of the lines
below 2\% of the maximum, and the anchored error then stays at \WeakAncDepMid\% (0.5--2\%)
and \WeakAncDepLow\% (below 0.5\%). The local, noise-gated finder recovers the 0.5--2\%
lines (\WeakAncLocMid\%) but not those below 0.5\% (\WeakAncLocLow\%), where the line is
within the network's level precision ($\sim10^{-3}$ of the maximum; median far-tail error
$\WeakTailErr\times10^{-4}$). The local finder has a second benefit: the uncapped rule is not
noise-aware, so at low count rates noise spikes on the sloped background qualify as peaks and
the mask swallows most of the survey (median \MaskNoisyFracDep\% of bins on the augmented
held-out spectra, against \MaskNoisyFracLoc\% with the local finder; under-peak errors as in
Sec.~IV\,C); the local finder also recovers every zero-loss line on clean surveys
(recall \MaskSimRecallLoc, against \MaskSimRecallDep{} for the uncapped rule) and leaves the inter-peak level of
measured standards unchanged. Unless another form is named, the results on measured spectra use the automatic mask of Sec.~III\,C; the local finder is an option for weak lines.

\begin{table*}[t]
\centering
\caption{Weak-line held-out set: median $|\Delta A/A|$ of the background-induced area error
over each line's support, by line height relative to the survey maximum. Automatic mask = the rule of Sec.~III\,C; local mask = the noise-gated finder; $\sigma_{\mathrm{ens}}$/line =
ensemble spread under the line in units of its height.}
\label{tab:weak}
{\footnotesize\begin{tabular}{lrrrrrr}
\toprule
Line height & $n$ & \shortstack[r]{automatic-mask\\coverage (\%)} & \shortstack[r]{unanchored\\(\%)} & \shortstack[r]{anchored,\\automatic mask (\%)} & \shortstack[r]{anchored,\\local mask (\%)} & $\sigma_{\mathrm{ens}}$/line \\
\midrule
0--0.5\% & 14 & 0 & 112 & \textbf{14.7} & 14.9 & 0.29 \\
0.5--2\% & 22 & 0 & 63 & 20.4 & \textbf{3.8} & 0.17 \\
2--10\% & 13 & 100 & 8 & \textbf{4.7} & \textbf{4.7} & 0.03 \\
10--100\% & 49 & 100 & 2 & \textbf{2.8} & \textbf{2.8} & 0.0037 \\
\bottomrule
\end{tabular}
}
\end{table*}

\section{\NoCaseChange{MODEL VARIANTS}}
\label{sec:s_variants}
The two label-chain corrections of Sec.~III\,A, the Auger support cut and the
line-width re-rendering, were introduced after a first benchmark of the initial version, and
their effect was assessed by retraining four five-member variants on identical data and
comparing all of them with the initial version on the same held-out materials
(Table~\ref{tab:linewidth}): Auger-fixed labels alone; Auger-fixed labels with re-rendered
narrower lines (the model); a new SESSA v2.3.0 campaign at
$\sigma_{\mathrm{G}}=0.3$\,eV, which gives both narrower lines and self-consistent
backgrounds; and the re-rendered variant with natural Lorentzian widths
\citep{campbell2001}. Each was scored on two held-out sets: the corrected labels of the
original campaign (set 1) and the $\sigma_{\mathrm{G}}=0.3$\,eV campaign (set 2), the latter
never seen by any variant but the one trained on it. Because this comparison used the
held-out materials, every variant is reported, and the comparison is treated as a robustness check, not as
model selection; the selection re-run on the validation set ranks the same variant first, by a smaller margin (mean rank over seven metrics 2.29, next 2.57; in-gap error on all \nValMat{} materials, survey and noise metrics on its 12 bulk materials, lines of only three elements, Be, Ru and Ta), and the natural-width variant last (4.43). Its survey error is lower than that of the initial version on 11 of the 12 materials, though the $\sigma_{\mathrm{G}}=0.3$\,eV variant has a lower one still; under noise it is better at 1000 and 30\,000 counts/s but not at 50. Three lines are too few to compare the errors under the peaks. On the held-out materials, under the peaks the variants are indistinguishable from the initial version
within retraining variability (the model better on \WinCanonvsFourAnc{} of 10 lines,
$p=\PCanonvsFourAnc$; the Auger-only retrain, which differs from the initial version in no
benchmark window, moves the same metric by a similar margin in the other direction), and on
set 2 the model and its initial version are level. The scale of that variability is set by the
members themselves: scored alone, the \nSeeds{} members of the model reach
$(\SeedNarrowMean\pm\SeedNarrowStd)\times10^{-3}$ under the peaks (\SeedNarrowMin--\SeedNarrowMax;
anchored $\SeedNarrowAMean\pm\SeedNarrowAStd$) and $\SeedSurveyMean\pm\SeedSurveyStd$\% survey-wide,
and averaging them improves the under-peak error by \SeedEnsGain\% (\SeedEnsGainA\% anchored);
the margin over windowed Tougaard is therefore an ensemble margin, and differences between
model variants smaller than one member standard deviation are not resolved. The model is, however,
better survey-wide on every held-out material (\LWOneSixBSurvey\% vs.\ \LWOneFourSurvey\%
median), better scaled in its uncertainty (\LWOneSixBInfl{} vs.\ \LWOneFourInfl) and
better on weak lines (\LWOneSixBWeaklow\% vs.\ \LWOneFourWeaklow\%
below 0.5\% of the maximum, where the automatic mask blanks no line; with the line properly blanked the two are equal, so this is
an interaction with a mask that misses the line, not better inference). Natural Lorentzian
widths make every under-peak and survey metric on clean spectra worse: SESSA's test spectra carry no natural widths, and measured
lines are fitted with explicit Voigt profiles, so a Gaussian-trained background is the
consistent choice. The measured within-spectrum test does not separate the variants
(Table~\ref{tab:s_measured}). The Voigt-convention model (resize decoder) scores $\VoigtNarrowAnc\times10^{-3}$ anchored under-peak and \VoigtArea\% area error on set 1, and a median measured-to-simulated ratio of \MSFiveRFinalMedunfl{} (unflagged pairs) on
the measured test with the automatic mask (windows of at most 12\,eV to each side, Sec.~IV\,G). Table~\ref{tab:s_v6b_v5r} scores the two conventions side by side in one pipeline; it scores both against the Gaussian-convention labels of this paper and therefore does not test the Voigt model's behavior at line edges.
None of the conclusions of this paper depends on the choice among the
Gaussian-convention variants.

\begin{table*}[t]
\centering
\caption{Model lineage on the two held-out sets: initial version (original labels), Auger-fixed
labels (v4a), the model (v6b: Auger-fixed labels, re-rendered lines), the
$\sigma_{\mathrm{G}}=0.3$\,eV campaign (v6a) and natural widths (v6c); five-member ensembles,
identical architecture and split. Under-peak and in-gap errors in $10^{-3}\,I_{\max}$; bold =
row minimum. Weak-line rows: anchored; the automatic mask blanks no line below 2\% of the maximum.}
\label{tab:linewidth}
{\footnotesize\begin{tabular}{lrrrrr}
\toprule
 & v4 & v4a & v6b & v6a & v6c \\
labels & orig. & Auger-fixed & Auger-fixed & $\sigma_{\mathrm{G}}$ 0.3 eV & Auger-fixed \\
lines & SESSA & SESSA & re-rendered & SESSA v2.3.0 & re-rend.\,+\,$\gamma$ \\
\midrule
\multicolumn{6}{l}{\emph{Held-out set 1 ($\sigma$ 0.6\,eV lines, Auger-fixed labels)}} \\
under-peak RMS, anchored ($\times10^{-3}$) & 2.10 & 2.40 & \textbf{1.83} & 2.05 & 3.63 \\
$|\Delta A/A|$ (\%) & 1.66 & 1.55 & \textbf{1.42} & 1.55 & 1.85 \\
survey-wide RMS (\%) & 6.0 & 5.7 & 3.4 & \textbf{2.3} & 4.4 \\
in-gap RMS ($\times10^{-3}$) & 3.31 & 3.34 & \textbf{3.29} & 3.65 & 3.75 \\
under-peak at 50 counts/s ($\times10^{-3}$) & 4.2 & 4.4 & 4.0 & \textbf{3.7} & 4.1 \\
$k_\sigma$ (95\%) & 2.48 & \textbf{1.76} & 2.10 & 2.19 & 1.84 \\
weak lines $<$0.5\% ($|\Delta A/A|$, \%) & 34.4 & 35.0 & \textbf{14.7} & 31.7 & 42.6 \\
weak lines 0.5--2\% ($|\Delta A/A|$, \%) & 31.8 & 26.1 & \textbf{20.4} & 26.0 & 36.0 \\
\midrule
\multicolumn{6}{l}{\emph{Held-out set 2 ($\sigma$ 0.3\,eV lines, SESSA v2.3.0)}} \\
under-peak RMS, anchored ($\times10^{-3}$) & 1.61 & \textbf{1.60} & 1.62 & 1.84 & 3.35 \\
$|\Delta A/A|$ (\%) & 1.22 & \textbf{1.09} & 1.13 & 1.31 & 1.77 \\
survey-wide RMS (\%) & 5.4 & 5.8 & 4.3 & \textbf{3.2} & 7.3 \\
in-gap RMS ($\times10^{-3}$) & 2.57 & 2.52 & \textbf{2.43} & 2.56 & 2.79 \\
under-peak at 50 counts/s ($\times10^{-3}$) & 3.0 & 3.3 & 3.1 & 3.3 & \textbf{2.9} \\
$k_\sigma$ (95\%) & 2.40 & 1.67 & 1.95 & 2.23 & \textbf{1.56} \\
\bottomrule
\end{tabular}
}
\end{table*}

\section{\NoCaseChange{SOFTWARE AND FILES}}
\label{sec:s_software}
\paragraph{Contents of the records.} This paragraph completes the Data Availability Statement of the main text. The simulation dataset, shared with the companion study of SESSA-based relative
sensitivity factors \citep{valtiner_rsf}, holds the paired SESSA simulations (full and zero-loss
spectra with their inputs and provenance records); it re-simulates the configurations used here
with SESSA~2.3 and the corrected command-line input (Sec.~\ref{sec:s_simcheck}), and the exact labels used in this article are those of the replication record; scored on the re-simulated labels of the dataset, the benchmarked ensemble's held-out error is $\LinEnsClean\times10^{-3}$ instead of $\LinEnsAc\times10^{-3}$ (Sec.~III\,A).
The SESSA~2.2.2 full and zero-loss spectra from which those labels were derived are not deposited,
apart from the examples plotted in Figs.~1 and 2(a,b); they are available
from the author on request.
The replication record references that dataset and contains the material-level split manifest, the corrected background labels,
all evaluation outputs from which every number, table and figure in this article is
generated (with the simulated spectra that the figures plot, as figure data), except the inelastic loss functions read from SESSA's databases and the single values taken from them, and the weights of the initial version. The measured spectra used in this article (VersaProbe surveys of
element and compound standards, used in Secs.~IV\,E--IV\,J and in the
Supplementary Material) are not part of the record; they are available from the author on request,
and the figure panels that plot them (Figs.~5(a) and 6(a,b),
Figs.~\ref{fig:s_pttail}, \ref{fig:s_fits_deep}--\ref{fig:s_fits_pd} and \ref{fig:sessawin}(b)) and the mask widths quoted for Pt and Ta need them in addition to the record. Repeating the evaluations themselves, instead of using their outputs, also needs the full simulated spectra, the measured spectra or a SESSA installation; the README of the record describes what is not included and what needs it. The line-area ratios with Scofield's cross sections are in the record; the SESSA spectra behind them are available from the author on request. The SESSA~2.3 simulations in the dataset give the same factors to within 0.1\%. The published volume losses of Pt \citep{werner2009}, used for one comparison in Sec.~IV\,G, are not part of the record.
Once the program is released, readers can use it to test the background model themselves: it reads measured surveys, places the bg-NN background on the survey or on a chosen region, and offers Shirley, Tougaard and linear (window) backgrounds on the same region, so that the results can be compared.

\paragraph{Weights and software versions.} bg-NN is the
background model of The Analyst~\textbar{}~XPS (Voigt convention by default, Gaussian convention
selectable). It runs each convention's five members from one folded file (\texttt{bg\_unet\_gapped.npz}, \texttt{bg\_unet\_voigt.npz}) in plain NumPy, equal to the PyTorch forward pass within $8\times10^{-6}$ of the input maximum; the ten trained checkpoints (five members per convention) ship beside them for the optional PyTorch backend. All twelve files are listed with their
SHA-256 digests in the package manifest (\texttt{xpsfit/data/bg\_weights.sha256.json});
The Analyst~\textbar{}~XPS refuses a file that is missing from the manifest or whose digest does not match, before parsing it, and reads arrays and tensors only. Every analysis record names the backend and carries the weights' fingerprint: the digest of the folded file (Gaussian \texttt{4e2ea180eb3e25bd\ldots}, Voigt \texttt{b8ba4ae7f99979d1\ldots}) or, on the PyTorch backend, the SHA-256 over the member digests (Gaussian
\texttt{1d5f1b82da23fb27\ldots}, Voigt \texttt{6b2b78c7d8732702\ldots}), so a record identifies
the weights it ran on. The Gaussian checkpoints are bit-identical to the model evaluated here. The
initial version (Gaussian convention only, five members) is not part of The Analyst~\textbar{}~XPS; its weights
and their SHA-256 digests are in the replication record. The
evaluations of the model ran with Python~3.14, NumPy~2.5.0, SciPy~1.18.0 and PyTorch~2.12.1; the numbers, tables and figures of this article were generated from their outputs in a container image with Python~3.13.16, NumPy~2.5.4, SciPy~1.18.1, PyTorch~2.14.1 (CPU build) and Matplotlib~3.11.1 (both environments in the replication record); version 1.1.0 of The Analyst~\textbar{}~XPS installs a
version-pinned stack without PyTorch (\texttt{install/constraints.txt}; NumPy~2.5.4 and SciPy~1.18.1 on Python~3.12 and later). Measured spectra meet
the network's 0.70\,eV grid by an area-conserving rebin, in version 1.1.0 of The Analyst~\textbar{}~XPS and in every
measured result reported here.

\bibliographystyle{aipnum4-1}
\bibliography{refs}